\documentclass[letterpaper]{article} 
\usepackage{aaai2027}  
\usepackage[hyphens]{url}  
\usepackage{graphicx} 
\usepackage{natbib}  
\usepackage{caption} 
\usepackage{algorithm}
\usepackage{algorithmic}

\usepackage{newfloat}
\usepackage{listings}
\DeclareCaptionStyle{ruled}{labelfont=normalfont,labelsep=colon,strut=off} 
\floatstyle{ruled}
\newfloat{listing}{tb}{lst}{}
\floatname{listing}{Listing}

\usepackage{booktabs}

\nocopyright 

\usepackage{amssymb} 
\usepackage{tikz} 
\usetikzlibrary{arrows, chains, matrix, positioning, scopes, shapes} 
\usepackage{makecell} 
\usepackage{enumitem} 
\usepackage{amsmath} 
\usepackage{amsthm} 
\usepackage{mathtools} 
\usepackage{bm} 
\usepackage{dirtytalk} 
\usepackage{booktabs}   
\usepackage[table]{xcolor} 
\usepackage{pdflscape} 
\usepackage{afterpage} 
\usepackage{pifont} 

\usepackage{csquotes} 
\usepackage[capitalise]{cleveref}
\usepackage{tikz}
\usepackage{xcolor}
\usetikzlibrary{calc,arrows,positioning,fit,arrows.meta}
\tikzstyle{block} = [rectangle,fill opacity=0.3, text opacity=1,rounded corners=0.2cm]

\usepackage{dsfont} 

\newcommand{\R}{\mathbb{R}}

\newcommand{\N}{\mathbb{N}}
\newcommand{\E}{\mathbb{E}}
\newcommand{\Prob}{\mathbb{P}}
\newcommand{\V}{\mathrm{V}}
\newcommand{\Cov}{\mathrm{cov}}
\newcommand{\Corr}{\mathrm{corr}}

\newcommand{\eqdef}{=}

\DeclareMathOperator*{\argmin}{arg\,min}

\newcommand{\textred}[1]{\textcolor{black}{#1}}
\newcommand{\textredbf}[1]{\textbf{\textcolor{black}{#1}}}
\newcommand{\textgreen}[1]{\textcolor{black}{#1}}
\newcommand{\textgreenbf}[1]{\textbf{\textcolor{black}{#1}}}
\newcommand{\cmark}{\textcolor{black}{\checkmark}}
\newcommand{\xmark}{\textcolor{black}{\ding{53}}} 

\newcommand{\MDPm}{\mathcal{M}}

\newcommand{\vecx}{\vec{x}}
\newcommand{\vecy}{\vec{y}}
\newcommand{\vecp}{\vec{p}}
\newcommand{\vecq}{\vec{q}}
\newcommand{\vecr}{\vec{r}}

\newcommand{\rmwc}{\normalfont{\texttt{WC}}}

\newcommand{\rmex}{\normalfont{\mathbb{E}}} 
\newcommand{\rmer}{\normalfont{\texttt{ERisk}_\gamma}}
\newcommand{\rmvariance}{\normalfont{\mathbb{V}}}
\newcommand{\rmVaR}{\normalfont{\texttt{VaR}}}
\newcommand{\rmCVaR}{\normalfont{\texttt{CVaR}}}
\newcommand{\rmcpt}{\normalfont{\texttt{CPT}}}
\newcommand{\rmvpe}{\normalfont{\texttt{MV}}}
\newcommand{\rmmv}{\rmvpe}

\newtheorem{axiomdef}{Axiom}
\newtheorem{riskmeasuredef}{Risk measure}
\newtheorem{example}{Example}
\newtheorem{prop}{Proposition}
\newtheorem{remark}{Remark}

\newcounter{mypartcounter}

\newenvironment{mypart}[1]{%
  \refstepcounter{mypartcounter}%
  \par\medskip\noindent
  \textup{(\arabic{mypartcounter})}~\textbf{#1.}\enspace
  \setlength{\parindent}{0pt}%
  \setlength{\parskip}{3pt}%
}{%
  \par\medskip
}

\newcommand{\subaxiom}[1]{\par\noindent\textbf{#1.}\enspace}

\newenvironment{partproof}{%
  \setcounter{mypartcounter}{0}%
  \begin{proof}\leavevmode
}{
  \end{proof}
}

\usepackage{etoolbox} 
\newtoggle{arxiv}
\newcommand{\ifarxivelse}[2]{\iftoggle{arxiv}{#1}{#2}}
 \toggletrue{arxiv} 

\title{An Axiomatic Characterization of Risk in Markov Decision Processes}
\author{
    Tabea Frisch\textsuperscript{\rm 1,\rm 2}\corresponding,
    Nils Jansen\textsuperscript{\rm 3,\rm 4}\corresponding,
    Krishnendu Chatterjee\textsuperscript{\rm 5},
    Maximilian Weininger\textsuperscript{\rm 4}
}
\affiliations{
    \textsuperscript{\rm 1} University of Tübingen, Germany\\
    \textsuperscript{\rm 2} Tübingen AI Center, Germany\\
    \textsuperscript{\rm 3} Radboud University, Nijmegen, Netherlands\\
    \textsuperscript{\rm 4} Ruhr-Universität Bochum, Germany\\
    \textsuperscript{\rm 5} Institute of Science and Technology Austria, Klosterneuburg, Austria\\
    tabea.frisch@uni-tuebingen.de, n.jansen@rub.de, krishnendu.chatterjee@ist.ac.at, maximilian.weininger@rub.de

}

\begin{document}

\maketitle

\begin{abstract}
In Markov decision processes (MDPs), the standard goal is to determine a policy that minimizes the expected cost or maximizes the expected reward. 
Policies based on optimizing expectation are not risk-averse, calling for the use of risk measures.
However, it is unclear which of the many available risk measures are suitable for MDPs, as they originate in financial risk management, behavioural economics, or decision theory.
Hence, there is a need for a systematic, precise, and concise \emph{logical characterization of risk measures for MDPs}.
The choice of risk measure is usually justified by referring to axioms -- mathematical properties a risk measure should satisfy -- from its original field. 
Thus, we evaluate 21 axioms regarding their applicability to MDPs, show that 5 popular axioms from finance do not meaningfully transfer to sequential decision making, and classify each axiom as convincing, optional, or unsuitable.
Further, we determine for 8 risk measures which of these 21 axioms they satisfy, compiling known results and providing rigorous proofs for combinations not covered by prior work.
From this comprehensive axiomatic characterization, we derive actionable recommendations: 
Entropic risk is most suitable for MDPs, as it satisfies all convincing axioms.
In contrast, the other risk measures should only be used when taking their axiomatic shortcomings into account, for example through multi-objective combinations.
\end{abstract}

\begin{links}
\end{links}
\section{Introduction}
\label{sec:intro}

\textit{Sequential decision making under uncertainty} problems 
\citep[Part IV]{AIMA} 
are commonly formalized by 
finding an optimal policy in a Markov decision process (MDP; \citealp{Puterman}).
A policy is optimal when it minimizes expected cost (or equivalently maximizes expected reward).
However, expectation is 
not risk-averse: It prefers a risky gamble with the possibility of huge losses over a safe, guaranteed outcome with a slightly worse expectation. In contrast, worst-case optimization is overly conservative. 

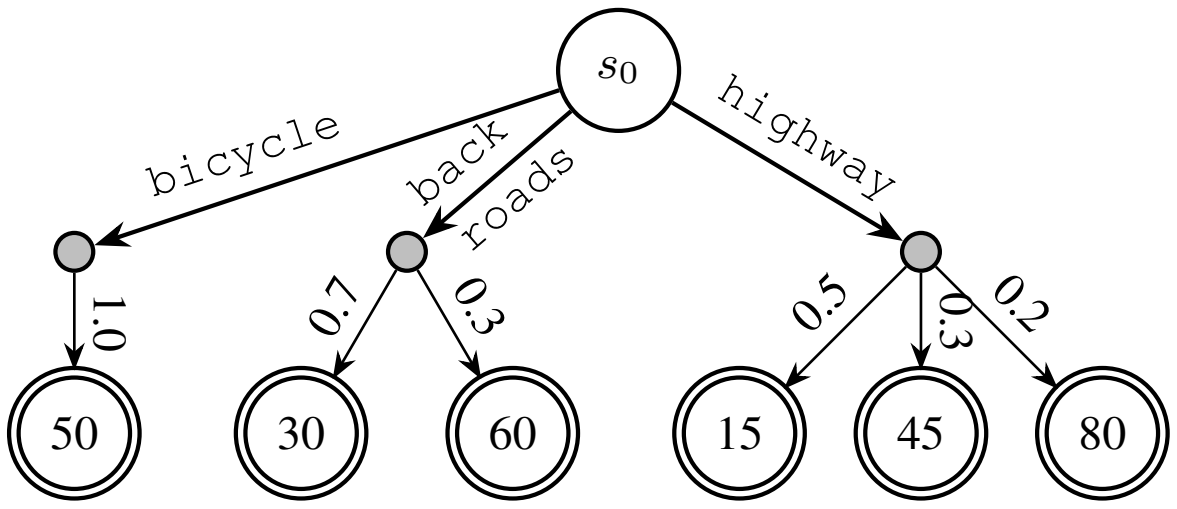
\begin{figure}[t]
    \centering
    \begin{tikzpicture}[
  >=Stealth,
  line width=0.5pt,
  state/.style={circle, draw, thick, minimum size=0.8cm, font=\small},
  terminal/.style={circle, draw, thick, double, double distance=1pt, minimum size=0.8cm, font=\small},
  chance/.style={circle, draw, thick, fill=black!25, minimum size=0.25cm, inner sep=0pt},
  lab/.style={midway, above, sloped, font=\small}
]

\node[state] (s0) at (0,0) {$s_0$};

\node[chance] (cbike) at (-3.6,-1.2) {};  
\node[chance] (cb)    at (-1.4,-1.2) {};  
\node[chance] (ch)    at ( 2.0,-1.2) {};  

\node[terminal] (t50) at (-3.6,-2.4) {50};
\node[terminal] (t30) at (-2.1,-2.4) {30};
\node[terminal] (t60) at (-0.7,-2.4) {60};
\node[terminal] (t15) at ( 0.8,-2.4) {15};
\node[terminal] (t45) at ( 2.0,-2.4) {45};
\node[terminal] (t80) at ( 3.2,-2.4) {80};

\draw[->, thick] (s0) -- node[lab, pos=0.65]{\texttt{bicycle}} (cbike);
\draw[->, thick] (s0) -- node[lab,pos=0.6,yshift=0.05em]{\texttt{back}} node[lab,pos=0.5,anchor=north,yshift=0.15em] {\texttt{roads}} (cb);
\draw[->, thick] (s0) -- node[lab]{\texttt{highway}} (ch);

\draw[->] (cbike) -- node[lab]{1.0} (t50);
\draw[->] (cb) -- node[lab]{0.7} (t30);
\draw[->] (cb) -- node[lab]{0.3} (t60);
\draw[->] (ch) -- node[lab]{0.5} (t15);
\draw[->] (ch) -- node[lab]{0.3} (t45);
\draw[->] (ch) -- node[lab]{0.2} (t80);

\end{tikzpicture}
    \caption{Example of deciding between three transportation options. Numbers in circles denote travel times. Numbers on arrows denote probabilities.}
    \label{fig:running-mdp}
\end{figure}

\begin{example}[Motivating Example]
    \label{ex:motivation}
    You want to arrive on time for a conference and have three transportation options with different travel times (see Figure~1):
    The \texttt{bicycle} reliably takes 50 minutes.
    Taking the car over the \texttt{back roads} is usually faster (30 minutes), but with 30\% probability, a lack of nearby parking forces a detour, increasing travel time to 60 minutes.
    The \texttt{highway} is fastest under ideal conditions (15 minutes, 50\% chance), somewhat slower with parking difficulties (45 minutes, 30\% chance) and considerably slower under severe congestion (80 minutes, 20\% chance).
    Hence, the \texttt{bicycle} optimizes the worst-case outcome but has the highest expected travel time, while the \texttt{highway} minimizes expected travel time at the risk of severe congestion.
    A risk-averse decision maker may prefer the \texttt{back roads} to combine good expectation with less uncertainty.
\end{example}

\begin{table*}
    \centering
    \rowcolors{2}{gray!15}{white}
\begin{tabular}{@{}l|ccccc|c|cc|cccc@{}}
\toprule& \multicolumn{5}{c|}{\textbf{Convincing}} & \multicolumn{1}{c|}{\textbf{Contr}} & \multicolumn{2}{c|}{\textbf{Optional}} & \multicolumn{4}{c}{\textbf{Unsuitable}} \\
\cmidrule(lr){2-6} \cmidrule(lr){7-7} \cmidrule(lr){8-9} \cmidrule(lr){10-13}
Risk Measure & Risk Av & Cont & FSD & Mono & Inf Gains & Indep & Cons & Rel & TI & PH & Subadd & Conv \\ \midrule
Worst case & strong & \xmark & weak & moderate & strong & \xmark & \cmark & \cmark & \cmark & \cmark & \cmark & \cmark \\
Expectation  & weak & \cmark & strong & strong & \xmark & \cmark & \cmark & \cmark & \cmark & \cmark & \cmark & \cmark \\
Entropic risk & \textgreen{strong} & \cmark & strong & strong &  strong & \cmark & \cmark & \cmark & \cmark & \xmark & \xmark & \cmark \\
VaR & \xmark & \xmark & weak & moderate & weak & \xmark & \cmark & \xmark & \cmark & \cmark & \xmark & \xmark \\
CVaR  & strong & \cmark & weak & moderate & weak & \xmark & \cmark & \cmark & \cmark & \cmark & \cmark & \cmark \\
Variance & strong & \cmark & \xmark & \xmark & \xmark & \xmark & \xmark & \xmark & \xmark & \xmark & \xmark & \cmark  \\
Mean-variance & strong & \cmark & \xmark & \xmark & \xmark & \xmark & \cmark & \cmark & \cmark & \xmark & \xmark & \cmark \\
CPT   & \xmark & \cmark & strong & strong & \xmark & \xmark & \xmark & \cmark & \xmark & \xmark & \xmark & \xmark \\ \bottomrule
\end{tabular}

    \caption{For 8 risk measures, we indicate whether they satisfy (\cmark) or violate (\xmark) an axiom; for axioms with strong / moderate / weak variants, we indicate the strongest satisfied variant. The axioms are grouped into the categories we identify.
    The table shows 17 axioms (including weak / moderate / strong variants): risk aversion (Risk Av), continuity (Cont), first-order stochastic dominance (FSD), monotonicity (Mono), independence (Indep), robustness to infinite gains (Inf Gains), consistency (Cons), relevance (Rel), translation invariance (TI), positive homogeneity (PH), subadditivity (Subadd), and convexity (Conv).
    4 axioms are deferred to \ifarxivelse{\cref{app:all_results}}{\cite[Appendix~A]{techreport}}: comonotone additivity and gain-loss consistency, which are unsuitable; and the convincing law invariance and the optional normalization, which are both satisfied by all risk measures. The axioms are sorted by their classification as convincing, controversial (Contr), optional or unsuitable.
    }
    \label{tab:small_table}
\end{table*}

\emph{Such trade-offs between expectation and uncertainty} appear in various contexts, particularly in high-stakes one-shot decisions. Thus, \textit{risk aversion} has been studied in different fields, most prominently behavioural economics and decision theory \citep{Wak10} as well as financial risk management \citep{FS16}.
These fields offer many risk measures that have increasingly been applied in sequential decision making and related fields such as planning, robotics, and reinforcement learning, see \ifarxivelse{\cref{app:RW_pol_synth}}{\cite[Appendix~B.3]{techreport}} for an overview. 
Examples include the use of conditional value at risk in planning \cite{DBLP:conf/aips/SharmaHTP19} or cumulative prospect theory in formal methods \cite{BCMW25}.

We identify the \textit{need to provide a formal justification of risk measures} to compare and select among them. 
A concise and precise way is through logical characterization using axioms. 
An axiom is a property that a risk measure is expected to satisfy, expressing a desirable principle about how it should evaluate uncertain outcomes. 
Axioms thus make the assumptions explicit that underlie a risk measure and provide a common basis for comparison. 
Indeed, many risk measures have been justified axiomatically in their fields of origin, and these axioms are subsequently used to motivate their application to MDPs.
However, the arguments supporting the axioms do not necessarily carry over to MDPs.

\textit{Our contribution} is to provide an axiomatic analysis of risk measures focused on risk-averse sequential decision making.
\begin{enumerate}
    \item We consider 8 risk measures employed in sequential decision making and 21 axioms used to characterize them in finance and decision theory.
    For these, we provide the full 8x21 table of which risk measures satisfy which axioms (in \ifarxivelse{\cref{app:all_results}}{\cite[Appendix~A]{techreport}}), with the most important combinations summarized in \cref{tab:small_table}. 
    We collect known proofs, formalize folklore, and provide novel proofs for several non-trivial cases not covered by prior work.
    \item We evaluate 21 axioms regarding their suitability for sequential decision making (\cref{sec:axioms}):
    We classify (i) 11 axioms as convincing and necessary for a good risk measure, (ii) 1 axiom as applicable but controversial, (iii) 3 axioms as optional, as they do not affect the optimal policy, and (iv) 6 axioms as unsuitable, as their justification does not transfer to our setting.
    \item We derive actionable recommendations (\cref{sec:4-title}):
    Entropic risk is axiomatically most suitable for risk-averse sequential decision making, satisfying all convincing axioms and violating only three unsuitable axioms already questioned in finance.
    In contrast, the other risk measures violate important axioms and should only be used when taking their shortcomings into account.
    Still, when interested in capturing their particular notion of risk, we suggest a principled multi-objective combination of risk measures to compensate for each other's weaknesses.
\end{enumerate}

\textit{We provide a formal basis} for justifying the choice of risk measure in future work on risk-averse sequential decision making, preventing the reliance on unsuitable axioms that was common so far: For example, the motivation of \citet{DBLP:conf/aips/SharmaHTP19} and \citet{EPF24} uses coherence, a set of axioms unsuitable for their setting.

\emph{Related works} closest to us are efforts at axiomatizing risk in different fields: \citet{vNM53} and \citet{WT93} in decision theory and behavioural economics,~\citet{ADEH99} in financial risk management, and~\citet{MP20} in planning.
In particular, the goal of the highly-cited work of \citet{MP20} is the same as ours, but we improve upon their work in several respects: 
Firstly, they only consider 6 axioms that fail to differentiate risk measures sufficiently, as for example worst case, expected cost, and conditional value at risk satisfy all 6 axioms.
Secondly, while they note in their Discussion 1 that the interpretation of 2 axioms is unclear, they do not evaluate the suitability of the axioms. 
In contrast, we identify in \cref{rem:pol-synth-setting} the general reason why the motivation for not only the~2 axioms they question, but also several other well-known axioms does not transfer to our setting.

As our work is at the intersection of several fields, we provide an extensive appendix.
It reviews related work in decision theory, finance, and risk-averse sequential decision making (\ifarxivelse{\cref{app:RW}}{\cite[Appendix~B]{techreport}}); unifies technical concepts and notation (\ifarxivelse{\cref{app:ext-prelims-title}}{\cite[Appendix~C]{techreport}}); and discusses all axioms in detail (\ifarxivelse{\cref{app:all_axioms}}{\cite[Appendix~D]{techreport}}).

\section{Preliminaries}\label{sec:2-title}

\paragraph{Conventions.} 
When not noted otherwise, a vector $\vec{a}$ has length $n$ and $a_i$ denotes the $i$-th element. 
We write $\mathcal{D}(S)$ for the set of all probability distributions over a set $S$.

\paragraph{Cost Interpretation.} 
We focus on minimizing costs, such that outcomes corresponding to lower numbers are preferable.
\ifarxivelse{\cref{app:ext-prelims}}{\cite[Appendix~C.1]{techreport}} details the necessary changes to aim for maximizing rewards, as well as other variations of the setting.

\subsection{Prospects} \label{sec:2-risk} 
\emph{Prospects} are probability distributions over costs and correspond to the possible choices of the decision maker.
Our notation integrates concepts from decision theory \citep[Section~2.2]{Wak10} with the random variables representing the objects of choice in financial risk management \citep[Section~4.1]{FS16}. 

\paragraph{Random Variables and Prospects.}
Let $\Omega = \{\omega_1, ..., \omega_n\}$ be a finite underlying set of \textit{outcomes}.
A random variable~$X$ maps every outcome to a cost $x_i = X(\omega_i)$; a probability measure maps every outcome to a probability $p_i$.
A \emph{prospect} is a tuple $Y = (\vecx, \vecp) \in \R^n \times \mathcal{D}(\Omega)$ that contains the explicit vectors of costs $\vecx$ and probabilities $\vecp$. When $\vecp$ is clear from context, we treat a prospect $Y$ as a random variable, e.g., using $P(Y=a) = \sum_{i \colon x_i = a} p_i$ with $a \in \R$.
We write~$\mathcal{P}$ for the set of all prospects.
A \emph{constant prospect} yields the same cost $c\in\R$ for all outcomes, 
and we write $c$ both for the resulting real number and the constant prospect itself. 

\begin{example}[Prospects]
\label{ex:prospects}
In the motivating example (\cref{ex:motivation}), there are six possible \emph{outcomes} $\Omega$: 
Reaching the office after 15, 30, 45, 50, 60, or 80 minutes. The three options \texttt{bicycle}, \texttt{back roads}, and \texttt{highway} each correspond to a \emph{prospect} associating the outcomes with costs and probabilities. In our example, the cost is exactly the travel time (and thus identical to the outcome): Given a fixed ordering of the outcomes, we can formalize, e.g., the prospect \texttt{back roads} $= ((15,30,45,50,60,80),(0,0.7,0,0,0.3,0))$.
\end{example}

\subsection{Risk Measures}\label{sec:2-risk-measures} 
A \emph{risk measure} $\rho: \mathcal{P} \rightarrow \R$ assigns a risk score $\rho(X)$ to a prospect $X =  (\vecx, \vecp) \in \mathcal{P}$, allowing to compare different prospects.
Following the cost interpretation, smaller scores $\rho(X)$ are preferable, indicating smaller risk.
We consider 8 historically significant risk measures that have been applied in sequential decision making.
Here, we give very brief definitions and intuitions, with more details in \ifarxivelse{\cref{app:ext-risk-measures}}{\cite[Appendix~C.2]{techreport}}.

\label{sec:risk_measures}
\begin{riskmeasuredef}[Worst Case]
\label{rm:wc} 
We have $\rmwc(X) \eqdef \max_{i \in \{1, ..., n\}}  \{x_i \mid p_i > 0 \}$. 
\end{riskmeasuredef}

\begin{riskmeasuredef}[Expected Value]
    $\rmex(X) \eqdef \sum_{i = 1}^n p_i x_i$.
\end{riskmeasuredef}
Worst case and expectation form two ends of the risk-aversion spectrum, with the former ranking according to the highest possible cost and the latter being \emph{risk-neutral} \citep[Definition~2.4.1]{Wak10}
The risk measures below intuitively lie between these two extremes.

\begin{example}[Necessity of Risk Aversion] 
\label{ex:necessity-of-risk-awareness}
Optimizing the expected value does not always lead to sensible decisions: 
It is expectation-optimal to invest all available wealth in any lottery with positive expected return.
Consider a one-shot lottery that with chance $10^{-6}$ pays $2\cdot 10^6$ times the stake and otherwise results in total loss of the stake.
This lottery has an expected return of two times the stake.
Thus, an expectation-optimal policy would wager all available assets on this lottery, even though this leads to total ruin with probability 0.999999. (Example based on \citealp{BCMP24}) 
\end{example}

\begin{riskmeasuredef}[Entropic Risk]
\label{rm:entropicRisk}
Let $\gamma > 0$ be a risk aversion factor:
$\rmer(X) \eqdef \gamma^{-1} \ln (\mathbb{E}(e^{\gamma X}))$.  
\end{riskmeasuredef}

Entropic risk \citep[Example~4.13]{FS16} weights every cost with a scaled exponential function, then computes expectation, and finally renormalizes using $\gamma^{-1}\!\ln(...)$.
Omitting the renormalization (which does not change the induced ordering of the prospects), entropic risk is an instance of \emph{expected utility}, i.e.\ of the form $\rho(X) = \sum_i p_i u(x_i)$ for a strictly monotonic utility function $u$, namely with $u(x) = e^{\gamma x}$.

\begin{riskmeasuredef}[Value at Risk (VaR)] 
Let $t \in (0, 1)$: $\rmVaR_t(X) \eqdef \min \{x \mid P(X > x) \leq t \}.$
\end{riskmeasuredef}

\begin{riskmeasuredef}[Conditional Value at Risk (CVaR)]\label{rm:cvar}
Let $t \in (0, 1)$ and $v \eqdef \rmVaR_t(X)$: $\rmCVaR_t(X) \eqdef \frac{1}{t} (P(X > v) \cdot \rmex(X \mid X > v) + (t - P(X > v)) \cdot v).$
\end{riskmeasuredef}

VaR \citep[Section~4.4]{FS16} selects the best (for costs: smallest) value such that the probability of getting a worse (for costs: higher) outcome is bounded by a given threshold $t$.
CVaR (discrete definition according to \citealp{KM18}) 
takes the expectation of the outcomes that are worse than the VaR, i.e.\ $\rmex(X \mid X \geq v)$. 
For discrete prospects, we can have $P(X>v) < t < P(X\geq v)$, in which case $v$ has to be taken into account proportionally by weighting it with $(t - P(X > v))$.

\begin{riskmeasuredef}[Variance]
    \!$\rmvariance(X)\! \eqdef \!\sum_{i = 1}^n\! p_i (x_i\! -\! \rmex(X))^2.$
\end{riskmeasuredef}

\begin{riskmeasuredef}[Mean-Variance]
    Let $\lambda > 0$.
    Then,
    $\rmmv(X) \eqdef \E(X) + \lambda \V(X)$.
\end{riskmeasuredef} 
Variance uses a different notion of risk: Instead of avoiding high costs, it avoids uncertainty; the best prospects are all that surely yield a single outcome (however good or bad). 
Mean-variance \citep[Example~6.21]{SDR21} combines the ideas of minimizing the expected cost and penalizing uncertainty.

\begin{riskmeasuredef}[Cumulative Prospect Theory (CPT)]\label{rm:cpt}
$\rmcpt(X) \eqdef \sum_{i=1}^n u(x_i) \pi_i(X),$ where $u \colon \R \to \R$ is a utility function and $\pi_i\colon \mathcal{P}\to\R$ are decision weights.
\end{riskmeasuredef}
Unlike the previous risk measures, CPT \citep{TK92} aims to model actual \emph{human} decision making. It uses an S-shaped utility function and decision weights that rank the marginal contribution of all possible outcomes of a prospect. \ifarxivelse{\cref{app:ext-risk-measures}}{\cite[Appendix~C.2]{techreport}} provides the full definition.

\subsection{Markov Decision Processes}\label{sec:2-mdps}

We recall Markov decision processes \citep{Puterman} and the problem of finding an optimal policy minimizing cost.

\paragraph{MDPs.}
A (finite) \textit{Markov decision process} (MDP) is a tuple $\mathcal{M} = (S, s_0, A, T)$, where $S$ is a finite, non-empty set of states, $s_0 \in S$ is the initial state, $A$ is a finite set of actions, and $T: S \times A \rightarrow \mathcal{D}(S)$ is the transition function. 

\paragraph{Paths and Policies.}
An \emph{infinite path} is an infinite alternating state-action sequence $\tau = s_0 a_0 s_1 a_1 \ldots$ consistent with an MDP $\mathcal M$, i.e.\ where $s_0$ is the initial state and for all $i\in\N$: $T(s_i,a_i)(s_{i+1})>0$.
A \emph{finite path} (a.k.a. history) $h \in (S\times A)^\ast \times S$ is a finite prefix of an infinite path.
$\mathsf{FPaths}$ ($\mathsf{IPaths}$) denotes the set of all finite (infinite) paths.
A \emph{policy} $\pi \colon \mathsf{FPaths} \to \mathcal{D}(A)$  
selects actions.
Complementing an MDP $\mathcal M$ with a policy $\pi$ yields a Markov chain $\mathcal{M}^\pi$, which in turn induces a unique probability distribution over infinite paths $\Prob_\mathcal{M}^\pi$ (see \citealp[Chapter~10]{BK08}).

\paragraph{Objectives.}
An \emph{objective} $\Phi\colon \textsf{IPaths} \rightarrow \R$ maps infinite paths to real numbers.
For example, weighted reachability objectives (a.k.a. terminal cost) are defined by a tuple $(F,c)$ of a set of terminal states $F\subseteq S$ and a cost-function $c \colon F \to \R$.
Then, the value of an infinite path $\tau = s_0 a_0 \ldots$ is the cost of the first terminal state it reaches, i.e.\ $\Phi_{F,c}(\tau) \eqdef c(s_i)$ with $i=\min_{\{j\in\N\mid s_j\in F\}}$ (following the standard assumption that terminal states are reached almost surely, see \citealp{BS96}).
For an MDP $\mathcal{M}$ and policy $\pi$, an objective is a random variable $\Phi_\mathcal{M}^\pi$ on $\textsf{IPaths}$ with the associated probability measure $\Prob_\mathcal{M}^\pi$.
\ifarxivelse{\cref{app:ext-prelims}}{\cite[Appendix~C.1]{techreport}} formalizes this construction. Note that our results also apply to other objectives where the induced cost distribution has finite support, such as step-bounded expected reward and mean payoff (see \ifarxivelse{\cref{app:ext-prelims}}{\cite[Appendix~C.1]{techreport}}). 

\paragraph{From MDPs to Prospects.}
The random variable $\Phi_\mathcal{M}^\pi$ has $\mathsf{IPaths}$ as the set of outcomes.
Aggregating the paths that share the same terminal state, this induces a random variable (and hence prospect) with a finite outcome set (see \ifarxivelse{\cref{app:ext-prelims}}{\cite[Appendix~C.1]{techreport}} and~\citealp[Section III.1]{BCMW25}).
Consequently, we can apply any risk measure on $\Phi_\mathcal{M}^\pi$.

\paragraph{Problem Statement.}
Commonly, the goal is a policy $\pi$ minimizing the expected cost $\rmex(\Phi_\mathcal{M}^\pi)$. 
Replacing $\rmex$ with other risk measures $\rho$ yields \emph{risk-averse policy synthesis}: 
\[
    \argmin_{\pi} \rho(\Phi_\mathcal{M}^\pi).
\]

Thus, policy synthesis compares different policies (inducing probabilities) for a fixed objective (assigning costs). In terms of prospects, this means we compare prospects with a fixed $\vecx$ of outcomes (in our case: costs) and varying probabilities $\vecp$.
Note that by reducing policy synthesis to comparing prospects, we abstract away the sequential nature of MDPs, since we treat the selection of a policy as a static one-shot decision. 
Still, our classification and interpretation of the results is always with respect to policy synthesis for MDPs.

\begin{example}[MDPs]
    Our running example can be modelled as an MDP. 
    The circles in \Cref{fig:running-mdp} represent states, the edges actions and the transition function (where self-loops on terminal states are omitted). 
    All states except the initial state are terminal, with their costs equal to their labels.
    For this toy example, an optimal policy amounts to choosing a single action in the initial state according to some risk measure:
    Using worst-case yields \texttt{bicycle} as the best choice and using expected value prefers \texttt{highway}.
    Using entropic risk (with $\gamma=0.1$) to evaluate the policies choosing \texttt{bicycle}, \texttt{back roads} and \texttt{highway} yields risk scores of $50$, $49$, and $64$, respectively, such that \texttt{back roads} is preferred. See \ifarxivelse{\cref{app:running_example}}{\cite[Appendix~C.3]{techreport}} for more details.
\end{example}
\section{Analysis and Classification of Axioms}
\label{sec:axioms}

This section evaluates \emph{axioms} --- properties that a risk measure should satisfy --- regarding their suitability for risk-averse policy synthesis. 
We consider 21 established axioms from finance and decision theory and classify them as convincing (\Cref{sec:axioms-convincing}), controversial (\Cref{sec:axioms-controversial}), optional (\Cref{sec:axioms-optional}), or unsuitable (\Cref{sec:axioms-unconvincing}) for risk-averse policy synthesis, based on the following considerations:
First, an axiom is optional if satisfying or violating it does not affect the resulting optimal policy, but only the risk score.
Second, an axiom is unsuitable if its motivating argument does not apply to policy synthesis: 

\begin{remark}\label{rem:pol-synth-setting}
    In policy synthesis, the policy varies while the objective is constant. 
    Thus, the random variable itself ($\vecx$ in the prospect) is constant, while the associated probability measure ($\vecp$) varies.
\end{remark}

Consequently, if an axiom compares prospects with differing outcomes~$\vecx$ but equal probabilities~$\vecp$, its justification hardly transfers to policy synthesis.
Finally, we classify axioms as convincing if they apply to policy synthesis (see \cref{rem:pol-synth-setting} / \cref{sec:axioms-unconvincing}) and if they pose a requirement on the preference relation rather than an interpretability requirement on the score. While the axiom of independence satisfies these requirements, it is generally controversially discussed, and thus in the separate \cref{sec:axioms-controversial}. 

\Cref{fig:4_overview_axioms} summarizes all axioms we consider, their relationships, and their classification.
\ifarxivelse{\cref{app:all_axioms}}{\cite[Appendix~D]{techreport}} provides formal definitions, additional intuition, and proofs of the relationships. 
Here, we focus on the key results of the classification.

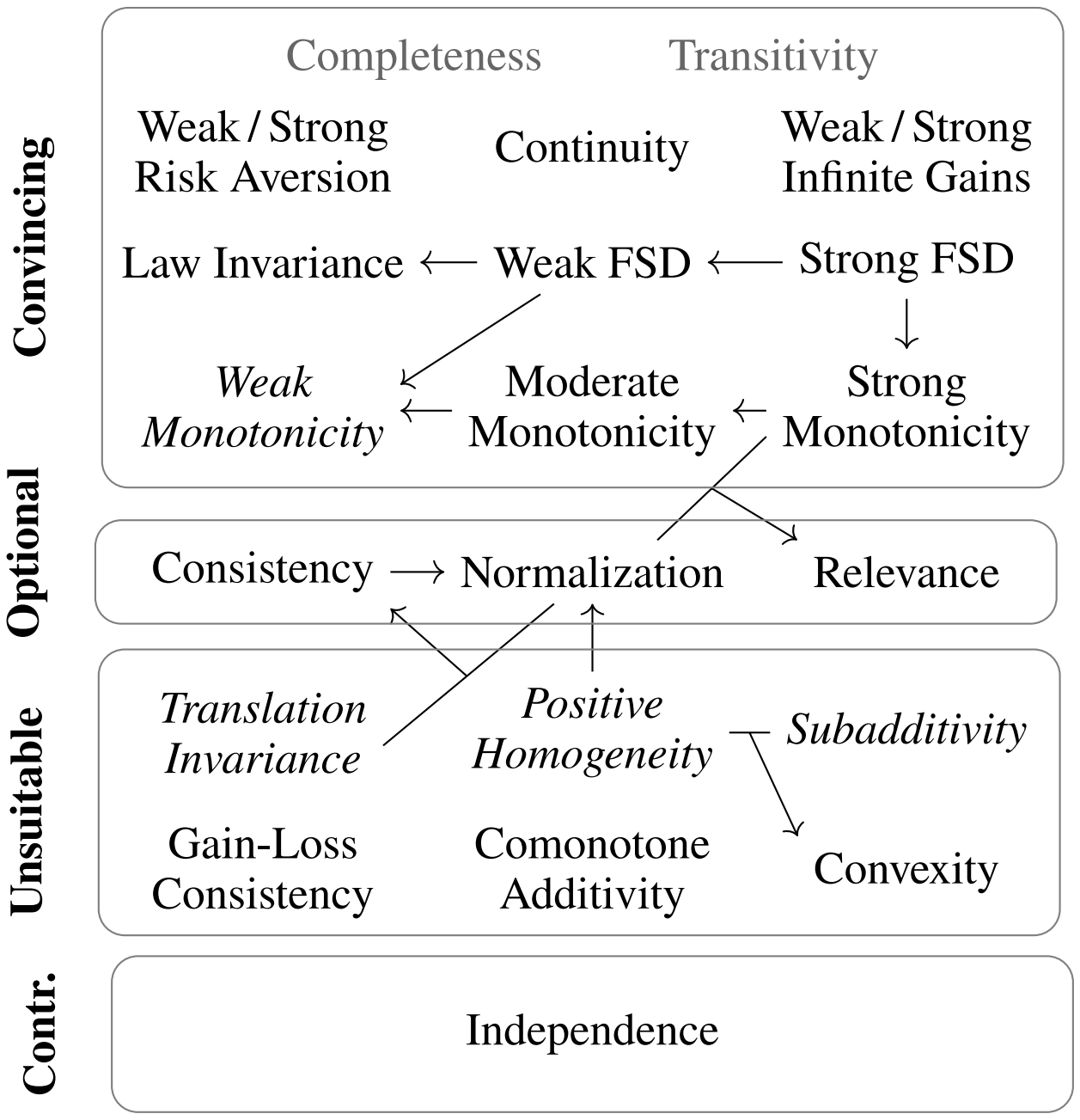
\begin{figure}[t]
    \centering
    \begin{tikzpicture}

\matrix [column sep=0.2cm,nodes={align=center}]
{
  & \node(row1) {\phantom{Completeness}};
  & \\
\node (riskav) {Weak\,/\,Strong \\ Risk Aversion}; 
  & \node(cont) {Continuity};
  & \node(infgain) {Weak\,/\,Strong \\ Infinite Gains}; \\[0.15cm]
\node(lawInv) {Law Invariance};
  & \node(weakFSD) {Weak FSD};
  & \node(strFSD) {Strong FSD}; \\[0.4cm]
\node[font=\itshape](weakMon) {Weak \\ Monotonicity};
  & \node(modMon) {Moderate \\ Monotonicity};
  & \node(strMon) {Strong \\ Monotonicity}; \\[0.5cm]

\node(consist) {Consistency};
  & \node(norm) {Normalization};
  & \node(rel) {Relevance}; \\[0.5cm]      
  
\node[font=\itshape](transinv) {Translation \\ Invariance};
  & \node[font=\itshape](posHom) {Positive \\ Homogeneity};
  & \node[font=\itshape](subadd) {Subadditivity}; \\[0.15cm]       
\node(gainloss) {Gain-Loss \\ Consistency};
  & \node(comoneadd) {Comonotone \\ Additivity};
  & \node(convex) {Convexity}; \\[0.5cm]
  & \node(indep) {Independence};
  & \\
};

\draw[->] (weakFSD) -- (lawInv); \draw[->] (strFSD) -- (weakFSD);
\draw[->] (modMon) -- (weakMon); \draw[->] (strMon) -- (modMon);
\draw[->] (strFSD) -- (strMon);
\draw[->] ([xshift=-0.4cm] weakFSD.south) -- ([yshift=0.2cm] weakMon.east);
\draw[->] (consist) -- (norm);
\draw[->] (posHom) -- (norm);

\draw[->] ([xshift=0.5cm] norm.north) -- ([yshift=-0.2cm] strMon.west) ($([xshift=0.5cm] norm.north)!0.5!([yshift=-0.2cm] strMon.west)$) -- (rel.north west);
\draw[->] ([yshift=-0.1cm] transinv.east) -- (norm) ($([yshift=-0.1cm] transinv.east)!0.4!(norm)$) -- (consist.south east);
\draw[->] (subadd) -- (posHom) ($(subadd)!0.5!(posHom)$) -- (convex.north west);

\node[block,fit=(indep),draw=gray,minimum width=7.4cm,minimum height=1.2cm] (contrBox) {};
\node[block,fit=(row1) (riskav) (strMon),draw=gray,minimum width=7.4cm] (convinBox) {};
\node[block,fit=(consist) (rel),draw=gray,minimum width=7.4cm] (optBox) {};
\node[block,fit=(transinv) (convex),draw=gray,minimum width=7.4cm,minimum height=2.2cm] (unsuitBox) {};

\node[text=black!60,anchor=west] (compl) at ($(convinBox.west |- row1)+(1.3cm,0)$) {Completeness};
\node[text=black!60,anchor=east] (trans) at ($(convinBox.east |- row1)-(1.3cm,0)$) {Transitivity};

\begin{scope}[font=\bfseries]
\node[left=0.8cm of contrBox,rotate=90,anchor=north] (contr) {Contr.};
\node[left=0.8cm of convinBox,rotate=90,anchor=north] (convin) {Convincing};
\node[left=0.8cm of optBox, rotate=90, anchor=north,xshift=0.15cm] (opt) {Optional};
\node[left=0.8cm of unsuitBox,rotate=90,anchor=north,xshift=-0.15cm] (unsuit) {Unsuitable};
\end{scope}

\end{tikzpicture}
    \caption{Overview of the 21 axioms we consider, as well as the fundamental properties completeness and transitivity. Boxes show our classification of the axioms (Contr.: controversial). 
    \emph{Italics} mark the \emph{coherence} axioms.
    Arrows represent implications, e.g., strong monotonicity and normalization together imply relevance. \ifarxivelse{\cref{app:all_axioms}}{\cite[Appendix~D]{techreport}} provides definitions for all axioms and proves all depicted implications.
    }
    \label{fig:4_overview_axioms}
\end{figure}

\subsection{Convincing Axioms}
\label{sec:axioms-convincing}

\paragraph{Fundamental Axioms.} 
We first discuss axioms that we consider fundamental to risk-averse decision making and applicable to policy synthesis, explaining their rationale.

\emph{Risk aversion} is commonly formalized as considering a (potentially risky) prospect~$X$ inferior to its (safer) expected value.
Denote by $\mathbb{E}(X)$ the constant prospect yielding the expected value of a prospect $X$.
A risk measure $\rho$ is \emph{strongly risk-averse} if certainly getting the expected value $\mathbb{E}(X)$ is strictly preferred over taking the gamble $X$, i.e.\ $\rho(\mathbb{E}(X)) < \rho(X)$ for all non-constant prospects and $\rho(\rmex(X)) = \rho(X)$ otherwise (\citealp[Definition 2.32]{FS16}).
Weak risk aversion is analogous, replacing $<$ with $\leq$ \cite[Definition~2.4.1]{Wak10}.
By definition, the expected value $\rmex$ is weakly, but 
not strongly risk-averse, always indifferent between a prospect and its expected value. 
Strong risk aversion is inherently necessary for risk-averse decision making to penalize the uncertainty in prospects.

\emph{Continuity} requires that a small change in the probability vector $\vecp$ (in policy synthesis: a small change in the policy $\pi$) only implies a small change in the resulting risk score. 
Continuity is both intuitive and mathematically advantageous.

\emph{Law invariance} prescribes that two prospects inducing the same probability distribution over costs receive the same risk score \citep[Definition~4.57]{FS16}. 
An example of a non law-invariant risk measure is $\rho(X) := x_1$: This treats the identically distributed $X = ((-20, 10), (0.5, 0.5)), Y = ((10, -20), (0.5, 0.5))$ 
differently.
Law invariance is usually explicitly required or implicitly assumed, as prospects and policies are typically evaluated solely based on their induced cost distribution. 

\emph{First-order stochastic dominance (FSD)} strengthens this requirement: Let $X,Y\in\mathcal{P}$ and overload $X,Y$ to also denote the induced random variables.
If $X$ weakly stochastically dominates $Y$ (i.e.\ $P(X \leq z) \leq P(Y \leq z)$ for all $z \in \R$), then weak FSD requires $\rho(X) \geq \rho(Y)$.
If the dominance is strong (i.e.\ additionally for some $z$, we have $P(X \leq z) < P(Y \leq z)$), then strong FSD prescribes $\rho(X) > \rho(Y)$. Intuitively, shifting probability mass to a preferred outcome should lead to a preferred prospect \cite[Section~2.7]{Wak10}. 
Strong FSD has been extensively analysed (see \ifarxivelse{\cref{app:axiom-conv}}{\cite[Appendix~D.1]{techreport}}) and is widely regarded as convincing, with \citet[p.~65]{Wak10} calling it a \enquote{hallmark of rationality}.
In our setting, a policy that shifts probability to a better outcome indeed should be preferred.

\paragraph{Surprisingly Weak: Monotonicity.} A risk measure is \emph{weakly monotonic} if $\rho(\vecx, \vecp) \leq \rho(\vecy,\vecp)$ whenever 
$\vecx \leq \vecy$ (point-wise) for two prospects $(\vecx, \vecp), (\vecy,\vecp) \in \mathcal{P}$. Moderate/strong monotonicity strengthen this to a strict inequality when all/some elements of $\vecx$ are strictly greater than $\vecy$. 
Monotonicity is a natural property, sometimes called \emph{dominance} in decision theory \citep{TK86}, and one of the classic \emph{coherence} axioms in finance \citep[Axiom~M]{ADEH99}.
Surprisingly, it is a poor fit for policy synthesis:
By \cref{rem:pol-synth-setting}, the cost vectors $\vecx,\vecy$ correspond to the fixed objective function, while the probability vector $\vecp$ (corresponding to the varying policy) is fixed in the monotonicity definitions.
Monotonicity thus requires that for a fixed policy, a decision maker prefers a better (cheaper) objective function.
This requirement is reasonable but beside the point for policy synthesis, and is thus less fundamental than in finance (see also \cref{sec:axioms-unconvincing}).
We nonetheless classify monotonicity as a property that a risk measure should satisfy, since it is implied by (and thus automatically satisfied when we require) the convincing property of strong~FSD.

\paragraph{Particular to MDPs: Robustness to Infinite Gains.}
While infinite costs, gains, or utilities are uncommon in financial risk management and decision theory, they regularly appear in policy synthesis, e.g., by paths collecting infinite reward in positive cycles. 
\citet[Remark~3.3]{BCMP24} highlight that entropic risk can provide meaningful risk scores even if a prospect can lead to infinite gains.
They deem this a desirable property for risk-averse policy synthesis, as even if one outcome is associated with infinity, one can have a clear preference order based on the remaining outcomes.
Further, a key motivation of risk-averse decision making is that the evaluation of a prospect should not be led astray by huge gains associated with tiny probabilities. 
We propose to capture this with the following axiom: 
Strong (weak) robustness to infinite gains requires that for all (some) prospects, even if there exists an outcome with infinite gains ($x_i = -\infty$, $p_i<1$), the risk score of the prospect is real-valued. See \cref{axiom:infGainsWeak} and \cref{axiom:infGainsStr} in \ifarxivelse{\cref{app:axiom-conv}}{\cite[Appendix~D.1]{techreport}} for the full formal definitions.

\subsection{Controversial Axioms}\label{sec:axioms-controversial}
\paragraph{Independence.} This axiom states that the preference order over two prospects (i.e.\ the ranking induced by $\rho$) remains unchanged if both prospects are modified to yield a shared result with the same probability: The preference is independent of shared outcomes.
For example, a person preferring to play football over tennis retains this preference order if both prospects are modified with an equal probability of the games being cancelled due to rain.
Most works in financial risk management and sequential decision making do not consider independence, even though it is one of the fundamental von Neumann Morgenstern axioms (\citealp{vNM53}; see also \ifarxivelse{\cref{app:axiom-conv}}{\cite[Appendix~D.1]{techreport}}).
The rationality of independence has been controversially discussed, because human decision making may violate it \cite{All53}. 
However, such violations can also be viewed as one of many cases where human decision making is irrational \citep[Section~6g]{Sav72}. 
Based on the extensive discussion in the literature (see \citealp{Pet21} and \ifarxivelse{\cref{app:axiom-conv}}{\cite[Appendix~D.1]{techreport}}), we consider independence controversial.
For policy synthesis, this axiom concerns changes to $\vecp$, specifically the relevant operation of mixing policies (see \cref{app:axiom-conv} for details).

\subsection{Optional Axioms}
\label{sec:axioms-optional}
\paragraph{Interpretability.}
Several axioms ensure that a risk score $\rho(X)$ has a natural interpretation beyond its ordinal use to rank prospects:
\emph{Consistency} requires that a constant prospect $c$ is assigned risk score $c$~\cite[Axiom P4]{BJ24}.
\emph{Relevance} ensures that if all costs are non-negative and some are positive, the risk score is greater than 0~\cite[Axiom~R]{ADEH99}.
These axioms aid interpreting the risk score, in finance typically as the amount one should additionally invest in a risk-free manner to offset the potential costs of a portfolio \citep[pp.~195-196]{FS16}, or more generally as the certainty equivalent \citep[Section~1.1]{Wak10}.
To achieve interpretability, some risk measures include explicit operations, like the renormalization $\gamma^{-1} \ln(...)$ in entropic risk (\cref{rm:entropicRisk}).
These axioms concern the numerical value of risk scores, but not the induced ranking of prospects.
Hence, as policy synthesis is about ranking policies, such renormalization is not necessary, as also observed by~\citet[Section 3.2]{BCMP24}. However, these axioms may still be useful in certain contexts, e.g., for bounds in a multi-objective setting, communicating risk, or to renormalize large risk scores for computability reasons.
Thus, we classify interpretability as optional.

\subsection{Unsuitable Axioms} \label{sec:axioms-unconvincing}

\paragraph{Impact of Setting.}
Some axioms are unsuitable to evaluate risk measures in policy synthesis because they formalize a property that is technically convenient rather than normatively compelling; see for example \textit{gain-loss consistency} (\ifarxivelse{\cref{app:axioms-unsuitable}}{\cite[Appendix~D.3]{techreport}}). More subtly, some axioms are unsuitable because the formal problem setting affects the interpretation and thus relevance of certain axioms: Recall from \cref{rem:pol-synth-setting} and the discussion of monotonicity above that in policy synthesis, the objective (and hence $\vecx$) is fixed and we search an optimal policy (via its induced $\vecp$).
In contrast, in financial risk management,
typically the probability distribution over future market states ($\vecp$) is fixed, and the decision concerns where to invest, and thereby the gains and losses ($\vecx$) associated with market states~\citep[Section~1.1]{FS16}.
Thus, many axioms from finance are \enquote{fixed-probability}, i.e.\ they concern only modifications of the cost vector $\vecx$ and enforce a particular relationship between prospects with certain differences in $\vecx$.

\paragraph{Fixed-Probability Axioms.}
The four well-established \emph{coherence axioms} \citep{ADEH99} started the axiomatic analysis of risk measures in finance (marked by italics in \Cref{fig:4_overview_axioms}). 
In the context of policy synthesis their definitions concern the objective function: 
\textit{Monotonicity} prefers an objective function that has strictly smaller costs. Next, if an objective function modifies all costs by an additive (\textit{translation invariance}) or multiplicative (\textit{positive homogeneity}) factor~$\alpha$, then the resulting risk score must be modified in exactly the same way, adding $\alpha$ or multiplying with $\alpha$.
\textit{Subadditivity} requires that if two objective functions are added, the resulting risk score must be smaller than the sum of the risk scores for the individual functions. 
Similarly, \textit{convexity} prescribes that mixing objective functions must lead to a smaller risk score than mixing the risk scores of the individual objective functions, and \textit{comonotone additivity} enforces equality when adding comonotone objective functions \citep[Definitions~4.4 and 4.82]{FS16}.

\paragraph{Explanation of Unsuitability.}
While monotonicity has a reasonable interpretation in policy synthesis, the other axioms just listed enforce a strict relationship for a situation that is not of interest in policy synthesis, namely modifying the objective function.
Concretely, the justification for subadditivity is that it leads to diversification of investments
\citep{ADEH99}.
This has no analogue justification in policy synthesis, where subadditivity means that a decision maker would rather play in an MDP with two objective functions added than sequentially playing in two MDPs with the separate objective functions. 
The question of whether to mix or sequentialize objective functions does not appear in policy synthesis. 
This argument extends to convexity and comonotone additivity. Similarly, translation invariance and positive homogeneity enforce an unnecessarily strict relation between risk scores for certain objective functions.
\citet[Discussion~1]{MP20} also question the applicability of subadditivity and comonotone additivity due to their lack of clear interpretation in policy synthesis, but they do not derive the underlying reason that also extends to other fixed-probability axioms.  
Overall, while fixed-probability axioms are well-established in financial risk management and hence often referenced in other disciplines, they lack a clear interpretation in policy synthesis (see \ifarxivelse{\cref{app:axioms-unsuitable}}{\cite[Appendix~D.3]{techreport}} for an extended discussion).
Thus, for this application, their satisfaction is irrelevant.

Moreover, positive homogeneity, subadditivity, and comonotone additivity have also been criticized in finance: They enforce a (sub)linear relationship of cost and associated risks.
However, large costs may require superlinear risk growth, e.g., due to liquidity risks \citep{FS02}. 
\section{Results}\label{sec:4-title}

\subsection{Axiomatic Characterization}
\label{sec:results}

We determined for all combinations of 8 risk measures (see \cref{sec:risk_measures}) and 21 axioms (see \cref{fig:4_overview_axioms}) whether they are satisfied or violated.
\cref{tab:small_table} provides a condensed overview of the most important results, with the full table in \ifarxivelse{\cref{app:all_results}}{\cite[Appendix~A]{techreport}}.

\begin{prop}
    For every considered combination of risk measure and axiom, \cref{tab:small_table} and the extended table in \ifarxivelse{\cref{app:all_results}}{\cite[Appendix~A]{techreport}} correctly report whether the axiom is satisfied.
\end{prop}
\begin{proof}[Proof Sketch]
    For all table cells, \ifarxivelse{\cref{app:all_proofs}}{\cite[Appendix~E]{techreport}} provides self-contained proofs or points to sources with formal proofs.
    We highlight that many combinations were not covered by prior work, mainly when combining risk measures from finance with axioms from decision theory and vice versa.
    In particular, proofs regarding risk aversion and continuity of the discrete CVaR function were technically involved.
    Moreover, although it is well known that CPT satisfies continuity and strong FSD but violates independence, formal proofs were missing in the literature.
\end{proof}

\subsection{Analysis of Table 1}
\label{sec:discussion}
\paragraph{Outline.}
\cref{tab:small_table} cannot be evaluated simply by counting check marks: Not all axioms matter equally, and some axioms are intentionally violated, for example because they are controversial or because a risk measure was created with a different intention.
Thus, we first discuss for each risk measure the most relevant implications of the axioms it satisfies or violates, before ending on the resulting recommendations.

\paragraph{Worst Case and Expected Value.} Using the worst case as a risk measure is usually seen as overly conservative \citep{BJ24}. Still, the worst case satisfies surprisingly many axioms, including all coherence axioms and all axioms investigated by \citet{MP20} -- confirming again that the axioms they consider are not sufficient for policy synthesis. However, crucially, it violates (i) continuity and independence, hence not reacting to policy changes in a principled way, and (ii) strong FSD, as it does not take into account the shape of the distribution, but only the worst outlier. 
On the other end of the risk-aversion spectrum, expected value satisfies almost all axioms we consider, which is consistent with its status as the standard way of evaluating prospects.
Unfortunately, it is not strongly risk averse, which is precisely the key motivation of this paper. 

\paragraph{Entropic Risk.}
Entropic risk satisfies all axioms we consider except positive homogeneity, subadditivity, and comonotone additivity. 
As these axioms enforce a linear relationship of costs and risk score, entropic risk intentionally violates them: It allows the risk score to grow superlinearly as costs increase. 
Further, the violated axioms are fixed-probability, so their justification from finance does not transfer to policy synthesis.
Interestingly, entropic risk is one of two risk measures (the other being worst case) that are strongly robust to infinite gains. 
Overall, entropic risk violates no important axioms and is the only risk measure to satisfy all convincing ones.

\paragraph{VaR and CVaR.}
VaR is well-known for not being coherent since it is not subadditive, 
which motivated the development of CVaR \citep{AT02}. 
While coherence is not relevant for policy synthesis, VaR is also not even weakly risk averse: Strikingly, VaR can hide extreme costs, with the most radical example being that it can assign a finite risk score to a prospect with infinite cost. 
So while VaR satisfies interpretability axioms and has been called an \say{easy-to-understand method for quantifying market risk} \citep[p.~xxii]{Jor01}, it exhibits unintuitive behaviour.
Furthermore, similar to WC, VaR only reports a single value of the distribution as risk score, thus not meaningfully taking the whole distribution into account. As a result, it violates independence and strong FSD.
CVaR fixes some of these problems and has replaced VaR as the standard risk measure in finance~\citep{WZ21}, but it still violates independence and strong FSD. Thus, it shares the core limitation of worst case and VaR: CVaR is blind to the shape of the distribution outside a critical region.

\paragraph{Variance and Mean-Variance.}
Variance has a different notion of risk, evaluating the uncertainty of a prospect instead of its costs. 
Interestingly, variance is strongly risk-averse: The common notion of risk aversion as a preference for the expected value $E(X)$ over the corresponding bet $X$ captures both downside risk, i.e.\ weighing potential losses more strongly, as well as variability. 
Nonetheless, this notion of risk as uncertainty leads to violation of many other axioms such as monotonicity and FSD: Variance prefers a guaranteed high cost over uncertainty between different low costs. 
Although variance violates the interpretability axioms of consistency and relevance, it still has a clear interpretation.
Mean-variance combines expectation and variance, penalizing both high costs and uncertainty. 
However, this loses the good axiomatic properties of expectation, as the resulting risk measure fails to satisfy FSD, independence, and even weak monotonicity.
In particular, optimizing mean-variance can induce the undesirable behaviour of actively minimizing gains in order to reduce variance \citep[Section 4.3]{PSB22}.
We emphasize that merging risk measures into a single function is to be avoided: 
Instead of achieving \enquote{the best of both worlds}, it can lead to subtle drawbacks, introduces an arbitrary hyper-parameter to weight the risk measures, and loses interpretability of the resulting number.

\paragraph{CPT.}
CPT is \emph{descriptive}, aiming to capture actual human decision making under risk, not \emph{normative}, prescribing how a rational decision maker should behave.
Thus, by design, it violates many axioms: 
The S-shaped utility function leads to a violation of risk aversion, since humans tend to be risk seeking for example when facing high-probability losses, and to a violation of most coherence axioms.
Similarly, a key motivation of CPT was accommodating violations of independence as observed in human decision making~\citep{TK92}. 
Interestingly, CPT improves on the earlier prospect theory \citep{TK79} specifically to satisfy strong FSD: The axiom was considered too fundamental to give up. 
Although not without limitations \citep{Glo21}, CPT is still the most influential theory on human decision making under risk \citep[p.~2]{Wak10}, and hence might be a good choice to simulate human behaviour. 

\subsection{Recommendations}

\paragraph{Entropic Risk.}
Entropic risk satisfies all convincing axioms and the only violations are intentional.
Thus, it is a good default choice as risk measure for policy synthesis. 
Interestingly, for any weakly monotone translation-invariant risk measure of the form $u^{-1}(\rmex(u(X)))$ with a strictly increasing continuous utility function $u$, this utility function is either linear or exponential~\cite[Example 4.13]{FS16}.
Thus, to ensure high costs are penalized properly, choosing the exponential utility function $u(x) = e^{\gamma x}$ is a well-founded choice.
The risk aversion factor $\gamma$ offers flexibility, but also needs to be carefully chosen so that the risk measure behaves meaningfully for the relevant part of the cost domain; for large costs, the exponential penalties can become so large that they lead to unintuitive behaviour.
We highlight that our recommendation effectively argues in favour of expected utility theory with a risk-averse utility function, aligning with what many decision theorists have argued for centuries~\cite[Section 2]{Pet21}.

\paragraph{Principled Combinations of Risk Measures.}
The other risk measures are unsuitable as a stand-alone choice for making risk-averse decisions, as they violate fundamentally convincing axioms, most often strong FSD, sometimes strong risk aversion, and often the generally controversial but for policy synthesis potentially desirable axiom of independence.
Nonetheless, worst case, VaR, CVaR and variance are attractive because they have a clear (albeit possibly hard to intuit) interpretation and capture a particular notion of risk.
When interested in controlling this type of risk, one can combine these risk measures with others that compensate for their disadvantages.
However, as the analysis of mean-variance shows, merging risk measures into a single function has severe disadvantages.
We instead recommend a principled multi-objective combination, as done by e.g., \citet{BCFK16,RRS17,KM18}, in order to obtain a \emph{Pareto frontier}: the set of trade-offs where improving one risk measure necessarily worsens another.
Thus, in contrast to a single, arbitrarily weighted score, multi-objective combinations preserve interpretability and axiomatic properties of the individual risk measures.

\paragraph{Limitations.} 
Our framework evaluates the policy-induced distributions statically, i.e. as an initial one-shot decision between different policies. 
We do not investigate nested risk formulations such as nested variants of entropic risk \citep{HPG23} or CPT \cite{lin2018probabilistically} as well as criteria regarding these risk formulations, such as time consistency \citep{Rus10}.
Moreover, there are other relevant criteria when choosing a risk measure, importantly the complexity of optimal policies (necessity of history-dependence or randomization) as well as computational complexity and practical efficiency.
Finally, we highlight that most risk measures use parameters to modify the degree of risk aversion, such as the risk aversion factor $\gamma$ in entropic risk or the threshold $t$ in VaR and CVaR. 
Our axiomatic analysis investigates all possible values of such parameters, and we do not provide recommendations on how to choose them for a given application.

\section{Conclusion}
We have synthesized research on risk-averse decision making from different fields, evaluated 21 axioms regarding their suitability for policy synthesis, and axiomatically analysed 8 risk measures.
We concluded that not all axioms are equally relevant for this application and that their justification does not necessarily transfer between problem settings.
We recommend entropic risk as default risk measure for policy synthesis, and a principled multi-objective combination when desiring the notion of risk captured by a particular risk measure.
Future work includes analysing further risk measures (e.g.\ entropic VaR \citep{Ahm12}) or axioms (e.g.\ those used to axiomatically characterize CVaR~\citep{WZ21}).
Further, there are fundamental questions of how to evaluate risk when considering more expressive formalizations of objectives or systems:
For objectives, we are not aware of any axioms characterizing sensible multi-objective combinations of risk measures.
For systems, more realistic models like robust MDPs \cite{DBLP:journals/ior/NilimG05} contain not only uncertainty \emph{in} the transition probabilities, but also uncertainty \emph{about} the transition probabilities.
While there are works that axiomatically investigate this type of uncertainty~\cite[Part III]{Wak10}, so far they focus on \textit{describing} human decision making, not normatively \textit{prescribing} optimal policies for (sequential) decision making.

\section*{Declaration of AI Usage}
All results of this paper, including but not limited to ideas, discussion, recommendation, and proofs, were created by humans.
AI was used locally to improve the language.

\section*{Acknowledgments}

This work has been supported by the German Research Foundation through the Cluster of Excellence “Machine Learning - New Perspectives for Science" (EXC 2064/1 number 390727645),
DFG Project 560788681, the International Max Planck Research School for Intelligent Systems
(IMPRS-IS), the ERC Starting Grant 101077178 (DEUCE), the ERC CoG 863818 (ForM-SMArt), and the Austrian Science Fund (FWF) 10.55776/COE12.

\bibliography{mybib_AAAI}

\ifarxivelse{
\appendix

    \begin{landscape}
    \vspace{1em}
        \section{Summary Including All Axioms}
        \label{app:all_results}
        
\vspace{2em}
    \begin{table}[h]
        \centering
        \rowcolors{2}{gray!15}{white}
\begin{tabular}{@{}l|cccccc|c@{}}
\toprule
& \multicolumn{6}{c}{\textbf{Convincing}}
& \multicolumn{1}{|c}{\textbf{Controversial}}
\\
\cmidrule(lr){2-8}
Risk measure & Risk aversion & Continuity & Law invariance & FSD & Monotonicity & Infinite gains & Independence  \\ \midrule
Worst case & strong & \xmark & \cmark & weak & moderate & strong & \xmark \\
Expectation  & weak & \cmark & \cmark & strong & strong & \xmark & \cmark \\
Entropic risk & \textgreen{strong} & \cmark & \cmark & strong & strong & strong & \cmark \\
VaR & \xmark & \xmark & \cmark & weak & moderate  & weak & \xmark \\
CVaR  & strong & \cmark & \cmark & weak & moderate  & weak & \xmark \\
Variance & strong & \cmark & \cmark & \xmark & \xmark  & \xmark & \xmark \\
Mean-variance & strong & \cmark & \cmark & \xmark & \xmark  & \xmark & \xmark \\
CPT   & \xmark & \cmark & \cmark & strong & strong  & \xmark & \xmark \\ \bottomrule
\end{tabular}

        \vspace{2em}
        \rowcolors{2}{gray!15}{white}
\begin{tabular}{@{}l|ccc|cccccc@{}}
\toprule& \multicolumn{3}{c|}{\textbf{Optional}} & \multicolumn{6}{c}{\textbf{Unsuitable}} \\
\cmidrule(lr){2-10}
Risk measure & Normalization & Consistency & Relevance & \begin{tabular}[c]{@{}l@{}}Gain-Loss\\ Consistency\end{tabular} & \begin{tabular}[c]{@{}l@{}}Translation\\ invariance\end{tabular} & \begin{tabular}[c]{@{}l@{}}Positive\\ homogeneity\end{tabular} & Subadditivity & Convexity & \begin{tabular}[c]{@{}l@{}}Comonotone\\ additivity\end{tabular}   \\ \midrule
Worst case & \cmark & \cmark & \cmark & \cmark & \cmark & \cmark & \cmark & \cmark & \cmark \\
Expectation & \cmark & \cmark & \cmark & \cmark & \cmark & \cmark & \cmark & \cmark & \cmark \\
Entropic risk & \cmark & \cmark & \cmark & \cmark & \cmark & \xmark & \xmark & \cmark & \xmark \\
VaR & \cmark & \cmark & \xmark & \cmark & \cmark & \cmark & \xmark & \xmark & \cmark \\
CVaR & \cmark & \cmark & \cmark & \cmark & \cmark & \cmark & \cmark & \cmark & \cmark \\
Variance & \cmark & \xmark & \xmark & \xmark & \xmark & \xmark & \xmark & \cmark & \xmark \\
Mean-variance & \cmark & \cmark & \cmark & \xmark & \cmark & \xmark & \xmark & \cmark & \xmark \\
CPT & \cmark & \xmark & \cmark & \cmark & \xmark & \xmark & \xmark & \xmark & \xmark \\ \bottomrule
\end{tabular}

        \caption{The results of our axiomatic analysis, including 8 risk measures (see \cref{sec:2-risk-measures}) and 21 axioms (see \cref{app:all_axioms}).
        For every combination, we indicate whether a risk measure satisfies (\cmark) or violates (\xmark) an axiom; for axioms with strong / moderate / weak variants, we indicate the strongest satisfied variant.
        }
        \label{app:tab:complete_table}
    \end{table}
    \end{landscape}
\paragraph{Full Axiomatic Characterization.}
\cref{app:tab:complete_table} provides the full results of the axiomatic characterization, including 8 risk measures employed in sequential decision making and 21 axioms used to characterize them in finance and decision theory.

\paragraph{Appendix Summary and Outline.}
We now provide an outline of this extensive appendix.
\begin{itemize}
    \item \cref{app:RW} provides an extensive overview of related work,  in particular pointing to many historically significant or pedagogically valuable sources in decision theory and behavioural economics as well as financial risk management.
    \item \cref{app:ext-prelims-title} complements \cref{sec:2-title}.
    First, \cref{app:ext-prelims} provides more technical details on prospects, Markov decision processes, and their connection; in particular, we comment on notational differences between the fields.
    Then, \cref{app:ext-risk-measures} provides more details on the intuition and variants of the considered risk measures.
    \item \cref{app:all_axioms} complements \cref{sec:axioms}: It provides formal definitions and extended motivation for all axioms and gives self-contained proofs for the relations between the axioms depicted in \Cref{fig:4_overview_axioms}.
    \item \cref{app:all_proofs} provides the main technical contribution: the proofs for the axiomatic characterization.
    For almost every combination of risk measure and axiom, we provide a formal proof. This is in order to be self-contained and accessible, and since proofs in related works often use different semantics and very different notation. For a few select cases of previously known results (detailed in \cref{app:all_proofs}), we reference related work, as adding the proof here would have amounted to essentially copying their long technical arguments.
    For each risk measure, we clearly differentiate which facts were previously known and which proofs are new.
    The most technically challenging proofs are continuity and moderate monotonicity of discrete CVaR, and satisfaction of strong FSD for CPT.
\end{itemize}

\section{Extended Related Work}
\label{app:RW}

We give an overview of risk-averse decision making as it is discussed in decision theory (\cref{app:RW_decision_theory}), financial risk management (\cref{app:RW_finance}), and in the context of risk-averse policy synthesis, specifically in formal verification, machine learning, and robotics (\cref{app:RW_pol_synth}).

\subsection{Decision Theory and Behavioural Economics}
\label{app:RW_decision_theory}

We recommend \citet{Pet21} for a concise overview of standard decision theory. The most popular decision theory for \textit{rational choice} in the face of risk is called \textit{expected utility theory} and dates back to contributions by Pascal, Bernoulli and Cramer in the late 17th and early 18th century \citep{Pet21}. 
It was famously axiomatized by \citet[Chapter~3; originally in the second edition in 1947]{vNM53}, and we discuss their axioms of \textit{transitivity}, \textit{completeness}, \textit{independence} and \textit{continuity} in \cref{sec:axioms}. This is not the only axiomatization of expected utility \citep{Pet21}, but by far the most prominent one. While these axiomatizations contributed to establishing expected utility as a popular \emph{normative} model for decision making, it is not an adequate \emph{descriptive} theory \citep{Tve75}: It does not capture how humans behave in practice, since human decisions are frequently guided by biases and imperfect heuristics (\citealp{Kah11}; \citealp{Eva21}). In this regard, \textit{cumulative prospect theory} (CPT) by \citet{TK92} is the most influential model for \textit{human} decision making under risk. We refer to \citet{Wak10} for an accessible and thorough treatment of CPT and related theories, and to \citet{Glo21} for a concise, less technical introduction and a discussion of its relevancy today. CPT has also been axiomatized in different ways (e.g. \citealp[Appendix]{TK92}; \citealp[Theorem~6.3]{WT93}; \citealp[Theorem~12]{KW03}; \citealp[Theorem~12.3.5]{Wak10}).

\subsection{Financial Risk Management}
\label{app:RW_finance}

In financial risk management, \citet{ADEH99} were the first to propose axioms for risk measures used in finance by introducing the influential idea of \textit{coherent risk measures}. This was followed by the axiomatic characterization of a more general class of risk measures called \textit{convex risk measures}, which, according to \citet{GKL10}, was achieved independently by \citet{FS02}, \citet{FG02}, and \citet{HK04}. These axiomatic characterizations contributed to exposing the shortcomings of \textit{value at risk} (VaR) \citep{Jor01} as an incoherent risk measure \citep{ADEH99}, a formerly industry-wide standard to measure risk in banking \citep[Section~1.2.1-1.2.2]{MFE15}.  
As a result, alternative risk measures gained more popularity, such as the coherent \textit{conditional value at risk} (CVaR) (\citealp{RU00}; \citealp{AT02}), which has also been axiomatized \citep{WZ21}, the convex \textit{entropic risk} \citep{FK11}, and the coherent \textit{entropic value at risk} \citep{Ahm12}. Another classical risk measure in finance is \textit{mean-variance}, which was established by \citet{Mar52} as part of \textit{modern portfolio theory} to compare investment portfolios. We also refer to \citet[Chapter~4]{FS16}, \citet[Chapter~2, Chapter~8]{MFE15}, and \citet{FMP18} for other financial risk measures. 

Our work investigates multiple well-known risk measures from finance, namely value at risk (VaR), conditional value at risk (CVaR), entropic risk, variance and mean-variance. We chose them because they are well-established and historically significant, because they exemplify different traditions of measuring risk and are thus associated with different sets of axioms, and because they all have been studied with respect to their application in model checking.

\subsection{Risk-Averse Sequential Decision Making}
\label{app:RW_pol_synth}

\paragraph{Risk Aversion in Machine Learning and Robotics.}
Risk-averse sequential decision making on MDPs has been studied in
reinforcement learning and robotics (\citealp{GF15}; \citealp{AOSCSM16}), for example in safe exploration
\citep{PS14}.
Several risk measures have been discussed with respect to distributional reinforcement learning \citep[Sections~7.6-7.8]{BDR23}, where the full return distribution is learned and then a functional is required to act on it. In particular, \citet{BDR23} discuss CVaR and variance-based choices. 
If the learned distributions are represented by finitely many atoms, they are prospects in our sense. However, distributional RL typically applies the risk measure per state during greedy action selection, i.e. in the nested rather than the static form we consider. Transferring our classification to this setting requires further study. See also \citet{Rus10} and \citet{HPG23} for nested risk measures.

Different risk measures have also been analyzed as optimization criteria for stochastic gradient descent in reinforcement learning, for instance CVaR \citep{TGM15} and CPT \citep{RNCP21}. Similar ideas appear elsewhere of machine learning, for example using CVaR in the formal verification of Bayesian neural networks \citep{ZWGRAK24}.

\paragraph{Risk Measures in Strategy Synthesis.}
Strategy synthesis for MDPs is a well-established problem (e.g. \citealp[Chapter~10]{BK08}), where the expected value is traditionally used to compare different strategies. Several works replace the expectation with a risk measure: Among the first to study this problem were \citet{HM72},  \citet{Jaq73}, and later by \citet{MFHCF97} all using risk measures reminiscent of entropic risk.
Over the last years, the problem has received growing attention (see \citealp{BJ24} for a recent overview), usually with a focus on the resulting computational properties when using a risk measure for policy synthesis on MDPS: Studied risk measures include mean-variance and its variants (\citealp{FKL89}; \citealp{MT11}; \citealp{BCFK16}; \citealp{PSB22}; \citealp{MMX23}; \citealp{BPS24}), value at risk and other quantile-based measures \citep{UB13},  conditional value at risk (\citealp{BO11}; \citealp{CG14}; \citealp{CTMP15}; \citealp{CCP16}; \citealp{KM18}; \citealp{Meg22}; \citealp[Section~7.8]{BDR23}; \citealp{EPF24}), cumulative prospect theory (\citealp{CT18}; \citealp{ESMP18}; \citealp{RNCP21}; \citealp{BCMW25}), and, more recently, entropic value at risk \citep{HPG23, SPG25}. 
The same approach has also been applied to stochastic games, a generalization of MDPs, for example using entropic risk \citep{BCMP24}.
There are also proposals for risk measures on MDPs and games that do not directly adapt any well-established risk measures from other fields, for example \textit{one-switch utility functions} \citep{LK05} or \textit{beyond worst-case synthesis} \citep{BFRR16}. 
This research usually focuses on the resulting computational properties when applying these risk measures to MDPs. While this is of course a crucial aspect of choosing a good risk measure, our work shifts the focus to the fundamental axioms that a risk measure on MDPs should fulfill. 

\paragraph{Axiomatic Approaches.} Regarding axiomatic approaches, \citet{MP20} discuss the applicability of axioms from finance to robotics and provide an overview of which popular risk metrics satisfy which axioms. This paper was an important inspiration for our research: The authors only consider six axioms, all of which are fulfilled by several of the considered risk measures, most notably even when using the expected cost or the worst case as a risk measure. Thus, while these six axioms may constitute the bare minimum of what a risk measure should fulfill, they are clearly not sufficient to exclude risk measures that are generally recognized as unsuitable, such as the worst case. 
Our work
improves upon theirs by exploring what further axioms are needed to distinguish these risk measures 
and to formalize their respective advantages and disadvantages. Moreover, we confirm a suspicion already expressed by \citet[Discussion~1]{MP20}, formally explaining why some of the finance axioms do meaningfully transfer to MDPs.
\section{Extended Preliminaries}\label{app:ext-prelims-title}

\subsection{Prospects and Markov Decision Processes}\label{app:ext-prelims}

\paragraph{Cost or Reward Interpretation.}
We interpret the value vectors $\vecx$ of prospects as vectors of costs, such that smaller values $x_i$ are preferable, and the values $\rho(X)$ as risk scores, such that smaller scores $\rho(X)$ are also preferable. 
Instead, one can also interpret $\vecx$ as rewards and thus prefer a large $\rho(X)$, as that indicates a large reward.
One can easily switch between this interpretations, essentially by multiplying costs and risk scores with -1.
Then, high numbers corresponds to high gains, and high risk scores correspond to high potential gains of a prospect.

Our rationale for using cost interpretation is that this allows us to state axioms in their most common form. 
For example, this allows us to use the well-known axioms of subadditivity (\cref{axiom:subadd}) and convexity (\cref{axiom:convex}) in their original form instead of having to adjust them (through multiplication with -1 and hence inversion of the inequalities) to superadditivity and concavity.

\paragraph{The Probability Measure $\Prob_\mathcal{M}^\pi$.}
Intuitively, executing an MDP amounts to starting in the initial state and then repeating the following process: Choose an action and sample a successor according to the transition function.
In this way, we obtain an infinite path.
A policy $\pi$ (a.k.a. scheduler, strategy) resolves all non-deterministic choices by choosing a distribution over actions for every finite prefix of a path that has been executed so far.
This naturally associates every finite path with a probability.
To obtain the probability measure $\Prob_\mathcal{M}^\pi$ on infinite paths, we employ the standard cylinder set construction~\cite[Chapter 10]{BK08}.

\paragraph{Technical Notes.}
Firstly, we assume w.l.o.g. that all actions are available in all states; this can be achieved by simply adding a transition to a dedicated sink state upon playing an unavailable action.
Secondly, we define policies in their most general form: with memory (a.k.a. history-dependent) and potentially randomizing the chosen action. 
The most intuitive class of memoryless deterministic policies simply choose a single action based on the last state of the path.
However, this simple class is not sufficient for optimizing some of the considered risk measures such as CPT~\cite{BCMW25}, which is why we employ the most general definition.
Thirdly, for weighted reachability objectives to be well-defined, we require a definition for what happens if a path does not reach a terminal state.
In the main body, we follow the standard assumption that a terminal state is reached almost surely under all policies, giving the undefined paths measure 0, see e.g.\ \citet[Chapter 4]{BS96}.
Alternatively, one can assign a particular value, such as $0$ when considering rewards (as done in~\citealp{BCMW25}) or infinity when considering costs (see~\citealp[Section 10.5.1]{BK08}).

\paragraph{The Random Variable $\Phi_\mathcal{M}^\pi$.}
Recall that an \emph{objective} $\Phi\colon \textsf{IPaths} \rightarrow \R$ maps infinite paths to real numbers. Thus, together with a probability measure $\Prob_\mathcal{M}^\pi$ over infinite paths, we obtain a random variable.
Naturally, the probability measure depends on the MDP as well as the chosen policy, which is why the random variable $\Phi_\mathcal{M}^\pi$ is annotated with $\mathcal{M}$ and $\pi$. 
Note that the image of the random variable is infinite, since its domain \textsf{IPaths} is infinite. However, our definition of prospects assumes the associated random variable to yield finitely many outcomes as represented by $\vecx$: Formally, for $\Omega = \{\omega_1, ..., \omega_n\}$, $\vecx$ describes a random variable $X$ such that $x_i = X(\omega_i)$.
Thus, we redefine $\Phi_\mathcal{M}^\pi$ based on the values that it maps to; for weighted reachability objectives, there are only finitely many such numbers, and thus we obtain a random variable with finite support.
Formally, we let the set of outcomes be $\Omega = \Phi(\textsf{IPaths})$
, i.e.\ the image of $\Phi$ on $\textsf{IPaths}$. As probability measure, we use $\Prob_\mathcal{M}^\pi(n) = \Prob_\mathcal{M}^\pi(\{\rho\in\mathsf{IPaths} \mid \Phi(\rho) = n\})$. The set $\{\rho\in\mathsf{IPaths} \mid \Phi(\rho) = n\}$ is measurable for all standard objectives \citep[Chapter~10]{BK08}.
In this way, we obtain a random variable over a finite set for all objectives $\Phi$ with a finite image on $\textsf{IPaths}$.
The redefined probability space and random variable allow us to capture the probability to obtain a certain cost as result of executing the MDP.
In particular, applying any aggregation function\footnote{In fact, this implicitly assumes that the aggregation function satisfies the axiom of \emph{law invariance} (\cref{axiom:lawInv}). However, as we argue in \cref{sec:axioms-convincing}, law invariance is an fundamental and convincing property, and every risk measure we consider in this work and are aware of satisfies it.}
(such as expectation) to the random variable over real numbers leads to the same result as applying the aggregation function to the random variable over infinite paths. 

\paragraph{Extension to Other Objectives.}
The construction of $\Phi_\mathcal{M}^\pi$ is generic and can be applied to any objective.
However, our definition of prospects and our analysis concerns only prospects with a finite set of outcomes.
Thus, our axiomatic analysis extends to every objective with a finite image.
This includes reachability, safety, linear temporal logic, weighted reachability, step-bounded cumulative cost and long-run average cost (a.k.a. mean payoff), see e.g.\ \citet[Section 2.2]{Meg21} for definitions. Mean payoff is included here since it can be reduced to weighted reachability (e.g. \citealp{BCMW25}), so the induced distribution has finite support.

\paragraph{Connection between the Random Variable $\Phi_\mathcal{M}^\pi$ and Prospects.} 
Using the above construction, instead of using $\Phi_\mathcal{M}^\pi$ as random variable over (uncountably many) infinite paths, we have overloaded it to also be a random variable over (a finite set of) real numbers. Thus,  its image, i.e.\ the set of values the random variable can take, is also finite.
Policy synthesis searches a policy that optimizes the aggregated value of this random variable, where the aggregation typically is done using expectation~\cite{Puterman}, but in risk-averse policy synthesis risk measures are applied instead, as in the works in \cref{app:RW_pol_synth}.
Thus, \textit{from the MDP side}, we are interested in finding a policy that optimizes the aggregated value of a random variable with finite support.
\textit{From the side of prospects,} a prospect corresponds to a random variable with finite support.
Risk measures map a prospect to real numbers, thus naturally corresponding to the aggregation functions.

This connection is implicitly present in all the cited works on risk-averse analysis of MDPs. 
However, we highlight it explicitly for two reasons:
Firstly, it allows to identify implicit assumptions such as the assumption that the aggregation function (risk measure) satisfies law invariance.
Secondly and more importantly, clearly identifying this connection is the basis for \cref{rem:pol-synth-setting} and the identification of several axioms as unsuitable for policy synthesis (\cref{sec:axioms-unconvincing}).
It clarifies that policy synthesis fixes an objective (and hence $\vecx$), while optimizing the policy, which induces the probability measure $\Prob_\mathcal{M}^\pi$ and thus the probability distribution over outcomes $\vecp$. On the other hand, in finance $\vecp$ is fixed, corresponding to the probability of future market states, and $\vecx$ is optimized, corresponding an investment portfolio that yields gains or losses respectively for the different market states.
This explains why axioms originating in financial risk management that pertain only changes in $\vecx$ lack a natural interpretation in the setting of policy synthesis.

\paragraph{Notation in Finance and Policy Synthesis.}
This difference also explains why the notation between the different disciplines varies so much. In finance, the notation is highly standardized between different sources: Risk measures are functions on random variables (e.g. \citealp{FS16}). In decision theory, the notation is less unified but a risk measure, or decision function, usually evaluates a lottery, which comprises both a set of values as well as the associated probabilities (e.g. \citealp{Wak10}). Finally in policy synthesis, the notation unfortunately differs a lot between different sources, with risk measures being defined on random variables (e.g. \citealp{KM18}), on prospects (e.g. \citealp{BCMW25}), or on probability distributions (e.g. \citealp{Meg22}). Our notation allows us to express ideas from all three fields, since our definition of prospects incorporates the random variable and the associated probabilities, both with respect to an underlying $\Omega$.

\subsection{Risk Measures}\label{app:ext-risk-measures}

Here, we complement the definitions and intuitions of risk measures given in \cref{sec:2-risk} with more discussion of the history and variants of the risk measures.

\subsubsection{Worst Case}

\paragraph{} 
Optimizing the worst case is a very natural and established idea that in particular underlies the field of non-probabilistic verification, essentially ensuring that the worst case is an acceptable outcome.
When considering probabilistic systems such as MDPs, questions regarding worst-case behaviour are often called qualitative properties~\cite[Chapter 10]{BK08}, ensuring bad events happen with probability 0 or good events with probability 1. 

\paragraph{Variants.}
The worst case for strategy optimization in MDPs can be defined even more conservatively than we do, such that it corresponds to minmax optimization, where the probabilistic part of the transition function is replaced by an opponent always selecting the worst outcome \citep{Meg22, BJ24}. 
In this case, the resulting worst case may have probability $0$, making it more conservative than our definition of the worst case. 
For example, consider a system that remains in the initial state with probability 0.5 and goes to the goal state with probability 0.5. 
The goal is eventually reached with probability 1 and thus, according to our definition, in the worst case.
However, according to the more conservative definition, an opponent could force the system to loop in the initial state indefinitely, yielding a worst case that has probability 0.

\subsubsection{Expected Value and Expected Utility}

\paragraph{}
Expected utility generalizes the expected value: 
Before taking the expectation, all costs are scaled by a strictly monotonic utility function, formally $\sum_i p_i u(x_i)$ for a utility function $u: \R \rightarrow \R$.
Then, the properties of this utility function (such as convexity and concavity) relate to the risk aversion or risk seekingness of the decision maker, see e.g.~\citet[Section 3.2]{Wak10}. We refer to \citet{Fis88}, \citet[Part~1]{Wak10}, and \citet{Pet21} for more details on expected
utility theory. 

\paragraph{History.}
See \cref{app:RW_decision_theory} for pointers to good discussion of the history of expected utility, including its proponents as well as the arguments against it. 
We highlight that many criticisms of expected utility are motivated by modelling human behaviour, not by normative arguments that a rational decision maker should behave a certain way.

\paragraph{Variants.}
The axiomatic properties of expected utility depend on the choice of utility function.
We do not consider expected utility as a separate risk measure, since the gains and costs associated with outcomes in an MDP are part of the modelling process, so a utility function can be applied during the modelling.
Still, we effectively include two variants of expected utility: the expected value using the identity as utility function, and entropic risk using an exponential utility function.

\subsubsection{Entropic Risk}

\paragraph{} The natural derivation of entropic risk is that it is effectively equivalent
\footnote{The risk scores computed by entropic risk and expected utility with an exponential utility function differ because entropic risk applies the renormalization $\gamma^{-1} \ln(...)$. However, as the functions in this operation are strictly monotonic, the resulting ordering of prospects is the same.}
to expected utility with an exponential utility function, see also e.g.\ \citet[Example 4.13]{FS16}.
It has become a standard risk measure not only in financial risk management, but also in decision making under uncertainty, see e.g.~\citet{HPG23,BCMP24}.

\paragraph{Variants.}
The definition can be rewritten using any other base $b > 1$ instead of $e$ and $\log_b$ instead of $\ln$. For computational reasons, it might sometimes be advantageous to consider a rational basis $b$ (e.g. \citealp{BCMP24}).

Entropic value at risk \citep{Ahm12} can also be seen as a variant of entropic risk. Unlike entropic risk, EVaR is coherent, and it has recently been applied to MDPs \citep{HPG23, SPG25}. Again, in addition to computational properties, the authors point to coherence as a motivation for using EVaR. Since we question the relevance of the coherence properties for this application, it would be interesting to analyse EVaR with respect to the axioms we identify here in future work. 

See \citet{FK11}, \citet{FMP18}, \citet{BKR18} for more details on different
versions of entropic risk.

\subsubsection{Value at Risk (VaR)}

\paragraph{} In the context of policy synthesis, VaR is usually employed in multi-objective settings, not as monolithic risk measure, see e.g.~\citet{UB13,RRS17,KM18} (where VaR is also referred to as quantiles/percentiles).

\paragraph{History.}
Value at risk (often also abbreviated VAR or V@R) is noteworthy due to its historical significance and prominence in financial risk management: As a consequence of growing concerns about the volatility of financial markets since the 1970s, highlighted for example by Black Monday in 1987, international regulatory standards for banks emerged, e.g.\ the first Basel Accord in 1988 \citep[Section~1.1.1]{Jor01}.
As part of this process, value at risk was developed in the late 1980s at J.P. Morgan and became publicly known through the G-30 report of 1993 \citep[Section~1.4.2]{Jor01}.
Subsequently, VaR-based methods became an industry-wide standard, were
added to the first Basel Accord in 1996 \citep{RU02}, and were used by banks for daily reports
on market risk (see e.g. \citealp[Section~1.4]{Jor01}; \citealp[p.~16]{MFE15}).
However, VaR was criticized early on: \citep{Bed95} pointedly calls it \enquote{seductive, but dangerous}, \citet{ADEH99} use it as an example of an incoherent risk measure used in practice, and it has been argued to lead to overconfidence \citep[Section~1.3.3]{MFE15}. 
The 2007-2008 financial crisis was also interpreted
as confirming these shortcomings, revealing catastrophic problems with banking
regulations, including the way that risk was measured and interpreted in finance (\citealp{Noc09}; \citealp[Section~1.2.1]{MFE15}).
More details can be found for example in \citet{Jor01}, \citet[Section~2.3.2]{MFE15}, \citet[Section~4.4]{FS16}, and the related work accumulated by \citet{RU00}.

\paragraph{Variants.}
First, the definition can vary in whether $t$ or $1-t$ are used to quantify the probability of the critical tail.
Second, while most definitions assume $t\in(0,1)$ (e.g. \citealp[Definition~3.3]{ADEH99}; \citealp{AT02}; \citealp{EW15}; \citealp[Definition~4.45]{FS16}; \citealp[Section~6.2.3]{SDR21}), in principle one can define the corner cases of $t=0$ and $t=1$ as the worst and best possible value, as done in~\citet{KM18}.
We restrict to the case of \enquote{proper}, standard VaR with $t\in(0,1)$ to avoid superfluous case distinctions in our proofs about the properties of VaR.

\subsubsection{Conditional Value at Risk (CVaR)}

\paragraph{} The conditional value at risk has appeared under many names, including commonly as \emph{average value at risk (AVaR)} or \emph{expected shortfall (ES)}, as well as under less commonly used ones such as \emph{tail value at risk}, \emph{mean excess loss}, \emph{mean shortfall}, \emph{tail mean}, or \emph{expected tail loss}.

\paragraph{History.} CVaR gained popularity after the drawbacks of VaR became apparent, for example through the axiomatic analysis of \citet{ADEH99}, and is often motivated as a better alternative to VaR. 
Specifically, the fact that VaR does not fulfill subadditivity and convexity is seen as its biggest drawback, so the associated literature often focuses on CVaR as a coherent alternative to the previously popular VaR (see e.g. \citealp{RU00}; \citealp{AT02}; \citealp{EW15}). Indeed, our axiomatic analysis shows that CVaR satisfies all axioms that VaR satisfies. Additionally, it satisfies some important axioms that VaR famously does not satisfy, namely weak and strong risk aversion, continuity, subadditivity and convexity.
See also \citet{Pfl00} and \citet{AT02} for further comparisons of VaR and CVaR with a focus on their axiomatic properties -- with a particular recommendation to read the dramatic introduction by \citet{AT02} on why CVaR should replace VaR. 
Also intuitively, it seems convincing to replace VaR by CVaR since it seems more meaningful to report an expected value over the worst $t$ share instead of a single value. Furthermore, as \citet{RU00} point out, portfolios with a low CVaR will also have a low VaR. However, while VaR neglects outliers, CVaR takes them into account proportionally and thus may return a significantly higher result. As \citet{EW15} report, CVaR is also of growing importance for regulation, and in recent Basel Accords, CVaR has actually replaced VaR as the standard risk measure in finance \citep{WZ21}.

\paragraph{Deriving the Discrete Definition.}
As mentioned, for a probability level $t \in (0, 1)$, CVaR computes the conditional expectation over the worst $t$ cases. Intuitively, it answers the question \say{How bad are the bad cases?} \citep{KM18}. In other words, while $v = \rmVaR_t(X)$ selects the lowest amount such that the probability for the losses to exceed $v$ is at most $t$, CVaR is the expected value over these losses. While we can simply express this idea as $E(X \mid X \geq v)$ \citep{KM18} for continuous distributions, we need to adapt it for discrete random variables to reflect that this conditional expectation should only factor in $v$ to the extent that it is included in the worst $t$ share of cases. 
We point to \citet[Section~3]{KM18} and \citet{Meg22} for a visual derivation of the following definition of CVaR in the discrete setting:
Let $t \in (0, 1)$ and let $v := \rmVaR_t(X)$.
For $P(X > v) > 0$, let 
\begin{align*}
&\rmCVaR_t(X) =\\ 
&\quad\frac{1}{t} \bigg(P(X > v)E(X \mid X > v) ~+~ (t - P(X > v))v\bigg).
\end{align*}
For $P(X > v) = 0$, let $\rmCVaR_t(X) := v$. 

The computation includes both the conditional expectation over all values exceeding $v$, as well as $v$ itself proportionally. Since the conditional expectation $E(X \mid X > v)$ is only defined for $P(X > v) > 0$, we give a separate definition for $P(X > v) = 0$, which is exactly what one would expect in that case, both based on the definition for $P(X > v) > 0$ and intuitively: If $P(X > v) = 0$, prospect $X$ yields $v$ in the worst $t$ share of cases, resulting in $\rmCVaR_t(X) = v$.

\paragraph{Variants.}
First, we highlight that the tail conditional expectation might look like CVaR, but in the discrete setting is different \citep[Example 5.4]{AT02b}.

Second, similarly to VaR, CVaR can also be defined for $t\in\{0,1\}$, reducing to the worst case for $t = 0$ and expectation for $t = 1$.
We again omit these corner cases to avoid superfluous case distinction and focus on \enquote{proper}, standard CVaR.

Third, there is an equivalent definition that looks substantially different, namely viewing CVaR as a convex optimization problem: Let $x^+$ be $0$ for $x < 0$, and $x$ otherwise. It can then be shown that $$\rmCVaR_t(X) = \min_{b \in \R} \{b + \frac{1}{1 - t} E( (X - b)^+)\},$$ where the minimum is achieved at $b^* = \rmVaR_t(X)$ (\citealp{RU00}; \citealp{RU02} for the discrete case; this discrete formulation is due to \citealp{EPF24}; see also \citealp[Example~1b]{BJ24}).

Fourth, according to \citet{HPG23}, another variant is \emph{nested} CVaR (a.k.a. iterated or Markov CVaR), which can be solved more efficiently on MDPs, but suffers from several disadvantages compared to CVaR.

\subsubsection{Variance}

\paragraph{} Variance is a classic measure to analyse random variables.
Applying it as a risk measure is based on a different interpretation of risk: The goal is to avoid uncertainty, but it ignores the actual costs of a prospect.
Consequently, variance is rarely investigated as a monolithic risk measure, but rather in combinations, see the following section on mean-variance.
We include it for completeness and since \citet{MP20} do so, whose work we expand upon.

For strategy optimization on sequential decision making processes such as MDPs, optimizing the variance can mean that at some point, the decision maker has to choose losses over gains to offset above-average gains accumulated earlier on that path \citep{MT11}. In other words, variance penalizes better-than-expected outcomes \citep[p.~218]{BDR23}.
Clearly, if we want to avoid high costs, only optimizing the variance is therefore not a sensible approach.

\paragraph{Variants.}
Still, variance is useful in situations where it may be reasonable to trade a potentially better performance for a more stable performance \citep{BCFK16}. This idea motivates to combine it with the mean, e.g.\ maximizing the mean reward under a variance constraint \citep{MT11} or imposing bounds on both \citep{BCFK16}. \citet{BPS24} compare different approaches of capturing the variability of a distribution, such as \emph{semi-variance}, which only takes outcomes below the expected value into account.

\subsubsection{Mean-Variance}

\paragraph{} Mean-variance was famously established by \citet{Mar52} as part of \textit{modern portfolio theory} as way to compare investment portfolios. As mentioned, its motivation is that it rewards both small expected costs and low uncertainty. The view that risk is about uncertainty and should be combined with the expectation is also expressed by \citep[p.~1075]{MMX23}: \say{Variance is to risk what mean is to profit} . See also \citet{JL13} for a discussion of the rationality of mean-variance.

In policy synthesis, mean-variance is also called variance-penalized expectation. See \citet{BPS24} for a great overview.

\subsubsection{Cumulative Prospect Theory}
\label{app:cpt}

\paragraph{History.} CPT was the result of a development in decision theory and behavioral economics recognizing that human behavior is often inconsistent with expected utility theory, the prevailing theory of decision making at the time (e.g. \citealp{Tve75}). While such occurrences of supposedly irrational human behavior were already known earlier, it was long thought that these effects were too chaotic to be captured systematically in a theory \citep[p.~2]{Wak10}. However, Tversky and Kahneman observed that such behavior deviating from expected utility is not random, but follows certain patterns, namely certain biases and heuristics (e.g. \citealp{Tve75}, \citealp{TK79}, \citealp{TK92}, \citealp{Kah11}).

As a result, Tversky and Kahneman put forward theories to capture these phenomena and describe human decision making -- first \textit{prospect theory} in 1979 \citep{TK79}, which they later improved upon to yield CPT in 1992 \citep{TK92}. These theories constituted a major contribution to a paradigm shift in behavioral economics away from the idea of the \textit{homo economicus}, i.e. of the rational, self-interested expected-utility-maximizer, to more complex models of human decision making.

\paragraph{Full Definition.}
Two important components of CPT are the asymmetric, S-shaped utility function and the rank-dependent decision weights. We first give the full definition, with more explanation of the intuition and more pointers to additional sources afterwards. Note that we adapt the original definition of \citet{TK92} by taking the respective negative values such that positive values represent losses, negative values represent gains and better prospects $X$ are associated with smaller risk scores $\rmcpt(X)$: Let
$$\rmcpt(X) := \sum_{i=1}^n u(x_i) \pi_i,$$ where $u: \R \rightarrow \R$ is a utility function defined as
    \[ u(x) := \begin{cases*}
                    -(-x)^\alpha & if  $x < 0$  \\
                    \lambda x^\beta & if $x \geq 0$.
                 \end{cases*} \]
The decision weights $\pi_i$ are defined as
    \[ \pi_i := \begin{cases*}
                    w^+(\sum_{x_j \leq x_i} p_j) - w^+(\sum_{x_j < x_i} p_j) & if $x_i < 0$  \\
                    0 & if $x_i = 0$ \\
                    w^-(\sum_{x_j \geq x_i} p_j) - w^-(\sum_{x_j > x_i} p_j) & if $x_i > 0$
                 \end{cases*} \]
        with $w^+: [0, 1] \rightarrow [0, 1]$ as the probability weighting function for gains
                 $$w^+(x) = \frac{x^\gamma}{(x^\gamma + (1-x)^\gamma)^\frac{1}{\gamma}}$$
and $w^-: [0, 1] \rightarrow [0, 1]$ as the probability weighting function for losses
                $$w^-(x) = \frac{x^\delta}{(x^\delta + (1-x)^\delta)^\frac{1}{\delta}}.$$

There are five parameters that this definition leaves undefined: $\alpha$ and $\beta$, determining the curvature of the utility function for gains and losses respectively; $\lambda$, which captures loss aversion by making the utility function steeper for losses than for gains; and $\gamma$ and $\delta$ determining the curvature of the probability weighting functions \citep{Glo21}. Note that for $\gamma = \delta = 1$, it holds $w^+(x) = w^-(x) = x$, i.e. the probability weighting functions are the identity functions. As a result, it holds $\pi_i = p_i$ and thus $$\rmcpt(X) = \sum_{i=1}^n u(x_i) \pi_i = \sum_{i=1}^n u(x_i) p_i,$$ i.e. for this choice of $\gamma$ and $\delta$, CPT is just expected utility. However, \citet{TK92} fitted empirical data resulting in the median values $\alpha = \beta = 0.88$, $\lambda = 2.25$, $\gamma = 0.61$ and $\delta = 0.69$ in a study with 25 participants. While these values remain popular for exemplary purposes, it is controversial whether they are representative \citep{GP12}. More importantly, these values obviously vary between individuals as the preferences of different decision makers are modelled by different utility and probability weighting functions.

\paragraph{Variants.}
The CPT function includes many hyperparameters that allow it to capture the concrete preferences of an individual.
Further, when applying it in sequential decision making, there is a static interpretation (evaluating the CPT of a whole policy at once, as we do in this work) and a nested interpretation that freshly evaluates the choice in every state (see e.g.\ \citealp{lin2013dynamic,lin2018probabilistically,CT18})
Note that in contrast to the standard notation of CPT, we interpret positive values as losses and negative values as gains to be consistent with the other risk measures. As a result, strictly speaking, our function $u$ is not a utility function but a penalty function, since it associates high losses, i.e.\ large values $x > 0$, with high values $u(x) > 0$ and high gains, i.e.\ small values $x < 0$, with small values $u(x) < 0$. Thus, the definition of CPT we give differs from the standard definition \citep{TK92} in taking the respective negative values. 

\paragraph{Risk aversion in CPT.}
An interesting consequence of the S-shaped utility function and the non-linear weighting functions is the way CPT captures risk aversion: CPT models the observation that people display both \emph{risk-averse} and \emph{risk-seeking behaviour} depending on the involved probabilities and gains. While behavioural economic theories based on expected utility usually only predict risk-averse behaviour, risk seeking occurs for example systematically in cases where the chance of winning a very high gain with a small probability is preferred over the corresponding expected value. Specifically, when considering both the shape of the utility function and the shape of the weighting functions, the prominent \say{fourfold pattern of risk attitudes} \citep[p.~306]{TK92} emerges (see also \citealp[Chapter~29]{Kah11}).
For more details, we recommend \citet{Wak10} for an accessible and thorough treatment of CPT and related theories, and to \citet{Glo21} for a concise, less technical introduction and a discussion of its relevancy today.

\subsection{Running Example}
\label{app:running_example}

Our running example (\cref{ex:motivation}) can be modelled as an MDP with a weighted reachability objective: The circles in \Cref{fig:running-mdp} represent states, the edges represent possible actions as well as the transition function (where self-loops on terminal states are omitted). All states except the initial state are terminal, with their costs equal to their labels. In this toy example, there is only a single decision to be made, so choosing an optimal policy amounts to choosing a single action (or a probability distribution over the actions) in the initial state. The example has this simple form for accessibility; in general, MDPs model multiple sequential decisions.

In this example, the three options \texttt{bicycle}, \texttt{back roads}, or \texttt{highway} each correspond to a prospect associating the outcomes with costs and probabilities. The cost is exactly the travel time (and thus identical to the outcome): Given a fixed ordering of the outcomes, we can formalize the prospects \texttt{bicycle} $= ((15,30,45,50,60,80),(0,0,0,1,0,0))$ \texttt{back roads} $= ((15,30,45,50,60,80),(0,0.7,0,0,0.3,0))$, and \texttt{highway} $= ((15,30,45,50,60,80),(0.5,0,0.3,0,0,0.2))$.

\cref{app:fig:example_results} shows the risk scores that the different risk measures assign to these three prospects.
Note that while we only evaluate these three pure policies here for the purpose of illustration, for some risk measures the best policy might also be a mixed policy that randomizes between different actions, as for CPT \citep[Figure~9]{BCMW25}.
An interesting direction for future work is to compare the decision-making of different risk measures (or different parameter values for one risk measure) in the same case study.

\begin{table}
    \centering
    \rowcolors{2}{gray!15}{white}
\begin{tabular}{lrrr}
\toprule
Risk Measure & Bicycle & Back Roads & Highway \\ \midrule
Worst case & \textbf{50} & 60 & 80 \\
Expectation  & 50 & 39 & \textbf{37} \\
ERisk $\gamma = 0.01$ & 50 & \textbf{39.98} & 40.31 \\
ERisk $\gamma = 0.1$ & 50 & \textbf{49.06} & 64.38 \\
ERisk $\gamma = 1$ & \textbf{50} & 58.8 & 78.39 \\
VaR $t = 0.01$ & \textbf{50} & 60 & 80 \\
VaR $t = 0.3$ & 50 & \textbf{30} & 45 \\
VaR $t = 0.5$ & 50 & 30 & \textbf{15} \\
CVaR $t = 0.01$ & \textbf{50} & 60 & 80 \\
CVaR $t = 0.3$ & \textbf{50} & 60 & 68.33 \\
CVaR $t = 0.5$ & 50 & \textbf{48} & 59 \\
Variance & \textbf{0} & 189 & 631 \\
MV $\lambda = 0.01$ & 50 & \textbf{40.89} & 43.31  \\
MV $\lambda = 0.1$ & \textbf{50} & 57.9 & 100.1  \\
CPT & 70.35 & 57.23 & \textbf{53.29} \\ \bottomrule
\end{tabular}

    \caption{Risk scores of the three options in the motivating example (\cref{ex:motivation}) for all risk measures. The option selected by each risk measure is indicated in bold. Note that CPT uses the parameters of \citet{TK92}, i.e. $\alpha = \beta = 0.88$, $\lambda = 2.25$, $\gamma = 0.61$, $\delta = 0.69$. ERisk abbreviates entropic risk, MV abbreviates mean-variance.}
    \label{app:fig:example_results}
\end{table}
\section{Extended Background on Axioms}
\label{app:all_axioms}
This section gives formal definitions and additional background and sources for the 21 axioms introduced in \cref{sec:axioms}, as well as continuity and transitivity.
Although independence is acknowledged separately as controversial in the main body, we discuss it here together with continuity in context of the von Neumann-Morgenstern theorem.

\subsection{Convincing and Controversial Axioms}
\label{app:axiom-conv}

\paragraph{Completeness and Transitivity.} 
We list the properties of \textit{completeness} and \textit{transitivity} in \cref{fig:4_overview_axioms} to make these underlying properties explicit; however, we do not count them as axioms, as they are not properties \emph{of} risk measures (as we define them, namely mapping prospects to real numbers), but rather inherently satisfied since we focus only on risk measures.
Our definition assumes that the underlying preference relation is complete and transitive: 
The idea that some prospects are better than other prospects implicitly imagines a \textit{preference relation} $\succsim$ on the set of prospects $\mathcal{P}$, such that $X \succsim Y$ if $X$ is weakly preferable to $Y$ (e.g. \citealp{Gru21}). We can think of a risk measure $\rho$ as (inversely) representing this underlying preference relation, namely we want $\rho(X) \leq \rho(Y)$ ($X$ has a smaller risk score than $Y$) if and only if $X \succsim Y$. 
However, such a function representing a preference relation exists only if the preference relation induces a weak order, i.e.\ if it is complete and transitive (e.g., \citealp{Gru21}). 

Completeness of $\succsim$ on $\mathcal{P}$ states that for any two prospects $X, Y \in \mathcal{P}$, it holds either $X \succsim Y$ or $Y \succsim X$ -- every pair of alternatives is comparable. Note that both $X \succsim Y$ and $Y \succsim X$ can hold, namely if the decision maker is indifferent between $X$ and $Y$. This axiom is usually taken for granted and generally uncontroversial. 
See \citet{Gru21} and \citet[Appendix~1.9]{Wak10} for a more extensive discussion of the completeness assumption. Generally, it seems reasonable to require completeness normatively when modelling decision making, since we want to be able to compare any pair of prospects.

Transitivity of $\succsim$ on $\mathcal{P}$ states that $X \succsim Y$ and $Y \succsim Z$ implies $X \succsim Z$.
Interestingly, this axiom is not uncontroversial:
A much-cited argument in its favour is the money pump (e.g. \citealp{Tve69}; \citealp{TK86}; \citealp{Fis91}; \citealp{Gru21}; \citealp{Pet21}): Intuitively, someone with cyclic preferences (i.e. a preference of $X$ over $Y$, $Y$ over $Z$, and $Z$ over $X$,) could be induced to pay repeatedly to exchange one option for another and ultimately be drained of an unlimited amount of money. This supports transitivity as a normative requirement of rationality. Critics of the axiom point out that humans display intransitive preferences, for example when aggregating multidimensional outcomes \citep{Fis88} or when small differences are individually indistinguishable but collectively significant. For example, someone might be indifferent between 10 or 11 grains of sugar in their tea, and also between 11 and 12 grains, and so on, but not between 10 and 1000 grains \citep{ML79}. Some decision theorists argue that such behavior is not always irrational (\citealp{ML79}; \citealp{Fis91}) and propose decision theories accommodating intransitive preferences, for example \textit{skew-symmetric bilinear (SSB) theory} \citep{Fis82}. More details on this debate about the rationality of transitivity can be found for example in \citet{Tve69}, \citet{Fis88}, \citet{Gru21} and \citet{Pet21}.

\paragraph{Risk Aversion.}
As mentioned before, this definition captures the standard notion should weakly prefer getting the expected value $E(X)$ of prospect $X$ for sure over taking the gamble $X$. Put differently, taking the gamble should never be associated with a lower risk. The literature differs on whether risk aversion refers to the weak (e.g.\ \citealp[Definition~2.4.1]{Wak10}) or strict notion (e.g.\ \citealp[Definition~2.32]{FS16}):

\begin{axiomdef}[Weak risk aversion]
\label{axiom:weakRiskAversion} 
    For all $X \in \mathcal{P}$, $\rho(E(X)) \leq \rho(X)$.
\end{axiomdef}

\begin{axiomdef}[Strong risk aversion]
\label{axiom:strRiskAversion}
    For all $X \in \mathcal{P}$ with $P(X = E(X)) = 1$, it holds $\rho(X) = \rho(E(X))$. Otherwise, it holds $\rho(E(X)) < \rho(X)$.
\end{axiomdef}

Sometimes, risk aversion is alternatively formalized using consistency (\cref{axiom:consistency}) and a version of the Jensen inequality, which together imply risk aversion as we define it \citep[Axiom~P3]{BJ24}. These definitions assume a utility function, such that risk aversion is related to a utility function that is concave when interpreting higher values as preferable (e.g. \citealp[Proposition~2.33]{FS16}). However, it is important to note that the concept of risk aversion is more general than concave utility functions, although these ideas are sometimes confounded (see also \citealp[p.~52]{Wak10}).

\paragraph{Continuity.}\label{app:axiom-cont-and-indep}

This continuity notion refers to the probabilities, requiring that a preference order over two prospects remains unchanged if the corresponding probability distribution changes only slightly.
In decision theory, this is commonly formalized by requiring that when mixing two prospects that differ only in their probabilities, they can achieve the risk score of any prospect in between:

\begin{axiomdef}[Continuity]
\label{axiom:cont}
    For all $(\vecx, \bm{\vecp}), (\vecx, \bm{\vecq}), (\vecx, \bm{\vecr}) \in \mathcal{P}$ with $\rho(\vecx, \bm{\vecp}) < \rho(\vecx, \bm{\vecq}) < \rho(\vecx, \bm{\vecr})$, there are $\alpha, \beta \in (0, 1)$ such that $$ \rho(\vecx, (1 - \alpha) \bm{\vecp} + \alpha \bm{\vecr}) < \rho(\vecx, \bm{\vecq}) < \rho(\vecx, (1 - \beta) \bm{\vecr} + \beta \bm{\vecp}).$$
\end{axiomdef}

A variant of this definition uses only two prospects:
For every $(\vecx, \vecp) \in \mathcal{P}$ and every $\epsilon > 0$, there exists a $\delta > 0$ such that for all $(\vecx, \vecq) \in \mathcal{P}$, ${| \vecp - \vecq | < \delta}$ (using point-wise difference and $L_2$ norm) implies $| \rho(\vecx, \vecp) - \rho(\vecx, \vecq) | < \epsilon.$

This axiom holds the outcome values $\vecx$ fixed and compares probability distributions over them, requiring that preferences vary continuously with the probabilities: if the probabilities of a preferred prospect change only slightly, it should remain preferred. 
Formally, if $(\vecx, \vecp)$ is preferred to $(\vecx, \vecq)$ (i.e. has a lower risk score), then mixing $\vecp$ with a least preferred $\vecr$ still yields a preferred prospect $(\vecx, (1 - \alpha)\vecp + \alpha\vecr)$ for small enough $\alpha$. Analogously, $(\vecx, \vecr)$ should remain the least preferred if its probability vector changes only marginally.
The original formulation is due to \citet[Axiom~3:B]{vNM53}, and many variants appear in the literature, differing for instance on whether they are stated for the general preference relation $\succsim$ (e.g.\ \citealp[vNM~3]{Pet21}) or its strict part $\succ$ (e.g.\ \citealp[Axiom~3:B]{vNM53}; \citealp[Axiom~A3]{Fis88}; \citealp[Definition~2.19]{FS16}), as in our definition; it is sometimes also called the \textit{Archimedean axiom} (\citealp[Definition~2.19]{FS16}; \citealp[p.~630]{vNM53}). These differences do not affect the von Neumann-Morgenstern theorem. Continuity is also studied in financial risk management, but there it concerns small changes in the underlying random variables inducing small changes in the risk score (see e.g.\ \citealp[Lemma~4.3]{FS16}), which is not what we are interested in in policy synthesis.

\paragraph{Independence.} \textit{Independence} (e.g. \citealp[Axiom~A2]{Fis88}; \citealp[Definition~2.18]{FS16}; \citealp[vNM~2]{Pet21}) states that the preference order over two prospects remains unchanged if both prospects are modified to yield a shared result with the same probability:

\begin{axiomdef}[Independence]
\label{axiom:indep}
    For all $(\vecx, \bm{\vecp}), (\vecx, \bm{\vecq}), (\vecx, \bm{\vecr}) \in \mathcal{P}$ and all $\alpha \in (0, 1)$, it holds 
    \begin{align*}
        &\rho(\vecx, \bm{\vecp}) < \rho(\vecx, \bm{\vecq}) \quad\quad \Leftrightarrow\\
        &\rho(\vecx,  \alpha \bm{\vecp} + (1-\alpha) \bm{\vecr}) < \rho(\vecx, \alpha \bm{\vecq} + (1-\alpha) \bm{\vecr}).
    \end{align*}
\end{axiomdef}

While the theoretical formulation may sound convincing in general, this axiom is the most controversial out of all the von Neumann-Morgenstern axioms: \citet{All53} famously showed that human decision making may violate independence.
Decision theorists argue whether this observation means that independence as a normative principle in rational decision making should be abandoned (e.g. \citealp{All53}) or whether this just means that humans sometimes express irrational preferences \citet[Section~6g]{Sav72}. There are many different ways to interpret the Allais paradox (see e.g. \citealp{Tve75}; \citealp{All79}; \citealp{ML79}; \citealp{Fis88}; \citealp{Bir04}, \citealp[Section~4.12]{Wak10}). The complexity of the debate is nicely illustrated by the following statement of \citet{Tve75} explaining his position: \say{As a consequence, I wish to disagree with both Savage
and Allais on the point on which they agree with each other, and to agree
with both of them on points on which they disagree with each other} \citep[p.~170]{Tve75}. 

Regarding the context of policy synthesis, interestingly, \citet{KM18} discuss a property that is stronger than independence: They show that CVaR does not behave linearly under convex combinations of strategies, i.e. CVaR does not fulfill $$\rho(\vecx, \lambda \vecp + (1-\lambda) \vecq) = \lambda \rho(\vecx, \vecp) + (1-\lambda) \rho(\vecx, \vecq).$$ This property implies independence. Thus, by showing that CVaR violates independence, our result implies theirs. As proposed before, this is further evidence of the relevance of the decision theory axioms for policy synthesis. 

\paragraph{Von Neumann-Morgenstern Theorem and Relation to Policy Synthesis.} The last two axioms are well-known for being part of the \emph{von Neumann-Morgenstern} theorem, stating that any preference relation that is complete, transitive, continuous, and independent can be represented using expected utility \citet[Appendix; originally in 1947]{vNM53}. Similarly to completeness and transitivity (see above), continuity and independence are usually defined on preference relations; we define independence and continuity as properties of $\rho$ rather than as properties of the preference relation. Note that \citet{vNM53} do not use the names for the axioms that are so widely established today, so we additionally refer to \citet{Pet21} and \citet[Sections~2.1-2.3]{FS16} for a more recent summary.

For risk measures, the von Neumann-Morgenstern theorem implies that any preference relation represented by a continuous and independent risk measure can equally be represented by expected utility with a suitable utility function without changing the order of prospects. We highlight three further aspects. First, the utility function is not unique, e.g. any positive linear transformation of $u$ represents the same preference relation \citep{Gru21}. Second, expected utility is not the only possible representation for a preference relation satisfying the four axioms, e.g. applying any strictly increasing transformation to it preserves the induced order. Finally, if completeness, transitivity, independence, and continuity are all accepted as requirements of a rational preference relation, the axiomatization constitutes a normative argument for expected utility theory as a theory of rational decision making.

In policy synthesis, the operation $\alpha \vecp + (1-\alpha) \vecq$ that is part of both axioms can be interpreted as the probability distribution that results from randomising between the strategy inducing $\vecp$ and the strategy $\vecq$. In other words, if playing strategy $\sigma_1$ results in $\vecp$ and playing $\sigma_2$ results in $\vecq$, playing $\sigma_1$ with probability $\alpha$ and $\sigma_2$ with probability $1 - \alpha$ results in $\alpha \vecp + (1-\alpha) \vecq$. Mixing the strategies $\sigma_1$ and $\sigma_2$ can be imagined as drawing $\sigma_1$ with probability $\alpha$ and $\sigma_2$ with probability $1-\alpha$ initially, and then making all decisions according to the drawn strategy. 
Thus intuitively, continuity demands that if the probability that a decision making system deviates from a chosen strategy is very small, this affects the risk score only marginally. Independence demands that if two strategies are associated with the same probability of the system behaving according to a third strategy instead, the preference order over the mixed strategies is the same as over the original strategies.

\paragraph{Law Invariance.} Law invariance \citep[Definition~4.57]{FS16} means that the risk of a prospect $X$ only depends on the probability distribution over costs described by $X$, and not on the assignment of these costs to the  underlying outcomes $\omega \in \Omega$:

\begin{axiomdef}[Law invariance]
\label{axiom:lawInv}
    Let $X, Y \in \mathcal{P}$ be identically distributed. Then $\rho(X) = \rho(Y)$.
\end{axiomdef}

An example of a non law-invariant risk measure is $\rho(X) := x_1$: This treats the identically distributed $X = ((-20, 10), (0.5, 0.5)), Y = ((10, -20), (0.5, 0.5))$ differently, namely $\rho(X) = -20$ and $\rho(Y) = 10$. Note that our definition of prospects $X = (\vecx, \vecp)$ only explicitly contains a vector $\vecx$ for the costs and a vector $\vecp$ for the associated probabilities, i.e. the only two components that a law-invariant risk measure depends on. Yet, we can still define risk measures that are not law-invariant since both $\vecx$ and $\vecp$ are ordered according to $\Omega$, thus encoding the connection to $\Omega$. Hence, as also demonstrated in the example, our definition of prospects and risk measures does not assume law-invariance.
However, the construction of a prospect from the random variable over paths in an MDP does, see \cref{app:ext-prelims}.

\paragraph{First-Order Stochastic Dominance.} The notion of stochastic dominance is common in statistics, although the literature differs on whether the term refers to what we call \textit{weak stochastic dominance} (e.g., \citealp[Definition~2.67]{FS16}) or \textit{strong stochastic dominance} (e.g., \citealp{HR69}; \citealp[Theorem~1]{Lev92}; \citealp{KB19}):
We say that a random variable $X$ \textit{weakly stochastically dominates} a random variable $Y$ if for all $z \in \R$, it holds $P(X \leq z) \leq P(Y \leq z).$ Correspondingly, we say $X$ \textit{strongly stochastically dominates} $Y$ if additionally, for some $z \in \R$, it holds $P(X \leq z) < P(Y \leq z).$ There are several equivalent definitions and intuitions for these concepts: First, for continuous variables, FSD is often expressed in terms of the cumulative distribution function (e.g., \citealp[Definition~2.68]{FS16}). Second, \citet[p.~156]{Wak10} formulates the following intuition for weak stochastic dominance: $X$ weakly stochastically dominates $Y$ if $X$ can be obtained from $Y$ by shifting probability mass to weakly higher outcomes. Third, $X$ weakly stochastically dominates $Y$ if and only if an expected utility maximizer weakly prefers $X$ over $Y$ for any non-decreasing utility function. While this is a well-established equivalency in general (e.g. \citealp[Proposition~1]{HR69}), we refer to \citet{CCH06} for a relatively self-contained proof for discrete random variables. This also holds for strong stochastic dominance for any strictly increasing utility function.

It is straight-forward to formulate axioms based on these concepts

\begin{axiomdef}[Weak first-order stochastic dominance (FSD)]
\label{axiom:weakFSD}
    Let $X, Y \in \mathcal{P}$, such that $X$ weakly stochastically dominates $Y$. Then, $\rho(X) \geq \rho(Y)$.
\end{axiomdef}

\begin{axiomdef}[Strong first-order stochastic dominance (FSD)] 
\label{axiom:strFSD}
    Let $X, Y \in \mathcal{P}$. If $X$ strongly stochastically dominates $Y$, it holds ${\rho(X) > \rho(Y)}$. Additionally, if $X, Y$ are identically distributed, it holds $\rho(X) = \rho(Y)$.
\end{axiomdef}

\paragraph{Monotonicity.} Weak monotonicity is one of the four coherence axioms proposed by \citet[Axiom~M]{ADEH99}, who initiated the axiomatic approach in financial risk management by defining the class of coherent risk measures. Thus, weak monotonicity is the most popular monotonicity axiom and often just called \textit{monotonicity}. Moderate \citep[Section~1.2]{Wak10} and strong monotonicity \citep[Section~4.3]{Wak10} are natural extensions of weak monotonicity. Strong monotonicity is also called \textit{dominance} by \citet{TK86}.

\begin{axiomdef}[Weak monotonicity]
\label{axiom:weakMon}
    For all $X, Y \in \mathcal{P}$ with $X(\omega) \geq Y(\omega)$ for all $\omega \in \Omega$, it holds $\rho(X) \geq \rho(Y).$
\end{axiomdef}

As mentioned above, this notation overloads our definition of prospects to treat them like random variables: Equivalently, we could say: For two prospects $X, Y \in \mathcal{P}$, $X = (\vecx, \vecp)$, $Y = (\vecy, \vecp)$, if $x_i \geq y_i$ for all $i \in \{1, ..., n\}$, then $\rho(X) \geq \rho(Y)$.

\begin{axiomdef}[Moderate monotonicity]
\label{axiom:modMon}
    For all $X, Y \in \mathcal{P}$ with $X(\omega) \geq Y(\omega)$ for all $\omega \in \Omega$, it holds $\rho(X) \geq \rho(Y)$. Additionally, for all $X, Y \in \mathcal{P}$ with $X(\omega) > Y(\omega)$ for all $\omega \in \Omega$, it holds $\rho(X) > \rho(Y).$
\end{axiomdef}

\begin{axiomdef}[Strong monotonicity]
\label{axiom:strMon} For all $X, Y \in \mathcal{P}$ with $X(\omega) \geq Y(\omega)$ for all $\omega \in \Omega$, it holds $\rho(X) \geq \rho(Y).$ Additionally, for all $X, Y \in \mathcal{P}$ with ${X(\omega) \geq Y(\omega)}$ for all $\omega \in \Omega$, and ${X(\omega) > Y(\omega)}$ for at least one $\omega_i \in \Omega$ with $p_i > 0$, it holds $\rho(X) > \rho(Y).$
\end{axiomdef}

\paragraph{Robustness to Infinite Gains.} As explained in \cref{sec:axioms-convincing}, it sometimes makes sense in policy synthesis to assign infinite gains to certain paths. Thus formally, we extend the codomain of our considered cost random variable $X$ to include negative infinity, i.e. in this context, the considered random variables are defined as $X: \Omega \rightarrow \R_{-\infty}$. Then, a risk measure is defined as $\rho: \mathcal{P} \rightarrow \R_{-\infty}$, with $\R_{-\infty} = \R \cup \{-\infty\}$. If we are interested in downside risk, i.e. the risk of getting bad outcomes, it seems desirable that an evaluation should still yield meaningful values even if there is a chance of yielding an infinitely good outcome. In fact, recall that one motivation of risk-averse decision making is that the evaluation of a prospect should not be led astray by huge gains associated with tiny probabilities. In that sense, an infinite outcome is the most extreme version of that scenario. Therefore, it seems desirable to still obtain sensible risk evaluations in that case, at least if the probability of getting infinite gains is not too large.

We propose a weaker and a stricter notion of what we call \textit{robustness to infinite gains}:

\begin{axiomdef}[Weak robustness to infinite gains]
\label{axiom:infGainsWeak}
    $\rho: \mathcal{P} \rightarrow \R_{-\infty}$ is weakly robust to infinite gains if there is some prospect $(\vecx, \vecp) \in \mathcal{P}$ with $x_i = -\infty$ and $p_i > 0$ for some $i \in \{1, ..., n\}$, such that $\rho(\vecx, \vecp) \in \R$.
\end{axiomdef}

Intuitively, a risk measure $\rho$ is weakly robust to infinite gains if there is some prospect $X$ that yields infinite gains with positive probability, but $\rho$ still yields a real-valued risk score $\rho(X)$. The existence of only one such prospect may seem like a weak requirement, but note that many risk measures already fail this robustness notion. For instance, the expected value will always return infinity as a risk score whenever there is a chance, however small, of getting infinity. 
However, there are also risk measures that behave this way for some prospects, fulfilling the previously defined axiom, but not for all properties. To differentiate this, we strengthen this requirement:

\begin{axiomdef}[Strong robustness to infinite gains]
\label{axiom:infGainsStr}
    $\rho: \mathcal{P} \rightarrow \R_{-\infty}$ is strongly robust to infinite gains if for any prospect $(\vecx, \vecp) \in \mathcal{P}$ with $x_i \in \R$ and $p_i > 0$ for some $i \in \{1, ..., n\}$, it holds $\rho(\vecx, \vecp) \in \R$.
\end{axiomdef}

\subsection{Optional Axioms.}

\paragraph{Interpretability.} All of these axioms relate the risk score $\rho(X)$ to real numbers in some way, such a risk measure $\rho$ is not just a function that ranks alternatives, but that an individual risk score $\rho(X)$ is also interpretable beyond its ordinal relation to other risk scores. All three axioms originate in finance, where the interpretation of a risk score, for example as a capital requirement (\citealp{ADEH99}, \citealp[Section~4.1]{FS16}), is more important than in policy synthesis.

\begin{axiomdef}[Normalization]
\label{axiom:norm}
    It holds $\rho(0) = 0$.
\end{axiomdef}

\textit{Normalization} (\citealp[p.~196]{FS16}, \citealp[Definition~1]{SRH24}) is also called \textit{centralization} \citep[Definition~2.6]{Yun15} and sets 0 as an interpretable reference point: Then, a risk score of $\rho(X) = 0$ means that $X$ is as risky as a prospect yielding no net gains and no net losses for every outcome, i.e. a prospect retaining the status quo. Consequently, a prospect with $\rho(X) > 0$ is worse than retaining the status quo, and a prospect with $\rho(X) < 0$ is preferred to the prospect that for sure retains the status quo.

A stronger notion is expressed by \textit{consistency} \citep[Axiom~P4]{BJ24}, which is also called \textit{constancy} \citep[Axiom~d]{FG02}:

\begin{axiomdef}[Consistency]
\label{axiom:consistency}
    For any $c \in \R$, it holds $\rho(c) = c$.
\end{axiomdef}

Consistency allows for the following interpretation: If prospect $X$ yields the risk score $\rho(X)$, we are indifferent between the (potentially probabilistic) prospect $X$ and losing the amount $\rho(X)$ for sure: Both prospect $X$ and the constant prospect guaranteeing $\rho(X)$ are associated with risk score $\rho(X)$. Put differently, if consistency holds, then the risk score $\rho(X)$ is the \emph{certainty equivalent} of prospect $X$. This is a very natural way to interpret the risk score, but also a strong requirement on $\rho$. 

Another axiom related to the notion of 0 as reference point is \textit{relevance} \citep[Axiom~R]{ADEH99}:

\begin{axiomdef}[Relevance]
\label{axiom:relevance}
    For all $X \in \mathcal{P}$ with $x_i \geq 0$ for all $i \in \{1, ..., n\}$ and $x_i > 0$ for some $i \in \{1, ..., n\}$ with $p_i > 0$, it holds $\rho(X) > 0$.
\end{axiomdef}

Intuitively, this axiom demands that any prospect that never yields any gains and that yields a loss in at least one state is associated with a positive risk $\rho(X)$.

\paragraph{Other Interpretations of Risk.}
These axioms enforce a particular interpretation of the risk score.
We highlight that a risk measure may violate these axioms while still having a clear interpretation: For example, variance yields 0 for a constant positive prospect, violating consistency and relevance, but the interpretation is that there is no uncertainty in a constant prospect.

\subsection{Unsuitable Axioms.}
\label{app:axioms-unsuitable}

\paragraph{Gain-Loss Consistency.}\textit{Gain-loss consistency} can be used to axiomatize cumulative prospect theory (e.g. \citealp[Theorem~6.3]{WT93}; \citealp[Theorem~12]{KW03}; \citealp[Theorem~12.3.5]{Wak10}). Similarly to other axioms from decision theory, the original definition \citep[Observation~12.3.4]{Wak10} refers to preference relations. Assuming that the preference relation is represented by $-\rho$, we give the adapted definition below. For a prospect $X \in \mathcal{P}$, let $X^+$ ($X^-$) be the prospect where all negative (positive) entries $x_i$ are replaced by 0, i.e. $x_i^+ := \max(x_i, 0)$ ($x_i^- := \min(x_i, 0)$) \citep[Section~9.3]{Wak10}. 

\begin{axiomdef}[Gain-loss consistency]
\label{axiom:gainLoss}
    Let $X, Y \in \mathcal{P}$ be two prospects with $\rho(X^+) = \rho(Y^+)$ and ${\rho(X^-) = \rho(Y^-)}$. It holds $\rho(X) = \rho(Y)$.
\end{axiomdef}

The axiom states that the risk of a prospect $X$ is completely determined by the risk of its positive and negative parts $X^+$ and $X^-$, such that the valuation of the gains and losses is separable. While this may be a convenient computational property, it seems to us more like a technical than a normative requirement: In the axiomatization of CPT (e.g.\ \citealp[Theorem~12.3.5]{Wak10}), it might be used to rule out other risk measures rather than because it is normatively convincing. This axiom has been formalized under the same name in slightly different ways, see for example also \citet{WT93} and \citet{KW03}.

We use this axiom as an example for axioms whose main motivation is a precise, technical, axiomatic characterizations of risk measures. 
Other examples are \textit{tradeoff consistency}, also for CPT~\cite{Wak10}, or \textit{no reward for concentration} for CVaR~\cite{WZ21}.

\paragraph{Coherence.} Since risk measures in finance are functions on random variables, axioms originating in finance literature usually only refer to random variables, leaving the associated probability function implicit (and thus fixed). As mentioned before, to state the axioms in their common form, we overload a prospect $X = (\vecx,\vecp)$ on $\Omega$ to also refer to the random variable $X \colon \Omega \to \R$ with $X(\omega_i) := x_i$. Accordingly, in the following definitions, e.g.\ $\alpha \cdot X$ and $X + \alpha$ for $\alpha \in \R$ refer to the values $\vecx$ and not to the probabilities~$\vecp$, e.g.\ $X + \alpha \eqdef ((x_1 + \alpha, ..., x_n + \alpha), (p_1, ..., p_n))$.

The next three axioms were proposed by \citet[Axiom~T, Axiom~PH, Axiom~S]{ADEH99}. Together with weak monotonicity, they define the class of \textit{coherent} risk measures.

\begin{axiomdef}[Translation invariance]
\label{axiom:transInv}
    For all $X \in \mathcal{P}$ and all $\alpha \in \R$, $\rho(X +  \alpha) = \rho(X) + \alpha$.    
\end{axiomdef}

\textit{Translation invariance} is sometimes also called \textit{shift additivity} \citep[Axiom~P2]{BJ24}, \textit{translation equivariance} \citep[Section~6.3, Axiom~R3]{SDR21}, \textit{cash invariance} \citep[Section~3.1, Axiom~2]{FMP18}, or simply \textit{translability} \citep[Axiom~g]{FG02}. Its motivation is that in the financial framework, $\rho(X)$ is interpreted as a capital requirement, namely as the minimum amount of money that additionally needs to be invested in a safe manner in order to make $X$ acceptable. Thus intuitively, as the cost incurred by $X$ increases by amount $\alpha$ for any outcome, this safety deposit also needs to increase by $\alpha$.

For policy synthesis, one might expect the preference order over policies to be invariant to an additive transformation of the objective $\Phi$, i.e.\ the optimal strategy should not be affected by adding the same cost to every path. However, this is a weaker requirement than translation invariance, since it is only about the relative order of policies and not about their exact risk score. 
This is related to the observation that in policy synthesis the purpose of the risk score is ranking the strategies to find the best one, and interpretability is optional.

A risk measure satisfying weak monotonicity (Axiom~\ref{axiom:weakMon}) and translation invariance (Axiom~\ref{axiom:transInv}) is called a \textit{monetary risk measure} \citep[Definition~4.1]{FS16}.

\begin{axiomdef}[Positive homogeneity]
\label{axiom:posHom}
    For all $X \in \mathcal{P}$ and all $\beta \in \R_{\geq 0}$, $\rho(\beta X) = \beta \rho(X)$.    
\end{axiomdef}

Similarly to translation invariance, positive homogeneity requires that if the cost of every outcome $\omega \in \Omega$ is scaled by $\beta$, the associated risk should also be scaled by $\beta$. This 
can be interpreted as changing the unit of the cost, which makes the axiom seem desirable, especially if the risk $\rho(X)$ is supposed to be interpretable in the same unit as the cost described $X$. However, one can also interpret this not as a change in unit, but as the true costs increasing by a factor of $\beta$: This induced linear relation of costs and risk has been criticized in finance, especially for large multipliers $\beta$: If the costs are large, the risk might increase disproportionally, for example due to liquidity risks, such that $\rho(\beta X) > \beta \rho(X)$ \citep{FS02, FMP18}.

Again, regarding policy synthesis, this property does not seem as relevant since it refers to a change in the objective $\Phi$. While the unit of the costs assigned to the paths of the MDP should usually not impact the way $\rho$ orders the strategies on the MDP, it seems less relevant for MDPs that scaling the costs by some factor scales the risks by exactly the same factor. Moreover, it is not clear if the axiom should be interpreted as change in unit or as the risk increasing by factor $\beta$.

The last coherence axiom \citep[Axiom~S]{ADEH99} is concerned with the addition of random variables, i.e.\ the idea of joining prospects: The addition of two random variables $X, Y$ yields the new random variable $X + Y$, such that $(X+Y)(\omega) := X(\omega) + Y(\omega)$ for all $\omega \in \Omega$.

\begin{axiomdef}[Subadditivity]
\label{axiom:subadd}
    For all $X, Y \in \mathcal{P}$, $\rho(X + Y) \leq \rho(X) + \rho(Y)$.
\end{axiomdef}

This axiom expresses the idea of \textit{diversification}:
Investing in portfolio $X$ and $Y$ together should yield a lower risk than the sum of the risks of investing each portfolio alone, since the assets in $X$ and $Y$ perform badly in different market states. Thus, they hedge against each other, offsetting the risk incurred by the other portfolio. Intuitively, the right-hand side corresponds to two decision makers bearing the risk of $X$ and $Y$ separately, whereas investing in both together lets the prospects offset each other. Diversification is central to finance \citep{Kou20}, and \citet{ADEH99} argue that the axiom is a natural requirement in the interest of investors (see also \citet{AT02}). Nevertheless, subadditivity implies $\rho(n X) \leq n \rho(X)$, so like positive homogeneity, it excludes risk measures that can express risk growing superlinearly for large amounts.

\paragraph{Convexity.} As mentioned above, the coherence axioms are contested as being too strong. Namely, positive homogeneity and subadditivity are criticized for excluding risk measures that can express risk growing superlinearly for large costs. In finance, there are many situations where the risk of a position increases in such a nonlinear way \citep{FS02, FMP18}. Thus, replacing positive homogeneity and subadditivity with the axiom of convexity yields the more general class of \textit{convex risk measures}, independently characterized by \citet{FS02}, \citet{HK04}, and \citet{FG02} \citep{GKL10}.

\begin{axiomdef}[Convexity]
\label{axiom:convex}
    For all $X, Y \in \mathcal{P}$ and $\lambda \in [0, 1]$, $\rho(\lambda X + (1-\lambda)Y) \leq \lambda \rho(X) + (1-\lambda) \rho(Y)$.
\end{axiomdef}

As discussed, subadditivity and convexity are both designed to incentivise diversification. In general, there does not seem be a corresponding notion on MDPs. For example, subadditivity can be interpreted as follows: Consider an MDP $\MDPm$ and two different objectives $X, Y$ that assign costs to the paths of the MDP. Based on $X, Y$, we can construct a new objective $X + Y$ that assigns to each path the sum of the two individual objectives. Subadditivity now demands that the risk associated with traversing the MDP with objective $X+Y$ is not higher than the sum of the risks of traversing the MDP with objective $X$ and the MDP with objective $Y$. This seems rather constructed, and is, as explained above, not the question posed in strategy optimization.

Note that a \textit{convex risk measure} is not just a risk measure that is convex, but it additionally has to fulfill weak monotonicity and translation invariance (e.g., \citealp[Definition~4.1 and Definition~4.4]{FS16}). The class of convex risk measures includes the class of coherent risk measures, since the axioms of coherence, namely positive homogeneity and subadditivity, imply convexity (see Proposition~\ref{app:prop:all-axiom-relations}).

\paragraph{Comonotone Additivity.} If two portfolios perform badly in the same situations, they cannot act as a hedge against each other and there should be no benefit to investing in both together. This is formalized as follows: Two random variables $X, Y$ are \textit{comonotone} if $(X(\omega) - X(\omega'))(Y(\omega) - Y(\omega')) \geq 0$ for all $\omega, \omega' \in \Omega$. This expresses that for no pair of market states $\omega, \omega'$, $X$ performs strictly better in one state, while $Y$ performs strictly better in the other state. If $X$ and $Y$ are comonotone, there should be no incentive to diversify, one can require the risk to be simply additive in that case \citep[Definition~4.82]{FS16}:

\begin{axiomdef}[Comonotone additivity]
\label{axiom:comonAdd}
    Let $X, Y \in \mathcal{P}$ be comonotone. Then $\rho(X + Y) = \rho(X) + \rho(Y)$.
\end{axiomdef}

Since any random variable is comonotone with itself, comonotone additivity implies $\rho(n X) = n \rho(X)$. Therefore, similarly to positive homogeneity and subadditivity, it can be criticized for not allowing risk to grow superlinearly. See also \citet{SRH24} for an in-depth discussion of comonotone additive risk measures.

\subsection{Relations of the Axioms}
\label{app:axiom_implications}

This section gives proofs for the implications depicted in Figure~\ref{fig:4_overview_axioms}. 
These results are well-known, but we include them for completeness and to be self-contained.

Note that stronger versions of an axiom imply weaker versions of the axiom directly by definition.
 This holds for strong monotonicity implying moderate monotonicity implying weak monotonicity, as well as strong risk aversion implying weak risk aversion. Similarly, strong FSD implying weak FSD follows directly from the respective definition: Note that if $X$ weakly dominates $Y$, either $X$ strongly dominated $Y$ or they are are identically distributed. Finally, this is also true for weak and strong robustness to infinite gains: If $\rho$ is strongly robust to infinite gains, $\rho(X) \in \R$ holds for any prospect $X$ that yields both $-\infty$ and some real value with positive probability (e.g.\ $X = (\vecx, \vecp) = ((-\infty, 0), (0.5, 0.5))$), making $X$ a witness for weak robustness (Axiom~\ref{axiom:infGainsWeak}).

\begin{prop}[Relations of Axioms]\label{app:prop:all-axiom-relations}
\phantom{xx}

\begin{enumerate}
    \item Weak FSD implies weak monotonicity. 
    \item Strong FSD implies strong monotonicity. 
    \item Positive homogeneity
    and subadditivity
    imply the axiom of convexity.
    \item Positive homogeneity implies normalization.
    \item Consistency implies normalization.
    \item Normalization 
    and translation invariance 
    imply consistency.
    \item Normalization 
    and strong monotonicity 
    imply relevance.
    \item 
    Weak FSD implies law invariance.
\end{enumerate}
\end{prop}
\begin{proof}\leavevmode
    \begin{enumerate}[label={(\arabic*)}]
    \item To show that weak FSD (\cref{axiom:weakFSD}) implies weak monotonicity (\cref{axiom:weakMon}), let $\rho: \mathcal{P} \rightarrow \R$ be a risk measure that fulfills weak FSD and let $X, Y \in \mathcal{P}$ be two prospects with $X(\omega) \geq Y(\omega)$ for all $\omega \in \Omega$. 
    
    We first prove that $X$ weakly stochastically dominates $Y$: Encoding $X, Y$ as prospects $(\vecx, \vecp), (\vecy, \vecp)$, it holds $x_i \geq y_i$ for all $i \in \{1, ..., n\}$. Therefore, $x_i \leq z$ implies $y_i \leq z$ for any $z \in \R$. It holds
    \begin{align*}
        P(X \leq z) &= \sum_{x_i \leq z} p_i \\ 
        &\leq \sum_{x_i \leq z} p_i + \sum_{x_i > z \ \land \ y_i \leq z} p_i \\
        &= \sum_{y_i \leq z} p_i = P(Y \leq z)
    \end{align*}
    for all $z \in \R$. Thus, $X$ weakly stochastically dominates $Y$. Since $\rho$ fulfills weak FSD, this implies $\rho(X) \geq \rho(Y)$. This proves that $\rho$ fulfills weak monotonicity.
    
    \item Analogously to the previous proof, one can show that if $X, Y \in \mathcal{P}$ satisfy $X(\omega) \geq Y(\omega)$ for all $\omega \in \Omega$ and $X(\omega) > Y(\omega)$ for some $\omega \in \Omega$, then $X$ strongly stochastically dominates $Y$. Thus, if $\rho$ fulfills strong FSD (\cref{axiom:strFSD}), this implies $\rho(X) > \rho(Y)$. Hence, $\rho$ also fulfills strong monotonicity (\cref{axiom:strMon}).
    \item Let $X, Y \in \mathcal{P}$, $\lambda \in [0, 1]$ and $\rho: \mathcal{P} \rightarrow \R$ a risk measure that fulfills positive homogeneity (Axiom~\ref{axiom:posHom}) and subadditivity (Axiom~\ref{axiom:subadd}). It holds
    \begin{align*}
    \rho(\lambda X + (1- \lambda)Y) &\leq \rho(\lambda X) + \rho((1 - \lambda) Y) \\ &= \lambda \rho(X) + (1 -\lambda) \rho (Y),
    \end{align*}
    where the inequality follows from subadditivity and the equality follows from positive homogeneity. This implies that $\rho$ is convex (Axiom~\ref{axiom:convex}). 
    
    This means that every coherent risk measure (fulfilling weak monotonicity, translation invariance, positive homogeneity, and subadditivity; \citealp{ADEH99}) is also a convex risk measure (fulfilling weak monotonicity, translation invariance, and convexity; \citealp[Definition~4.1 and Definition~4.4]{FS16}).
    \item Positive homogeneity (Axiom~\ref{axiom:posHom}) implies normalization (Axiom~\ref{axiom:norm}) by choosing $\beta = 0$.
    \item Choosing $c = 0$ in the definition of consistency (Axiom~\ref{axiom:consistency}) yields normalization (Axiom~\ref{axiom:norm}).
    \item 
    Let $c \in \R$ and let $\rho: \mathcal{P} \rightarrow \R$ be a risk measure that fulfills normalization (Axiom~\ref{axiom:norm}) and translation invariance (Axiom~\ref{axiom:transInv}). It holds $\rho(c) = \rho(0+c) = \rho(0) + c = c,$
    where the second equality follows from translation invariance and the third one follows from normalization. Hence, $\rho$ is consistent (Axiom~\ref{axiom:consistency}). 
    
    \item Let $\rho: \mathcal{P} \rightarrow \R$ be a risk measure that fulfills normalization (Axiom~\ref{axiom:norm}) and strong monotonicity (Axiom~\ref{axiom:strMon}). Let $X \in \mathcal{P}$ with $x_i \geq 0$ for all $i \in \{1, ..., n\}$ and $x_i > 0$ for some $i \in \{1, ..., n\}$ with $p_i > 0$. 
    It holds $\rho(X) > \rho(0) = 0,$    
    where the inequality follows from strong monotonicity and the equality follows from normalization. Thus, $\rho$ fulfills the axiom of relevance (Axiom~\ref{axiom:relevance}).
    \item 
    Let $X, Y \in \mathcal{P}$ be identically distributed. This implies ${P(X \leq z) = P(Y \leq z)}$ for any $z \in \R$, which means $X$ weakly stochastically dominates $Y$ and $Y$ weakly stochastically dominates $X$. If $\rho$ fulfills weak FSD (Axiom~\ref{axiom:weakFSD}), it follows $\rho(X) \geq \rho(Y)$ and $\rho(Y) \geq \rho(X)$. This implies $\rho(X) = \rho(Y)$, i.e.\ $\rho$ is law-invariant (Axiom~\ref{axiom:lawInv}).
\end{enumerate}
\end{proof}

\section{Proofs}
\label{app:all_proofs}

\paragraph{Outline.} This appendix provides proofs for the cells of \cref{app:tab:complete_table}.
We provide proofs even for established facts, in order to be self-contained and accessible, and since proofs in related works often use different semantics and very different notation.
There are three exceptions where we do not write out complete formal proofs in this appendix:
Firstly, we omit detailed proofs for the rows of worst case and expectation, as these are trivial.
Secondly, we only provide references for the proofs of comonotone additivity of entropic risk, VaR, and CVaR, as well as subadditivity of CVaR. There are two reasons for this: (i) The axioms are unsuitable for risk-aware policy synthesis and thus of limited relevance for us. (ii) There exists related work that provides the long, technically involved proofs of these facts, with notation very similar to ours, so that we would effectively only copy their argument; instead, we simply refer to their self-contained, formal proofs.
Thirdly, for continuity of CPT, there exists a formal proof of Lipschitz-continuity with very similar notation in related work, which almost immediately yields the desired result.

Every subsection distinguishes which facts were known before and for which we did not find proofs in the literature; usually, the novel proofs are for combining risk measures from finance with axioms from decision theory, such as the independence, continuity, and gain-loss consistency of VaR and CVaR.
Also, as robustness to infinite gains is newly formalized in our work, these proofs are new, albeit usually by definition.

\paragraph{Technical Highlights.} We highlight the proofs that were technically the most challenging: 
The discrete formulation of CVaR often requires non-trivial case distinctions, making the proofs of continuity and moderate monotonicity quite involved; this is even though we utilize a more concise formulation that we introduce as Part (0) of \cref{app:prop:CVaR}.
Also, while the fact that CPT satisfies strong FSD was a central part of its motivation \cite{TK92} and is often stated in the textbook about CPT~\cite{Wak10}, we found no formal proof and thus provide it; as the CPT definition is quite involved, so is the proof, which in particular exploits the gain-loss consistency of CPT.

\paragraph{Conventions.} We sometimes write $\sum_{i = 1}^n x_i$, or just $\sum_{i} x_i$ when the limits of the summation are clear from context. Moreover, we sometimes annotate the sum with logical conditions on the summands, for example $\sum_{x_i < z \land x_i > y} p_i$ for some $y, z \in \R$ with $y \leq z$ sums the probabilities $p_i$ corresponding to all entries $x_i$ between $y$ and $z$.

Throughout, we state only the strongest satisfied and the weakest violated form of each axiom family; the remaining cases follow, since the strong variant of each axiom implies the weak one (\cref{app:axiom_implications}).

\subsection{Worst Case and Expected Value}
We omit explicit propositions and proofs for the worst case and expected value, as the proofs are trivial.
Satisfaction of axioms usually follows immediately by definition, as does the fact that expectation violates strong risk aversion.
The counterexamples to show that worst case violates continuity, strong FSD, and independence all use the fact that only one outcome is visible to worst case; they are similar to, but simpler than the ones used for VaR in \cref{app:proofs_VaR}.

Interestingly, worst case satisfies strong robustness to infinite gains, as any prospect with positive probability on a finite outcome has a finite worst case.
In contrast, expectation violates robustness to infinite gains, as any infinite outcome with positive probability makes the expectation infinite.

\subsection{Entropic Risk}

\paragraph{Previously Known Results.} In finance, entropic risk is well-known for being a risk measure that is not coherent (because it is not positively homogeneous and not subadditive), but belongs to the class of convex risk measures (satisfying convexity, weak monotonicity, and translation invariance) (see \citealp{FK11}; \citealp[Example~4.13]{FS16}; \citealp[Example~6.20]{SDR21}).
Many other properties follow from entropic risk being the certainty equivalent of expected utility under an exponential utility function. The properties from decision theory, specifically gain-loss consistency, von Neumann-Morgenstern continuity, and independence, are not commonly discussed for entropic risk, and we have not seen our treatment of infinity elsewhere, although the comment that inspired our discussion of infinity-related properties was actually made with respect to entropic risk \citep{BCMP24}. 

\begin{prop}[Properties of entropic risk]\leavevmode
\begin{enumerate}[label={(\arabic*)}]
    \item \textbf{Risk aversion:} Entropic risk satisfies \textgreen{strong risk aversion}.
    \item \textbf{Continuity:} Entropic risk satisfies \textgreen{continuity}.
    \item \textbf{Law invariance:} Entropic risk satisfies \textgreen{law invariance}.
    \item \textbf{FSD and monotonicity:} Entropic risk satisfies \textgreen{strong FSD} and \textgreen{strong monotonicity}.
    \item \textbf{Independence:} Entropic risk satisfies \textgreen{independence}.
    \item \textbf{Infinite gains:} Entropic risk satisfies \textgreen{strong robustness to infinite gains}.
    \item \textbf{Interpretability:} Entropic risk satisfies \textgreen{normalization}, \textgreen{consistency}, and \textgreen{relevance}.
    \item \textbf{Gain-loss consistency:} Entropic risk satisfies \textgreen{gain-loss consistency}.
    \item \textbf{Coherence and convexity:} Entropic risk satisfies \textgreen{weak monotonicity} and \textgreen{translation invariance}, but violates \textred{positive homogeneity} and \textred{subadditivity}, so it is not coherent. It does, however, satisfy \textgreen{convexity}.
    \item \textbf{Comonotone additivity:} Entropic risk violates \textred{comonotone additivity}.
\end{enumerate}
\end{prop}

\begin{partproof}
\begin{mypart}{Risk aversion}
We show that entropic risk is strongly risk-averse (Axiom~\ref{axiom:strRiskAversion}), which implies weak risk aversion (Axiom~\ref{axiom:weakRiskAversion}). For strong risk aversion, we show $\rmer(E(X)) < \rmer(X)$ if $P(X = E(X)) < 1$ and (2) $\rmer(E(X)) = \rmer(X)$ otherwise, i.e. if $P(X = E(X)) = 1$.

    For (1), since entropic risk is consistent, it holds $\rmer(E(X)) = E(X)$, so we show $E(X) < \rmer(X)$. Further, since the natural logarithm is strictly concave, it holds $$\ln(\lambda x_1 + (1-\lambda) x_2) > \lambda \ln(x_1) + (1 - \lambda) \ln(x_2)$$ for all $\lambda \in (0, 1)$ and $x_1, x_2 > 0$ with $x_1 \neq x_2$. We can apply strict concavity because $P(X = E(X)) < 1$ implies that $\vecx$ of $X$ consists of at least two distinct values $x_1, x_2$ with positive probability. Thus,
    \begin{align*}
        \rmer(X) &= \gamma^{-1} \ln(E(e^{\gamma X})) \\
        &= \gamma^{-1} \ln(p_1 e^{\gamma x_1} + ... + p_n e^{\gamma x_n}) \\
        &> \gamma^{-1} p_1 \ln(e^{\gamma x_1}) + ... + \gamma^{-1} p_n \ln(e^{\gamma x_n}) \\
        &= p_1 x_1 + ... + p_n x_n \\
        &= E(X).
    \end{align*}

    Statement (2) follows directly from entropic risk being law-invariant, since law invariance implies that any $X$ with $P(X = E(X)) = 1$ has the same entropic risk as the constant prospect that yields $E(X)$ for every outcome.
\end{mypart}
\begin{mypart}{Continuity}
Entropic risk satisfies continuity (Axiom~\ref{axiom:cont}), i.e. for all prospects $(\vecx, \bm{\vecp}), (\vecx, \bm{\vecq}), (\vecx, \bm{\vecr}) \in \mathcal{P}$ with $\rmer(\vecx, \bm{\vecp}) < \rmer(\vecx, \bm{\vecq}) < \rmer(\vecx, \bm{\vecr})$, there are $\alpha, \beta \in (0, 1)$ such that
\begin{align*}
    \rmer(\vecx, (1 - \alpha) \bm{\vecp} + \alpha \bm{\vecr}) &< \rmer(\vecx, \bm{\vecq}) \\ &< \rmer(\vecx, (1 - \beta) \bm{\vecr} + \beta \bm{\vecp}).
\end{align*}

Let $(\vecx, \bm{\vecp}), (\vecx, \bm{\vecq}), (\vecx, \bm{\vecr}) \in \mathcal{P}$ be three prospects with $\rmer(\vecx, \bm{\vecp}) < \rmer(\vecx, \bm{\vecq}) < \rmer(\vecx, \bm{\vecr})$.
Since expected utility is continuous (see \citealp{Gru21} or \citealp[Theorem 4.6.4]{Wak10}) for any strictly increasing utility function $u$, $E(e^{\gamma X}) = \sum_i p_i e^{\gamma x_i}$ is continuous. Thus, there are $\alpha, \beta \in (0, 1)$ such that
\begin{align*}
    \sum_i ((1-\alpha) p_i + \alpha r_i) e^{\gamma x_i} &<  \sum_i q_i e^{\gamma x_i} \\ &< \sum_i ((1-\beta) r_i + \beta p_i) e^{\gamma x_i}.
\end{align*}
Since $\gamma^{-1} \ln(x)$ is strictly increasing, this directly implies
\begin{align*}
 &\gamma^{-1} \ln(\sum_i ((1-\alpha) p_i + \alpha r_i) e^{\gamma x_i})\\
 &<  \gamma^{-1} \ln(\sum_i q_i e^{\gamma x_i}) \\ &< \gamma^{-1} \ln( \sum_i ((1-\beta) r_i + \beta p_i) e^{\gamma x_i}).
\end{align*}

\end{mypart}
\begin{mypart}{Law invariance}
Entropic risk fulfills law invariance (Axiom~\ref{axiom:lawInv})  since law invariance is implied by weak FSD (see Proposition~\ref{app:prop:all-axiom-relations}). Intuitively, entropic risk is law-invariant since $\rmer(X)$ is determined by the probability distribution associated with $X$.
\end{mypart}
\begin{mypart}{FSD and monotonicity}
\subaxiom{FSD} We prove that entropic risk satisfies strong FSD (Axiom~\ref{axiom:strFSD}), which implies that it also satisfies weak FSD (Axiom~\ref{axiom:weakFSD}). For that, we show $\rmer(X) > \rmer(Y)$ whenever $X$ strongly stochastically dominates $Y$. 

Stochastic dominance has an equivalent definition in terms of expected utility: $X$ strongly stochastically dominates $Y$ if and only if an expected utility maximizer strongly prefers $X$ to $Y$ for all strictly increasing utility functions. 
This equivalency is well-known in general, and we recommend \citet[Proposition~1]{CCH06} for a self-contained proof for discrete random variables.

Thus, if $X$ strongly stochastically dominates $Y$, it holds that the expected utility of $X$ is strictly larger than the expected utility of $Y$ for any strictly increasing utility function, in particular $E(e^{\gamma X}) > E(e^{\gamma Y})$.

Since entropic risk modifies expected utility using the strictly increasing $u^{-1}(x) = \gamma^{-1} \ln(x)$, it can be seen that $E(e^{\gamma X}) > E(e^{\gamma Y})$ implies $\gamma^{-1} \ln(E(e^{\gamma X})) > \gamma^{-1} \ln(E(e^{\gamma Y}))$.

\subaxiom{Monotonicity} Weak monotonicity (Axiom~\ref{axiom:weakMon}), moderate monotonicity (Axiom~\ref{axiom:modMon}), and strong monotonicity (Axiom~\ref{axiom:strMon}) all follow from entropic risk fulfilling strong FSD (Proposition~\ref{app:prop:all-axiom-relations}).
\end{mypart}
\begin{mypart}{Independence}
Entropic risk is independent (Axiom~\ref{axiom:indep}), i.e. for all $(\vecx, \bm{\vecp}), (\vecx, \bm{\vecq}), (\vecx, \bm{\vecr}) \in \mathcal{P}$ and all $\alpha \in (0, 1)$, it holds
\begin{align*}
    &\rmer(\vecx, \bm{\vecp}) < \rmer(\vecx, \bm{\vecq}) \quad \quad  \Leftrightarrow \\
    &\rmer(\vecx,  \alpha \bm{\vecp} + (1-\alpha) \bm{\vecr}) < \rmer(\vecx, \alpha \bm{\vecq} + (1-\alpha) \bm{\vecr}).
\end{align*}

Similarly to continuity, the proof follows from the expected utility being independent, see \citet{Pet21} or \citet[Exercise 2.7.2]{Wak10}. Thus, for all prospects $(\vecx, \bm{\vecp}), (\vecx, \bm{\vecq}), (\vecx, \bm{\vecr}) \in \mathcal{P}$ and all $\alpha \in (0,1)$, it holds
\begin{align*}
    &\sum_i e^{\gamma x_i} p_i < \sum_i e^{\gamma x_i} q_i \quad\quad
    \Leftrightarrow \\&\sum_i e^{\gamma x_i} (\alpha p_i + (1-\alpha)r_i) < \sum_i e^{\gamma x_i} (\alpha q_i + (1-\alpha) r_i).
\end{align*}

Again, since $\ln(x)$ is strictly increasing and $\gamma^{-1} > 0$, this directly implies
\begin{align*}
     &\gamma^{-1} \ln(\sum_i e^{\gamma x_i} p_i) < \gamma^{-1} \ln(\sum_i e^{\gamma x_i} q_i)\quad \quad \Leftrightarrow \\
     &\gamma^{-1} \ln( \sum_i e^{\gamma x_i} (\alpha p_i + (1-\alpha)r_i))\\
     &\quad\quad < \gamma^{-1} \ln(\sum_i e^{\gamma x_i} (\alpha q_i + (1-\alpha) r_i)). 
\end{align*}
\end{mypart}
\begin{mypart}{Infinite gains}
We will prove that entropic risk fulfills strong robustness to infinite gains (Axiom~\ref{axiom:infGainsStr}), i.e. that for any prospect $X$ with $x_i \in \R$ and $p_i > 0$ for some $i$, it holds $\rmer(X) \in \R$. This implies that entropic risk is also weakly robust to infinite gains (Axiom~\ref{axiom:infGainsWeak}).

For these axioms, the codomain of $X$ is $\R \cup \{ - \infty \}$, i.e. we allow for infinite gains, but not for infinite costs. As usual, we use the convention $e^{-\infty} = 0$ and $\ln(0) = - \infty$.

Let $X$ be a prospect with $x_i \in \R$ and $p_i > 0$ for some $i$. It holds $e^{\gamma x_i} > 0$. For any $j$ with $x_j = - \infty$, it holds $e^{\gamma x_j} = 0$. Together, $E(e^{\gamma X}) > 0$, and therefore ultimately $\gamma^{-1} \ln (E(e^{\gamma X})) \in \R$. 

Interestingly, a comment by \citet{BCMP24} about entropic risk having this property is exactly what inspired our definitions of robustness to infinite values: Namely, they observe $\rmer(X) = -\infty$ if and only if $P(X = -\infty) = 1$. We have shown $P(X = -\infty) = 1$ if $\rmer(X) = -\infty$ by contraposition. The other direction, i.e. $\rmer(X) = -\infty$ if $P(X = -\infty) = 1$, follows by definition of entropic risk.
\end{mypart}
\begin{mypart}{Interpretability}
\subaxiom{Normalization} Entropic risk satisfies normalization (Axiom~\ref{axiom:norm}) since it satisfies consistency, which implies normalization.
\subaxiom{Relevance} Entropic risk fulfills relevance (Axiom~\ref{axiom:relevance}) since relevance is implied by normalization and strong monotonicity (see Proposition~\ref{app:prop:all-axiom-relations}).
\subaxiom{Consistency} For consistency (Axiom~\ref{axiom:consistency}), we show $\rmer(c) = c$ for any constant prospect~$c$: $$\rmer(c) = \gamma^{-1} \ln(E(e^{\gamma c})) = \gamma^{-1} \ln(e^{\gamma c}) = c.$$ 
\end{mypart}
\begin{mypart}{Gain-loss consistency}
We prove that entropic risk fulfills gain-loss consistency (Axiom~\ref{axiom:gainLoss}), i.e. $\rmer(X) = \rmer(Y)$ for all prospects $X$, $Y$ with $\rmer(X^+) = \rmer(Y^+)$ and $\rmer(X^-) = \rmer(Y^-)$.

    First, observe that
    \begin{align*}
        &E(e^{\gamma X})\\
        &= \sum_i p_i e^{\gamma x_i} \\
        &= \sum_{x_i < 0} p_i e^{\gamma x_i} +\sum_{x_i = 0} p_i e^0 + \sum_{x_i > 0} p_i e^{\gamma x_i} \\
        &= \sum_{x_i < 0} p_i e^{\gamma x_i} + \sum_{x_i \geq 0} p_i + \sum_{x_i = 0} p_i + \sum_{x_i > 0} p_i e^{\gamma x_i} + \\
        &\sum_{x_i \leq 0} p_i - \sum_{x_i \geq 0} p_i - \sum_{x_i \leq 0} p_i \\
        &= \sum_{i} p_i e^{\gamma x_i^-} + \sum_{x_i = 0} p_i + \sum_{i} p_i e^{\gamma x_i^+} - \sum_{x_i \geq 0} p_i - \sum_{x_i \leq 0} p_i \\
        &= E(e^{\gamma X^-}) + \sum_{x_i = 0} p_i + E(e^{\gamma X^+}) - \sum_{x_i > 0} p_i \\ &- \sum_{x_i = 0} p_i - \sum_{x_i < 0} p_i - \sum_{x_i = 0} p_i \\
        &= E(e^{\gamma X^-}) + E(e^{\gamma X^+}) - 1.
    \end{align*}
    Now, let $X$, $Y$ be two prospects $X$, $Y$ with $\rmer(X^+) = \rmer(Y^+)$ and $\rmer(X^-) = \rmer(Y^-)$. We show that this implies $\rmer(X) = \rmer(Y)$:
    \begin{align*}
    &\rmer(X) = \rmer(Y) \\
    &\Leftrightarrow \gamma^{-1} \ln (E(e^{\gamma X})) = \gamma^{-1} \ln (E(e^{\gamma Y})) \\
    &\Leftrightarrow E(e^{\gamma X}) = E(e^{\gamma Y}) \\
    &\Leftrightarrow E(e^{\gamma X^-}) + E(e^{\gamma X^+}) - 1 = E(e^{\gamma Y^-}) + E(e^{\gamma Y^+}) - 1,         
    \end{align*}
    where the last equality holds since $\rmer(X^+) = \rmer(Y^+)$ and $\rmer(X^-) = \rmer(Y^-)$.
\end{mypart}
\begin{mypart}{Coherence and convexity}
\subaxiom{Translation invariance} Entropic risk satisfies translation invariance (Axiom~\ref{axiom:transInv}), i.e. $\rmer(X + \alpha) = \rmer(X) + \alpha$ for $X = (\vecx, \vecp)$ and $\alpha \in \R$. Recall that the notations $X + \alpha$ and $\gamma X$ are based on the intuition of $X$ as a random variable and thus refer to the values $\vecx$, i.e. $X + \alpha = ((x_1 + \alpha, ..., x_n + \alpha), \vecp)$ and $\gamma X = ((\gamma x_1, ..., \gamma x_n), \vecp)$. 
     \begin{align*}
    \rmer(X + \alpha) &= \gamma^{-1} \ln(E(e^{\gamma (X + \alpha)})) \\
    &= \gamma^{-1} \ln(\sum_i p_i e^{\gamma (x_i + \alpha)}) \\
    &= \gamma^{-1} \ln(e^{\gamma \alpha}) + \gamma^{-1} \ln(\sum_i p_i e^{\gamma x_i}) \\
    &= \alpha + \rmer(X).
     \end{align*}    
\subaxiom{Positive homogeneity} Positive homogeneity (Axiom~\ref{axiom:posHom}) requires that for any for $\beta \geq 0$, it holds ${\rmer(\beta X) = \beta \rmer(X)}$, which is not the case for entropic risk.  
    
    For example, choosing $X = ((1,10), (0.5, 0.5))$, $\gamma = 1$ and $\beta = 2$ yields $\rmer(\beta X) = \rmer((2, 20), (0.5, 0.5)) \approx 19.31,$ but $\beta \ \rmer(X) = 2 \ \rmer((1, 10), (0.5, 0.5)) \approx 18.61$.

    Intuitively, entropic risk violates positive homogeneity because the penalty increases superlinearly with growing costs, such that in the example, costs of $2$ get a higher penalty than twice the penalty of $1$. 
\subaxiom{Subadditivity} Entropic risk does not fulfill subadditivity (Axiom~\ref{axiom:subadd}), i.e. ${\rmer(X +Y) \leq \rmer(X) + \rmer(Y)}$ does not hold for all prospects $X$, $Y$.

    To see this, consider again $X = Y = ((1,10)$, $(0.5, 0.5))$ such that $\rmer(X + Y) = \rmer(2 X) > \rmer(X) + \rmer(Y) = 2 \ \rmer(X)$ (see counterexample for positive homogeneity).

    This behavior makes sense intuitively: Since subadditivity implies $\rmer(n X) \leq n \rmer(X)$ for any $n \in \N$, it excludes risk measures that can express risk growing superlinearly for large amounts, i.e. risk measures that allow $\rmer(n X) > n \rmer(X)$. By using an exponential penalty function, we intuitively penalize higher costs superlinearly. 
\subaxiom{Convexity} Entropic risk fulfills convexity (Axiom~\ref{axiom:convex}). For $X = (\vecx, \vecp)$, $Y = (\vecy, \vecp)$ and $\lambda \in [0, 1]$, we show $\rmer(\lambda X + (1-\lambda) Y) \leq \lambda \rmer(X) + (1-\lambda) \rmer(Y).$
    While the convexity of entropic risk is well-known, it turns out to be surprisingly difficult to find a self-contained proof. 
    We give a proof using a version of Hölder's inequality \citep{Hoe89} for random variables \citep{Fin92}, which for $p, q \in [1, \infty]$ with $\frac{1}{p} + \frac{1}{q} = 1$ reads 
    $$E(|UV|) \leq (E(|U|^p))^{p^{-1}}(E(|V|^q))^{q^{-1}}.$$ The idea to use Hölder's inequality here is due to a similar proof regarding the convexity of the logarithm of the moment generating function of a random variable \citep{Mont13}. Recall that the definition of convexity refers to random variables, and correspondingly, we treat $X$ and $Y$ as random variables in the following: It holds
    \begin{align*}
        \rmer(\lambda X + (1-\lambda) Y) &= \gamma^{-1} \ln(E(e^{\gamma (\lambda X + (1-\lambda) Y) })) \\
        &= \gamma^{-1} \ln(E(e^{\gamma \lambda X} e^{\gamma (1-\lambda) Y})).
    \end{align*}
    We discuss $e^{\gamma (\lambda X + (1-\lambda) Y)} = e^{\gamma \lambda X} e^{\gamma (1-\lambda) Y}$ in a remark at the end of this proof. We now continue by using Hölder's inequality, choosing $p = \lambda^{-1}$ and $q = (1-\lambda)^{-1}$, $U = e^{\gamma \lambda X}$ and $V = e^{\gamma (1-\lambda) Y}$ to get
    \begin{align*}
        &\rmer(\lambda X + (1-\lambda) Y) \\
        &= \gamma^{-1} \ln(E(e^{\gamma \lambda X} e^{\gamma (1-\lambda) Y})) \\
        &= \gamma^{-1} \ln(E(|e^{\gamma \lambda X} e^{\gamma (1-\lambda) Y}|)) \\
        &= \gamma^{-1} \ln(E(|U V|)) \\
        &\leq \gamma^{-1} \ln(E(|U|^p)^{p^{-1}} E(|V|^q)^{q^{-1}}) \\
        &= \gamma^{-1} \ln(E(|e^{\gamma \lambda X}|^{\lambda^{-1}})^\lambda E(|e^{\gamma (1-\lambda) Y}|^{(1-\lambda)^{-1}})^{(1-\lambda)}) \\
        &= \gamma^{-1} \ln(E(e^{\gamma X})^\lambda E(e^{\gamma Y})^{1-\lambda}) \\
        &= \gamma^{-1} \lambda \ln(E(e^{\gamma X})) + \gamma^{-1} (1-\lambda) \ln( E(e^{\gamma Y})) \\
        &= \lambda \rmer(X) + (1-\lambda) \rmer(Y).
    \end{align*}
    
    Remark on $e^{\gamma (\lambda X + (1-\lambda) Y)} = e^{\gamma \lambda X} e^{\gamma (1-\lambda) Y}$: For both interpretations of X as a random variable and as a prospect, we can apply the standard exponentiation multiplication rule.
    In this proof, we treat $X$ and $Y$ as random variables, such that this random variable is defined as 
    $e^{\gamma \lambda X} e^{\gamma (1-\lambda) Y}(\omega) := e^{\gamma \lambda X}(\omega) \cdot e^{\gamma (1-\lambda) Y}(\omega)$ for all $\omega \in \Omega$. Still, the formulation is also valid in terms of prospects when defining the multiplication of the two prospects $e^{\gamma \lambda X}$ and $ e^{\gamma (1-\lambda) Y}$ element-wise, i.e. 
    \begin{align*}
        &e^{\gamma \lambda X} e^{\gamma (1-\lambda) Y} = (e^{\gamma \lambda x_1}  e^{\gamma (1-\lambda) y_1}, ..., e^{\gamma \lambda x_n}  e^{\gamma (1-\lambda) y_n}, \vecp) \\
        &= (e^{\gamma (\lambda x_1 + (1-\lambda) y_1)}, ..., e^{\gamma (\lambda x_n + (1-\lambda) y_n)}, \vecp) \\
        &= e^{\gamma (\lambda X + (1-\lambda) Y)}.
    \end{align*}
\end{mypart}
\begin{mypart}{Comonotone additivity} To show that entropic risk does not satisfy comonotone additivity (Axiom~\ref{axiom:comonAdd}), we give two comonotone prospects $X$, $Y$ with $\rmer(X + Y) \neq \rmer(X) + \rmer(Y)$. Since any prospect is comonotone with itself, we can again choose $X = Y = ((1,10), (0.5, 0.5))$ with $\rmer(X + Y) = \rmer(2 X) \neq \rmer(X) + \rmer(Y) = 2 \ \rmer(X)$ (see counterexample for positive homogeneity).
\end{mypart}
\end{partproof}

\subsection{Value at Risk (VaR)}\label{app:proofs_VaR}

Recall that $$\rmVaR_t(X) := \min \{x \mid P(X > x) \leq t\}$$ for $t \in (0,1)$. For the discrete case and our definition of prospects, this means
$$\rmVaR_t(X) = \min \{x_i \mid \sum_{x_j > x_i} p_j \leq t \}.$$
\paragraph{Choice of $t$.} While $t$ is usually restricted to $t \in (0,1)$ (e.g. \citealp[Definition~3.3]{ADEH99}; \citealp{AT02}; \citealp{EW15}; \citealp[Definition~4.45]{FS16}; \citealp[Section~6.2.3]{SDR21}), the range of $t$ can be extended to include $0$ and $1$, such that $t \in [0, 1]$. In this case, $\rmVaR_0(X)$ is the worst case, i.e. the largest possible costs. $t = 1$ can be included by defining it as the best case $\rmVaR_1(X) := \min \{x_i \mid p_i > 0 \}$ \citep{Meg22}.
Since the worst case and best case are trivial, we restrict our discussion to $t \in (0,1).$

\paragraph{Previously Known Results.} All FSD, coherence and convexity properties of VaR are well-known from finance,
especially since \citet{ADEH99} used VaR as an example of an incoherent risk measure in their seminal paper. We also present these results and most of the corresponding proofs for completeness. See \citet{ADEH99} and \citet{Pfl00} for early discussions of the finance axioms, and \citet[Section~4.4]{FS16} for a current overview. The more unusual properties that we include in our analysis and that we have not seen analysed elsewhere with respect to VaR are risk aversion, continuity and independence as defined in decision theory, gain-loss consistency and its treatment of infinity.

\begin{prop}[Properties of VaR]\leavevmode
\begin{enumerate}[label={(\arabic*)}]
    \item \textbf{Risk aversion:} VaR violates \textred{weak risk aversion}.
    \item \textbf{Continuity:} VaR violates \textred{continuity}.
    \item \textbf{Law invariance:} VaR satisfies \textgreen{law invariance}.
    \item \textbf{FSD and monotonicity:} VaR satisfies \textgreen{moderate monotonicity} and \textgreen{weak FSD}, but violates \textred{strong monotonicity} and \textred{strong FSD}.
    \item \textbf{Independence:} VaR violates \textred{independence}.
    \item \textbf{Infinite gains:} VaR satisfies \textgreen{weak robustness to infinite gains} but violates \textred{strong robustness to infinite gains}.
    \item \textbf{Interpretability:} VaR satisfies \textgreen{normalization} and \textgreen{consistency}, but violates \textred{relevance}.
    \item \textbf{Gain-loss consistency:} VaR satisfies \textgreen{gain-loss consistency}.
    \item \textbf{Coherence and convexity:} VaR satisfies \textgreen{translation invariance} and \textgreen{positive homogeneity}, but violates \textred{subadditivity} and is therefore not coherent. It also violates \textred{convexity}.
    \item \textbf{Comonotone additivity:} VaR satisfies \textgreen{comonotone additivity}.
\end{enumerate}
\end{prop}

\begin{partproof}
\begin{mypart}{Risk aversion}
VaR violates weak risk aversion (Axiom~\ref{axiom:weakRiskAversion}) and thus also strong risk aversion (Axiom~\ref{axiom:strRiskAversion}).
    
    Since weak risk aversion requires $\rmVaR_t(E(X)) \leq \rmVaR_t(X)$ and since VaR is consistent, we give a counterexample with $E(X) > \rmVaR_t(X)$: For any $t \in (0, 1)$, consider $X = ((1,2), (1-p, p))$ with $0 < p < t$.
    This implies $$E(X) = (1-p)+2p = 1+p > \rmVaR_t(X) = 1.$$
\end{mypart}
\begin{mypart}{Continuity} VaR does not satisfy continuity (Axiom~\ref{axiom:cont}). Intuitively, this is true because in the discrete case, VaR can only take  values associated with a positive probability. Therefore, even a small modification of the probability distribution can lead to a discontinuous jump between these discrete values. Formally, continuity demands that for all $(\vecx, \bm{\vecp}), (\vecx, \bm{\vecq}), (\vecx, \bm{\vecr}) \in \mathcal{P}$ with $\rho(\vecx, \bm{\vecp}) < \rho(\vecx, \bm{\vecq}) < \rho(\vecx, \bm{\vecr})$, there are $\alpha, \beta \in (0, 1)$ such that $$ \rho(\vecx, (1 - \alpha) \bm{\vecp} + \alpha \bm{\vecr}) < \rho(\vecx, \bm{\vecq}) < \rho(\vecx, (1 - \beta) \bm{\vecr} + \beta \bm{\vecp}).$$
    To prove that continuity is violated, we show that for each $t \in (0, 1)$, there are three such prospects such that there are no $\alpha, \beta \in (0,1)$ satisfying the equation above.
    
    Consider $X = ((1, 2, 3, 4), (1-t, 0, t, 0))$ $Y = ((1, 2, 3, 4), (0, 1, 0, 0))$ and $Z = ((1, 2, 3, 4), (0, 0, 0, 1))$. It holds $\rmVaR_t(X) = 1 < \rmVaR_t(Y) = 2 < \rmVaR_t(Z) = 4$. Combining $X$ and $Z$ will always result in a risk score higher than the one of $Y$, no matter how small the contribution of $X$ is. Put differently, we show that the left inequality of the equation above cannot be fulfilled. Note that for any $\alpha \in (0,1)$, mixing the probability distributions of $X$ and $Z$ results in the probability distribution $((1-\alpha)(1-t), 0, (1-\alpha)t, \alpha)$. Since the probabilities for $3$ and $4$ already add up to more than $t$, i.e. $(1-\alpha) t + \alpha > t$, it holds
    $\rmVaR_t((1, 2, 3, 4), ((1 - \alpha) (1-t), 0, (1 - \alpha) t, \alpha)) \geq 3 > \rmVaR_t(Y) = 2.$ This shows that continuity is violated for all $t \in (0, 1)$.
\end{mypart}
\begin{mypart}{Law invariance}
Law invariance (Axiom~\ref{axiom:lawInv}) holds for VaR since it is implied by weak FSD (see Proposition~\ref{app:prop:all-axiom-relations}). Also, it is easy to that VaR is law-invariant: It only depends on the induced probability distribution.
\end{mypart}
\begin{mypart}{FSD and monotonicity}
\subaxiom{FSD} We prove that VaR satisfies weak FSD (Axiom~\ref{axiom:weakFSD}): Whenever $X$ weakly stochastically dominates $Y$, i.e. whenever $P(X \leq z) \leq P(Y \leq z)$ for all $z \in \R$, it holds $\rmVaR_t(X) \geq \rmVaR_t(Y)$.

    Let $X = (\vecx, \vecp)$, $Y = (\vecy, \vecq)$, such that $X$ weakly stochastically dominates $Y$ and assume for contradiction that $\rmVaR_t(X) < \rmVaR_t(Y)$. Let $v_x := \rmVaR_t(X)$ and $v_y := \rmVaR_t(Y)$, i.e. we assume $v_x < v_y$.    
    First, $v_y = \min\{y_i \mid \sum_{y_j > y_i} q_j \leq t\}$ implies $\sum_{y_j \geq v_y} q_i >~t$, since $v_y$ is the smallest such value. Together with $v_x < v_y$, it follows $$\sum_{y_j > v_x} q_j = \sum_{y_j > v_x \ \land \ y_j < v_y} q_j + \sum_{y_j \geq v_y} q_i \geq \sum_{y_j \geq v_y} q_i > t. $$
    Since also $\sum_{x_j > v_x} p_j \leq t$, this implies $\sum_{y_j > v_x} q_j > \sum_{x_j > v_x} p_j$.
    To see that this contradicts $X$ weakly stochastically dominating $Y$, recall that weak stochastic dominance means ${P(X \leq z) \leq P(Y \leq z)}$ for any $z \in \R$. In particular,
    \begin{align*}
    P(X \leq v_x) &\leq (Y \leq v_x) \\
    \Leftrightarrow \sum_{x_j \leq v_x} p_j &\leq  \sum_{y_j \leq v_x} q_j \\
    \Leftrightarrow \sum_{x_j > v_x} p_j &\geq \sum_{y_j > v_x} q_j,        
    \end{align*}
    which contradicts $\sum_{y_j > v_x} q_j > \sum_{x_j > v_x} p_j$.

    This proves that weak FSD is fulfilled for all $t \in (0, 1)$.
    
    \item \textbf{\textred{Strong FSD} } VaR violates strong FSD (Axiom~\ref{axiom:strFSD}) because VaR violates strong monotonicity, and strong FSD implies strong monotonicity (see Proposition~\ref{app:prop:all-axiom-relations}).
\subaxiom{Monotonicity} We show that VaR fulfils moderate monotonicity (Axiom~\ref{axiom:modMon}), and thus also weak monotonicity (Axiom~\ref{axiom:weakMon}). 

    We show (i) $\rmVaR_t(X) \geq \rmVaR_t(Y)$ for all $X = (\vecx, \vecp), Y = (\vecy, \vecp)$ with $x_i \geq y_i$ for all $i \in \{1, ..., n\}$ and (ii) $\rmVaR_t(X) > \rmVaR_t(Y)$ for all $X = (\vecx, \vecp), Y = (\vecy, \vecp)$ with $x_i > y_i$ for all $i \in \{1, ..., n\}$ (Axiom~\ref{axiom:modMon}).
    
    Statement (i) follows from weak monotonicity, which follows from the fact that VaR fulfils weak FSD (see below). Regarding (ii), intuitively, the probability distribution of $X$ can be constructed from $Y$ by shifting the probability mass of each $x_i$ to a strictly larger value, thus also shifting VaR to a strictly larger value. To show this formally, consider two prospects $X = (\vecx, \vecp), Y = (\vecy, \vecp)$ with $x_i > y_i$ for all $i \in \{1, ..., n\}$ and assume for contradiction that $\rmVaR_t(X) \leq \rmVaR_t(Y)$.
    
    Let $v_x := \rmVaR_t(X)$ and $v_y := \rmVaR_t(Y)$.
    From the definition, it follows $\sum_{x_j > v_x} p_j \leq t$ and, since $v_x$ is the smallest such value, $\sum_{x_j \geq v_x} p_j > t$. Analogously, $\sum_{y_j \geq v_y} p_j > t$. Recall that we assume $v_x \leq v_y$ and $x_i > y_i$ for all $i \in \{1, ..., n\}$. Thus, $y_j > v_y$ implies $x_j > v_y$, and further $y_j = v_y$ also implies $x_j > v_y$ for $j \in \{1, ..., n\}$. It follows
    
    $$\sum_{x_j > v_x} p_j \geq \sum_{x_j > v_y} p_j \geq \sum_{y_j > v_y} p_j + \sum_{y_j = v_y} p_j = \sum_{y_j \geq v_y} p_j > t,$$
    which contradicts $\sum_{x_j > v_x} p_j \leq t$. 

    Thus, VaR satisfies weak and moderate monotonicity for all $t \in (0, 1)$. 
    
    \item \textbf{\textred{Strong monotonicity} } To see that VaR violates strong monotonicity (Axiom~\ref{axiom:strMon}), we give two prospects $X = (\vecx, \vecp)$, $Y = (\vecy, \vecp)$ with $x_i \geq y_i$ for all $i \in \{1, ..., n\}$ and $x_i > y_i$ for some $i \in \{1, ..., n\}$ with $p_i > 0$, but for which $\rmVaR_t(X) \leq \rmVaR_t(Y)$ holds:

    Consider $X = ((1, 5), (0.8, 0.2))$, $Y = ((3, 5), (0.8, 0.2))$ and $t = 0.1$. It holds $$\rmVaR_{0.1}(X) = \rmVaR_{0.1}(Y) = 5,$$ which violates strong monotonicity. It is easy to see that such a violation can be constructed for any $t \in (0, 1)$ by choosing $P(X = 5) > t$.
    
    Intuitively, this counterexample exploits the fact that VaR only focuses on the respective critical tail of the distribution, and cannot distinguish distributions that only differ with respect to the better cases, i.e. the lower end of the distribution. 
\end{mypart}
\begin{mypart}{Independence}
VaR does not fulfill independence (Axiom~\ref{axiom:indep}): Independence states that for any three prospects $(\vecx, \bm{\vecp}), (\vecx, \bm{\vecq}), (\vecx, \bm{\vecr}) \in \mathcal{P}$ and any $\alpha \in (0, 1)$, it holds
    \begin{align*}
        \rmVaR_t(\vecx, \bm{\vecp}) &< \rmVaR_t(\vecx, \bm{\vecq}) \\ \Leftrightarrow \rmVaR_t(\vecx,  \alpha \bm{\vecp} + (1-\alpha) \bm{\vecr}) &< \rmVaR_t(\vecx, \alpha \bm{\vecq} + (1-\alpha) \bm{\vecr}).
    \end{align*}
    To see that VaR does not satisfy independence, consider $X = ((1, 2, 3), (1, 0, 0)$, $Y = ((1, 2, 3), (0, 1, 0))$ with $\rmVaR_t(X) = 1 < \rmVaR_t(Y) = 2$, i.e. $X$ is preferred to $Y$. This preference disappears when they are both combined with a worse prospect $Z = ((1, 2, 3), (0, 0, 1))$: For $\alpha < 1-t$, it holds $1-\alpha > t$ and
    \begin{align*}
        &\phantom{{}={}} \rmVaR_t((1, 2, 3), (\alpha, 0, 1-\alpha)) \\ &= \rmVaR_t((1, 2, 3), (0, \alpha, 1-\alpha)) \\ &= 3.
    \end{align*}
    Intuitively, this example works because by combining both $X$ and $Y$ with a sufficiently worse $Z$, $\rmVaR_t$ can no longer distinguish the two resulting prospects: The risk captured by $\rmVaR_t$ is dominated by $Z$. This counterexample works for any $t \in (0, 1)$.
\end{mypart}
\begin{mypart}{Infinite gains}
VaR is weakly robust to infinite gains (Axiom~\ref{axiom:infGainsWeak}) because for any $t \in (0,1)$, there is a prospect $X$ with $x_i = - \infty$ and $p_i > 0$ for some $i \in \{1, ..., n\}$, such that $\rmVaR_t(X) \in \R$. Namely, $\rmVaR_t(X) \in \R$ holds whenever $P(X = -\infty) < 1 - t$, since then $ P(X > - \infty) > t$, i.e. $-\infty$ cannot be selected by VaR. Recall that when talking about infinite gains $- \infty$, the codomain of $\rmVaR_t$ is defined as $\R_{-\infty}$. Thus, $\rmVaR_t(X) \neq -\infty$ implies $\rmVaR_t(X) \in \R$.

To see that VaR is not strongly robust to infinite gains (Axiom~\ref{axiom:infGainsStr}), we show that $\rmVaR_t(X) \in \R$ does not hold for every prospect $X$ with $x_i \in \R$ and $p_i > 0$ for some $i \in \{1, ..., n\}$. Namely, whenever $P(X = -\infty) \geq 1-t$, it holds $P(X > -\infty) \leq t$. Thus, $\rmVaR_t(X) = -\infty$.
\end{mypart}
\begin{mypart}{Interpretability}
\subaxiom{Normalization} It is easy to see that VaR fulfills consistency (see below), which implies normalization (Axiom~\ref{axiom:norm}).
\subaxiom{Relevance} To see that VaR does not fulfill relevance (Axiom~\ref{axiom:relevance}), recall that relevance demands $\rmVaR_t(X) > 0$ for any prospect $X$ with $x_i \geq 0$ for all $i \in \{1, ..., n\}$ and $x_i > 0$ for some $i$ with $p_i > 0$.
    
    For $t \in (0,1)$, it is easy to see that VaR violates this whenever $X$ is as specified, and $P(X > 0) \leq t$. This implies $\rmVaR_t(X) = 0$, violating relevance. For example, for $t = 0.2$, consider $X = ((0, 5), (0.9, 0.1))$: It holds $\rmVaR_{0.2}(X) = 0$. 
\subaxiom{Consistency} It is easy to see that VaR fulfills consistency (Axiom~\ref{axiom:consistency}), since for any constant prospect $c \in \R$, it holds $\rmVaR_t(c) = c$. 
\end{mypart}
\begin{mypart}{Gain-loss consistency}
VaR fulfills gain-loss consistency (Axiom~\ref{axiom:gainLoss}), i.e. for any two prospects $X$, $Y$ with $\rmVaR_t(X^+) = \rmVaR_t(Y^+)$ and $\rmVaR_t(X^-) = \rmVaR_t(Y^-)$, it holds $\rmVaR_t(X) = \rmVaR_t(Y)$.

    To show this, let $X, Y$ be two prospects with $\rmVaR_t(X^+) = \rmVaR_t(Y^+)$ and $\rmVaR_t(X^-) = \rmVaR_t(Y^-)$. We show $\rmVaR_t(X) = \rmVaR_t(Y)$ by distinguishing three cases. Note that $\rmVaR_t(X^+) \geq 0$, since $X^+$ is obtained by setting all values $x_i < 0$ to $0$, and analogously, $\rmVaR_t(X^-) \leq 0$.
    
    First, assume $\rmVaR_t(X^+) > 0$. It is easy to see from the definition of VaR that this implies $\rmVaR_t(X) = \rmVaR_t(X^+)$, i.e. it does not impact the result whether all values $x_i < 0$ are set to $0$ or not. Analogously, since $\rmVaR_t(Y^+) = \rmVaR_t(X^+)$, it also holds $\rmVaR_t(Y^+) > 0$ and $\rmVaR_t(Y) = \rmVaR_t(Y^+)$. Thus, $$\rmVaR_t(X) = \rmVaR_t(X^+) = \rmVaR_t(Y^+) = \rmVaR_t(Y).$$
    
    Second, assume $\rmVaR_t(X^+) = 0$ and $\rmVaR_t(X^-) < 0$. Since $\rmVaR_t(X^-) < 0$, the values $x_i > 0$ do not impact the result, and it makes no difference to set them to $0$, i.e. $\rmVaR_t(X) = \rmVaR_t(X^-)$. Analogously, since $\rmVaR_t(Y^-) = \rmVaR_t(X^-)$, it also holds $\rmVaR_t(Y^-) < 0$ and $\rmVaR_t(Y) = \rmVaR_t(Y^-)$. Thus,
    $$\rmVaR_t(X) = \rmVaR_t(X^-) = \rmVaR_t(Y^-) = \rmVaR_t(Y).$$

    Third, assume $\rmVaR_t(X^+) = 0$ and $\rmVaR_t(X^-) = 0$. In this case, $\rmVaR_t(X^+) = 0$ implies $\rmVaR_t(X) \leq 0$ and $\rmVaR_t(X^-) = 0$ implies $\rmVaR_t(X) \geq 0$. Together, $\rmVaR_t(X) = 0$. Analogously, since $\rmVaR_t(Y^+) = \rmVaR_t(X^+)$ and $\rmVaR_t(Y^-) = \rmVaR_t(X^-)$, it follows $\rmVaR_t(Y) = 0$. Thus, $\rmVaR_t(X) = 0 = \rmVaR_t(Y)$.

    In summary, this proves gain-loss consistency for all $t \in (0, 1)$.
\end{mypart}
\begin{mypart}{Coherence and convexity}
\subaxiom{Translation invariance} We show that VaR fulfills translation invariance (Axiom~\ref{axiom:transInv}), i.e. $\rmVaR_t(X + \alpha) = \rmVaR_t(X) + \alpha$ for all $\alpha \in \R$, $X \in \mathcal{P}$. Intuitively, it is easy to see that shifting the entire probability distribution by $\alpha$ should also shift the value selected by VaR by $\alpha$.
    
    For $t \in (0, 1)$, it holds
    \begin{align*}
    \rmVaR_t(X + \alpha) &= \min \{x_i + \alpha \mid \sum_{x_j > x_i} p_j \leq t \} \\
    &= \min \{x_i \mid \sum_{x_j > x_i} p_j \leq t \} + \alpha \\
    &= \rmVaR_t(X) + \alpha.
    \end{align*}
\subaxiom{Positive homogeneity} To prove that VaR fulfils positive homogeneity (Axiom~\ref{axiom:posHom}), we show $\rmVaR_t(\beta X) = \beta \rmVaR_t(X)$ for all $\beta \geq 0$, $X \in \mathcal{P}$: Intuitively, scaling all values by $\beta$ should also scale the value selected by VaR by $\beta$.
    
    Formally, for $t \in (0, 1)$, it holds
    \begin{align*}
    \rmVaR_t(\beta X) &= \min \{\beta x_i \mid \sum_{x_j > x_i} p_j \leq t \} \\
    &= \beta \min \{x_i \mid \sum_{x_j > x_i} p_j \leq t \} = \beta \rmVaR_t(X).
    \end{align*}
\subaxiom{Subadditivity} The fact that VaR violates subadditivity (Axiom~\ref{axiom:subadd}) is one of its most well-known properties, and is seen as a crucial flaw of VaR due to the interpretation of the property as incentivising diversification \citep{ADEH99}: There are situations where VaR discourages diversification and leads to a concentration of risk. To show that VaR violates subadditivity, we give two prospects $X = (\vecx, \vecp)$, $Y = (\vecy, \vecp)$ such that $\rmVaR_t(X + Y) > \rmVaR_t(X) + \rmVaR_t(Y)$.

    We adapt the counterexample given by \citet{ADEH99}: Consider $X = ((10, 1, 1), (0.08, 0.08, 0.84))$, $Y = ((1, 10, 1), (0.08, 0.08, 0.84))$, i.e. both prospects yield the same distribution, namely costs of $10$ with probability $0.08$ and costs of 1 with probability $0.92$. However, the higher costs of $10$ are associated with a different underlying outcome in the two prospects, which means that these costs are incurred in different situations depending on the prospect. 
    
    For $t = 0.1$, $\rmVaR_{0.1}(X) = \rmVaR_{0.1}(Y) = 1$. However, since $X + Y = ((11, 11, 2), (0.08, 0.08, 0.84))$ yields $11$ with probability $0.16$ and $2$ with probability $0.84$, it holds $$\rmVaR_{0.1}(X + Y) = 11 > \rmVaR_{0.1}(X) + \rmVaR_{0.1}(Y) = 1 + 1.$$

    This counterexample can be adapted for any $t \in (0, 1)$. 
\subaxiom{Convexity} We show that VaR violates convexity (Axiom~\ref{axiom:convex}) by showing that if a risk measure satisfies positive homogeneity but violates subadditivity, this implies that is also violates convexity (this idea is mentioned without proof in \citealp{FS10}).
    Recall that convexity demands $\rho(\lambda X + (1 - \lambda) Y) \leq \lambda \rho(X) + (1- \lambda) \rho(Y)$ for all $X, Y \in \mathcal{P}$ and $\lambda \in [0, 1]$.

    Let $\rho$ be a risk measure that satisfies positive homogeneity and violates subadditivity and let $X, Y \in \mathcal{P}$ be two prospects with $\rho(X + Y) > \rho(X) + \rho(Y)$. Further, let $X' := 2X$ and $Y' := 2Y$. Recall that such a factor is applied element-wise to $\vecx$, i.e. $\alpha X := (\alpha \vecx, \vecp) = ((\alpha x_1, ..., \alpha x_n), \vecp)$ for $\alpha \in \R$. It holds
    \begin{align*}
        \rho(X + Y) &> \rho(X) + \rho(Y) \\
        \Leftrightarrow \ \rho(0.5 X' + 0.5 Y') &> \rho(0.5 X') + \rho(0.5 Y') \\
        \Leftrightarrow \ \rho(0.5 X' + 0.5 Y') &> 0.5 \rho(X') + 0.5 \rho(Y'),
    \end{align*}
which means that $\rho$ is not convex.
Since VaR fulfills positive homogeneity and violates subadditivity for $t \in (0, 1)$, this implies that it violates convexity for $t \in (0, 1)$. Of course, the given proof also allows to construct counterexamples for convexity based on the counterexamples for subadditivity presented above.
\end{mypart}
\begin{mypart}{Comonotone additivity}
VaR satisfies comonotone additivity (Axiom~\ref{axiom:comonAdd}). We refer to \citet[Lemma~4.90 and Remark~4.91]{FS16}.
Note that their proof refers to random variables on a general measurable space $(\Omega, \mathcal{F})$ and thus also holds for our discrete setting.
We do not include the proof here since it is quite extensive and not very self-contained. 
Furthermore, comonotonicity is not one of our key properties that we are interested in regarding the application in model checking.
\end{mypart}
\end{partproof}

\subsection{Conditional Value at Risk (CVaR)}\label{app:proofs_CVaR}

Recall the discrete definition of CVaR:
Let $t \in (0, 1)$ and let $v := \rmVaR_t(X)$.
For $P(X > v) > 0$, let 
\begin{align*}
&\rmCVaR_t(X) =\\ 
&\quad\frac{1}{t} \bigg(P(X > v)E(X \mid X > v) ~+~ (t - P(X > v))v\bigg).
\end{align*}
For $P(X > v) = 0$, let $\rmCVaR_t(X) := v$. 

\paragraph{Rewriting the Definition.} For $P(X > v) > 0$, we can rewrite this equation using our definition of prospects. First, note that the conditional expectation is defined as 
\begin{align*}
E(X \mid X > v) &= \sum_x x P(X = x \mid X > v) \\
&= \sum_x x \frac{P(X = x \land X > v)}{P(X > v)} \\
&= \frac{1}{P(X > v)} \sum_x x P(X = x \land X > v) \\
&= (\sum_{x_i > v} p_i)^{-1} \sum_{x_i > v} x_i p_i.
\end{align*}
Conveniently, observe that this implies 
\begin{align*}
&P(X > v) E(X \mid X > v) = \\
 &(\sum_{x_i > v} p_i) (\sum_{x_i > v} p_i)^{-1} \sum_{x_i > v} x_i p_i = \sum_{x_i > v} x_i p_i,    
\end{align*}
which we will use frequently in our proofs. Therefore, for $t > 0$ and $P(X > v) > 0$, 
\begin{align*}
&\rmCVaR_t(X) \\
&= \frac{1}{t} (P(X > v)E(X \mid X > v) + (t - P(X > v))v) \\
&= \frac{1}{t} (\sum_{x_i > v} x_i p_i + (t - \sum_{x_i > v} p_i) v).
\end{align*}

Note that this last line also holds for $P(X > v) = 0$, i.e. for $t > 0$ and $P(X > v) = 0$, it also holds
$$\rmCVaR_t(X) = v = \frac{1}{t} \bigg(\sum_{x_i > v} x_i p_i + (t - \sum_{x_i > v} p_i) v\bigg).$$ Therefore, our proofs will usually directly rewrite the definition of CVaR like this, such that we do not need to distinguish between $P(X > v) > 0$ and $P(X > v) = 0$ and do not need to worry about $E(X \mid X > v)$ being undefined.

\paragraph{Choice of $t$.} Similarly to VaR, note that CVaR is usually only defined for $t \in (0, 1]$ (e.g \citealp[Definition~4.48]{FS16}; \citealp[Equation~6.23]{SDR21}) or $t \in (0, 1)$ (e.g. \citealp{RU00}; \citealp{EW15}). 

Again, similarly to VaR, CVaR can also be defined for $t\in[0,1]$: We can include $t = 1$ by using the same definition, reducing to the expectation, and $t = 0$ by setting $\rmCVaR_0(X) := \rmVaR_0(X)$, reducing to the worst case \citep{Meg22}. As \citet{Meg22} points out, these two observations mean that choosing $t \in [0, 1]$ allows us to smoothly interpolate between the worst case $\rmCVaR_0(X)$ and the expected value $\rmCVaR_1(X)$. These risk measures $\rmwc$ and $\rmex$ are exactly the two extremes that we introduced in the beginning, arguing that a good risk measure should be less conservative than the worst case, but more risk-averse than the expected value.

However, since both these cases are trivial and usually excluded from the definition of CVaR (e.g \citealp[Definition~4.48]{FS16}; \citealp[Equation~6.23]{SDR21}, \citealp{RU00}; \citealp{EW15}), we restrict our discussion to $t \in (0,1).$

\paragraph{Previously Known Results.} Of the axioms analysed in the following, the coherence, interpretability and FSD properties of CVaR are well-known (see e.g. \citealp{Pfl00}; \citealp{AT02}; \citealp[Section~4.4]{FS16}) since CVaR is a risk measure used in finance and these are the axioms that are particularly relevant to the application in financial risk management. We are not aware of discussions of CVaR regarding its treatment of infinity and regarding the axioms we adapted from decision theory, i.e.\ gain-loss consistency, independence, and continuity, although there are of course related notions of continuity in finance. 

\begin{prop}[Properties of CVaR]\label{app:prop:CVaR}\leavevmode
\begin{enumerate}[label={(\arabic*)}]
    \item \textbf{Risk aversion:} CVaR satisfies \textgreen{strong risk aversion}.
    \item \textbf{Continuity:} CVaR satisfies \textgreen{continuity}.
    \item \textbf{Law invariance:} CVaR satisfies \textgreen{law invariance}.
    \item \textbf{FSD and monotonicity:} CVaR satisfies \textgreen{moderate monotonicity} and \textgreen{weak FSD}, but violates \textred{strong monotonicity} and \textred{strong FSD}.
    \item \textbf{Independence:} CVaR violates \textred{independence}.
    \item \textbf{Infinite gains:} CVaR satisfies \textgreen{weak robustness to infinite gains} but violates \textred{strong robustness to infinite gains}.
    \item \textbf{Interpretability:} CVaR satisfies \textgreen{normalization}, \textgreen{consistency}, and \textgreen{relevance}.
    \item \textbf{Gain-loss consistency:} CVaR satisfies \textgreen{gain-loss consistency}.
    \item \textbf{Coherence and convexity:} CVaR satisfies \textgreen{translation invariance}, \textgreen{positive homogeneity}, \textgreen{subadditivity}, and \textgreen{weak monotonicity}, and is therefore coherent. It also satisfies \textgreen{convexity}.
    \item \textbf{Comonotone additivity:} CVaR satisfies \textgreen{comonotone additivity}.
\end{enumerate}
\end{prop}

\begin{partproof}

\paragraph{(0) \textbf{A useful construction.}}
For any $\rmCVaR_t(X)$, we can construct $X'$ such that $\rmex(X') = \rmCVaR_t(X)$ and the cost vector of $X$ remains unchanged.
This idea is useful for several of the following proofs
Obviously, the fact that such an $X'$ can be constructed is trivial since any constant prospect with $P(X' = \rmCVaR_t(X)) = 1$ always yields $\rmex(X') = \rmCVaR_t(X)$. However, the purpose of this section is to showcase a certain way of constructing $X'$ that will be useful later: Namely, $X'$ is derived from $X$ by restricting $X$ to the $t$-part of the probability distribution that is relevant for CVaR, i.e. by scaling up the probabilities of that tail and setting the other probabilities to $0$. We can then regard $\rmCVaR_t(X)$ as the expected value of a prospect $X'$ that is intuitively just $X$ restricted to the $t$-tail. 

Formally, given some prospect $X = (\vecx, \vecp)$ and some $t \in (0, 1]$, we construct $X' = (\vecx', \vecp')$ as follows:

First $\vecx' = \vecx$, i.e. the value vector remains unchanged.

Second, to get $\vecp'$, we scale each probability that is involved in the calculation of the CVaR by $\frac{1}{t}$: Formally, $p_i' := \frac{p_i}{t}$ whenever $x_i > v$. The remaining probability is assigned to $v$: Let $j$ be some index such that $x_j = v$, and let $p_j' := 1 - \sum_{x_i > v} \frac{p_i}{t}$. The other probabilities $p_i'$ are set to $0$, i.e. $p_i' = 0$ for all $i$ with $x_i < v$ and $p_i' = 0$ for all but one $i$ with $x_i = v$.

We give an example of this construction before proving its relevant properties formally: Consider again $X = ((1, 2, 3, 4, 5)$, $(0.25, 0.3, 0.2, 0.1, 0.15))$ with $\rmCVaR_{0.4}(X) = 3$. The construction explained above results in $X' = ((1, 2, 3, 4, 5), (0, 0, 0.375, 0.25, 0.375)$. It can be seen that the expected value of the constructed prospect indeed equals the CVaR of the original prospect, i.e. $\rmex(X') = 4 = \rmCVaR_{0.4}(X)$.

    We now show that (1) the constructed $X'$ is a valid prospect and that (2) ${\rmex(X') = \rmCVaR_t(X)}$ holds in general.

    Regarding (1), we have to prove (i) $0 \leq p_i' \leq 1$ for all $i \in \{0, ..., 1\}$ and (ii) $\sum_{i} p_i' = 1$. For (i), we prove $0 \leq p_i' \leq 1$ for all three cases of $p_i'$: First, since $p_i \geq 0$ and $t > 0$, it holds $\frac{p_i}{t} \geq 0$. From the definition of $v = \rmVaR_t(X)$, it follows $\sum_{x_i > v} p_i \leq t$ and thus in particular, $p_i \leq t$ and therefore, $\frac{p_i}{t} \leq 1$. This yields $0 \leq p_i' \leq 1$ whenever $p_i' = \frac{p_i}{t}$. Second, for $p_j' = 1 - \sum_{x_i > v} \frac{p_i}{t}$, we know $p_i \geq 0$ and $t > 0$, which implies $\sum_{x_i > v} \frac{p_i}{t} \geq 0$. It follows $p_j' \leq 1$. To see $p_j' \geq 0$, recall $\sum_{x_i > v} p_i \leq t$ which implies $\frac{1}{t} \sum_{x_i > v} p_i \leq 1$ and note $p_j' = 1 - \sum_{x_i > v} \frac{p_i}{t} = 1 - \frac{1}{t} \sum_{x_i > v} p_i \geq 0$. Third, $0 \leq p_i' \leq 1$ also obviously holds for all $p_i' = 0$. 
    Thus, we have proven $0 \leq p_i' \leq 1$ for all $p_i'$.

    The statement (ii) $\sum_{i} p_i' = 1$ directly follows from the definition of $p_i'$:
    $$\sum_{i} p_i' = \sum_{x_i = v} p_i' + \sum_{x_i > v} p_i' = 1 - \sum_{x_i > v} \frac{p_i}{t} + \sum_{x_i > v} \frac{p_i}{t} = 1.$$

    Regarding (2), we now show $\rmex(X') = \rmCVaR_t(X)$, where $j$ is still the index with $x_j = v$ and ${p_j' = 1 - \sum_{x_i > v} \frac{p_i}{t}}$:
    \begin{align*}
        &\rmCVaR_t(X) \\
        &= \frac{1}{t} (P(X > v)E(X \mid X > v) + (t - P(X > v))v) \\
    &= \frac{1}{t} (\sum_{x_i > v} x_i p_i + (t - \sum_{x_i > v}) v) \\
    &= \sum_{x_i > v} x_i \frac{p_i}{t} + (1 - \sum_{x_i > v} \frac{p_i}{t}) v \\
    &= \sum_{x_i > v} x_i p_i' + p_j' v \\
    &= \rmex(X').
    \end{align*}

    Thus, we have shown that for each prospect $X$ and $t \in (0,1]$, we can construct a valid prospect $X'$, such that $\rmex(X') = \rmCVaR_t(X)$ and the prospects $X$ and $X'$ agree on the cost vector.

\begin{mypart}{Risk aversion}
CVaR fulfills weak risk aversion (Axiom~\ref{axiom:weakRiskAversion}) and even strong risk aversion (Axiom~\ref{axiom:strRiskAversion}) for all $t \in [0, 1)$.

        We prove strong risk aversion, which implies weak risk aversion. Recall that strong risk aversion demands $\rmCVaR_t(E(X)) < \rmCVaR_t(X)$ unless $P(X = E(X)) = 1$, in which case $\rmCVaR_t(E(X)) = \rmCVaR_t(X)$. From consistency, we know $\rmCVaR_t(E(X)) = E(X)$, so we need to show $E(X) < \rmCVaR_t(X)$ unless $P(X = E(X)) = 1$, in which case $E(X) = \rmCVaR_t(X)$.
        
        The second part is straightforward: If $P(X = E(X)) = 1$, law invariance and consistency imply $\rmCVaR_t(X) = E(X)$.

        This leaves us with the main part of the proof: We now show $E(X) < \rmCVaR_t(X)$ if ${P(X = E(X)) < 1}$. Intuitively, this seems clear: Since $\rmCVaR_t(X)$ is the expected value over some upper tail of the distribution, it should be higher than the expected value over the whole distribution. To show this formally, we use the idea introduced in Part (0) of this proof: We construct a prospect $X'$ with $\rmCVaR_t(X) = \rmex(X')$. Now, we need to show $\rmex(X') > \rmex(X)$. We will prove this by showing that $X'$ strongly stochastically dominates $X$, then allowing us to exploit that the expected value fulfills strong FSD, i.e. that $\rmex(X') > \rmex(X)$ if $X'$ strongly stochastically dominates $X$.
        
        We now show that $X'$ strongly stochastically dominates $X$, i.e. that (1) $P(X' \leq z) \leq P(X \leq z)$ for all $z \in \R$ and that (2) $P(X' \leq z) < P(X \leq z)$ for some $z \in \R$.

        To prove (1), assume for contradiction that there is some $z \in \R$ with $P(X' \leq z) > P(X \leq z)$. We distinguish two cases with respect to the relation of $z$ and $v = \rmVaR_t(X)$:

        First, if $z < v$, the definition of $X'$ implies $P(X' \leq z) = \sum_{x_i' \leq z} p_i' = 0$, since $p_i' = 0$ holds whenever $x_i' < v$. This constitutes a contradiction to the assumption $P(X' \leq z) > P(X \leq z)$.

        Otherwise, it holds $z \geq v$. In this case, $P(X' \leq z) > P(X \leq z)$ also leads to a contradiction. Recall that $x_i' = x_i$ for all $i$. It holds
\begin{align*}
    &P(X' \leq z) > P(X \leq z) \\
    &\Leftrightarrow \sum_{x_i \leq z} p_i' > \sum_{x_i \leq z} p_i \\
    &\Leftrightarrow \sum_{x_i \leq z \land x_i > v} \frac{p_i}{t} + (1 - \sum_{x_i > v} \frac{p_i}{t}) > \sum_{x_i \leq z} p_i \\
    &\Leftrightarrow \frac{1}{t} \sum_{x_i \leq z \land x_i > v} p_i + (1 - \frac{1}{t} \sum_{x_i > v} p_i) \\
    &\quad\quad > \frac{1}{t} \sum_{x_i \leq v} p_i + \frac{1}{t} \sum_{x_i \leq z \land x_i > v} p_i + (1 - \frac{1}{t}) \sum_{x_i \leq z} p_i \\
    &\Leftrightarrow 1 - \frac{1}{t} \sum_{x_i > v} p_i > \frac{1}{t} \sum_{x_i \leq v} p_i + (1 - \frac{1}{t}) \sum_{x_i \leq z} p_i \\
    &\Leftrightarrow 1 > \frac{1}{t}  + (1 - \frac{1}{t}) \sum_{x_i \leq z} p_i \\
    &\Leftrightarrow 1 - \frac{1}{t} > (1 - \frac{1}{t}) \sum_{x_i \leq z} p_i \\
    &\Leftrightarrow 1 < \sum_{x_i \leq z} p_i.
\end{align*}
For the last step, we divide by $1 - \frac{1}{t}$ on both sides. Note that $t < 1$ implies $\frac{1}{t} > 1$, which implies $1 - \frac{1}{t} < 0$. The last equation is obviously a contradiction, since the such a sum over any part of a probability distribution is bounded by $1$.

Thus, $P(X' \leq z) \leq P(X \leq z)$ for all $z \in \R$, i.e. we have shown that $X'$ weakly stochastically dominates~$X$.

For (2), we now show $P(X' \leq z) < P(X \leq z)$ for some $z \in \R$, finishing the proof that $X'$ strongly stochastically dominates $X$. For this, consider $z = \min\{x_i \mid p_i > 0\}$. Note that $v \geq z$.

If $v > z$, it holds $$P(X' \leq z) = \sum_{x_i \leq z} p_i' = 0 < P(X = z) \leq P(X \leq z),$$ since $p_i' = 0$ if $x_i < v$. Otherwise, if $v = z$, it holds 
\begin{align*}
P(X' \leq z) &< P(X \leq z) \\
\Leftrightarrow \sum_{x_i \leq z} p_i' &< \sum_{x_i \leq z} p_i \\
\Leftrightarrow 1 - \frac{1}{t} \sum_{x_i > v} p_i &< \sum_{x_i = v} p_i \\
1 &< \frac{1}{t} \sum_{x_i > v} p_i + \sum_{x_i = v} p_i,
\end{align*}
where the last inequality has to be true since $\sum_{x_i > v} p_i + \sum_{x_i = v} p_i = 1$ and $\frac{1}{t} > 1$.

Thus, we have shown that $X'$ strongly stochastically dominates $X$.

We can therefore use the fact that the expected value fulfills strong FSD, i.e. $X'$ strongly stochastically dominating $X$ implies $\rmex(X') > \rmex(X)$. In conclusion, this proves $$\rmCVaR_t(X) = \rmex(X') > \rmex(X).$$
\end{mypart}
\begin{mypart}{Continuity}
CVaR fulfills continuity (Axiom~\ref{axiom:cont}) for $t \in (0, 1]$, i.e. for all $(\vecx, \bm{\vecp}), (\vecx, \bm{\vecq}), (\vecx, \bm{\vecr}) \in \mathcal{P}$ with $\rmCVaR_t(\vecx, \bm{\vecp}) < \rmCVaR_t(\vecx, \bm{\vecq}) < \rmCVaR_t(\vecx, \bm{\vecr})$, there are $\alpha, \beta \in (0, 1)$ such that 
\begin{align*}
    &\rmCVaR_t(\vecx, (1 - \alpha) \bm{\vecp} + \alpha \bm{\vecr}) \\
    &< \rmCVaR_t(\vecx, \bm{\vecq}) \\
    &< \rmCVaR_t(\vecx, (1 - \beta) \bm{\vecr} + \beta \bm{\vecp}).
\end{align*}

        Let $t \in (0, 1)$. We will first show the left inequality of the equation, i.e. that for three such prospects, there is an $\alpha \in (0, 1)$ such that $\rmCVaR_t(\vecx, (1 - \alpha) \bm{\vecp} + \alpha \bm{\vecr}) < \rmCVaR_t(\vecx, \bm{\vecq})$.
        
        Let $(\vecx, \bm{\vecp}), (\vecx, \bm{\vecq}), (\vecx, \bm{\vecr}) \in \mathcal{P}$ be three prospects with $\rmCVaR_t(\vecx, \bm{\vecp}) < \rmCVaR_t(\vecx, \bm{\vecq}) < \rho(\vecx, \bm{\vecr})$. Let $v_p = \rmVaR_t(\vecx, \vecp)$, $v_q = \rmVaR_t(\vecx, \vecq)$, and $v = \rmVaR_t(\vecx, (1 - \alpha) \vecp + \alpha \vecq)$. It holds

        \begin{align*}
            &\rmCVaR_t(\vecx, (1 - \alpha) \vecp + \alpha \vecr) < \rmCVaR_t(\vecx, \vecq) \\
            &\Leftrightarrow \frac{1}{t} \bigg(\sum_{x_i > v} ((1-\alpha)p_i + \alpha r_i) x_i \\
            &\quad\quad \quad\quad + (t - \sum_{x_i > v} ((1-\alpha)p_i + \alpha r_i)) v\bigg)\\
            &\quad\quad < \frac{1}{t} (\sum_{x_i > v_q} q_i x_i + (t - \sum_{x_i > v_q} q_i) v_q) \\
        \end{align*}
        \begin{align*}
            &\Leftrightarrow (1-\alpha) \sum_{x_i > v} p_i x_i + \alpha \sum_{x_i > v} r_i x_i +\\
            &\quad\quad\quad\quad tv - (1 - \alpha) \sum_{x_i > v} p_i v - \alpha \sum_{x_i > v} r_i v \\
            &\quad\quad< \sum_{x_i > v_q} q_i x_i + (t - \sum_{x_i > v_q} q_i) v_q \\
        \\
            &\Leftrightarrow \sum_{x_i > v} p_i x_i + ( t- \sum_{x_i > v} p_i) v + \\
            &\quad\quad\quad\quad \alpha \sum_{x_i > v} (r_i x_i - p_i x_i + p_i v - r_i v) \\
            &\quad\quad< \sum_{x_i > v_q} q_i x_i + (t - \sum_{x_i > v_q} q_i) v_q. \\
        \end{align*}
        At this point, we need to think about the relation of $v$ and $v_p$: Namely, we distinguish two cases, having different implications for the relationship of $v$ and $v_p$: Recall that $\sum_{x_i > v_p} p_i \leq t$ by definition of $v_p$. We now consider $\sum_{x_i > v_p} p_i < t$ and $\sum_{x_i > v_p} p_i = t$ separately, showing that the above inequality holds in both cases.

        In the first case, assume $\sum_{x_i > v_p} p_i < t$. Recall $\sum_{x_i \geq v_p} p_i > t$ by definition of $v_p$. In this case, we can choose $\alpha$ small enough such that $v = v_p$, i.e. such that the VaR induced by $\vecp$ does not change when $\vecp$ is combined with $\vecr$. Formally, $v = v_p$ follows from the fact that both $\sum_{x_i > v_p} (1 - \alpha) p_i + \alpha r_i < t$ and $\sum_{x_i \geq v_p} (1 - \alpha) p_i + \alpha r_i > t$ hold if $\alpha \in (0, 1)$ is small enough.

        Thus, since $v = v_p$, it holds 
        \begin{align*}
            &\sum_{x_i > v} p_i x_i + ( t- \sum_{x_i > v} p_i) v \\
            &\quad\quad\quad\quad+ \alpha \sum_{x_i > v} (r_i x_i - p_i x_i + p_i v - r_i v) \\
            &\quad\quad< \sum_{x_i > v_q} q_i x_i + (t - \sum_{x_i > v_q} q_i) v_q \end{align*}
        \begin{align*}
            &\Leftrightarrow \sum_{x_i > v_p} p_i x_i + ( t- \sum_{x_i > v_p} p_i) v_p \\
            &\quad\quad\quad\quad+ \alpha \sum_{x_i > v_p} (r_i x_i - p_i x_i + p_i v_p - r_i v_p) \\
            &\quad\quad< \sum_{x_i > v_q} q_i x_i + (t - \sum_{x_i > v_q} q_i) v_q \\
        \end{align*}
        The left-hand side consists of the term $\sum_{x_i > v_p} x_i p_i + (t - \sum_{x_i > v_p} p_i) v_p$ and a term multiplied by $\alpha$.
        From $\rmCVaR_t(\vecx, \vecp) < \rmCVaR_t(\vecx, \vecq)$, we know $$\sum_{x_i > v_p} x_i p_i + (t - \sum_{x_i > v_p} p_i) v_p < \sum_{x_i > v_q} q_i x_i + (t - \sum_{x_i > v_q} q_i) v_q.$$ The term scaled by $\alpha$ can get arbitrarily small if $\alpha$ is chosen small enough. Together, these two observations imply that $\alpha$ can be chosen small enough such that the above inequality holds.

        In the second case, assume $\sum_{x_i > v_p} p_i = t$. In this case, we now show that we can choose $\alpha$ such that the new VaR $v$ of the combined probability distribution is at least $v_p$, i.e. $v \geq v_p$, and is at most the next value bigger than $v_p$ that is associated with a positive probability in $\vecp$, i.e. $\sum_{x_i > v_p \land x_i < v} p_i = 0$. In other words, there are no values between $v$ and $v_p$ that are associated with a positive probability in $\vecp$.
        
        First, for $v \geq v_p$, recall that $\sum_{x_i \geq v_p} p_i > t$ holds by definition of $v_p$. Thus, we can choose $\alpha$ small enough such that $\sum_{x_i \geq v_p} (1 - \alpha) p_i + \alpha r_i > t$. Such a choice of $\alpha$ implies that for any $x$ with $\sum_{x_i > x} (1 - \alpha) p_i + \alpha r_i \leq t$, it has to hold $x \geq v_p$, i.e. in particular $v \geq v_p$.

        To see that $\sum_{x_i > v_p \land x_i < v} p_i = 0$ holds if $\alpha$ is small enough, let $v_p'$ be the next value bigger than $v_p$ that is associated with positive probability in $\vecp$. Note that such a value exists since $\sum_{x_i > v_p} p_i = t$. Formally, it holds $v_p' > v_p$, $v_p'$ has a positive probability in $\vecp$, and $\sum_{x_i > v_p \land x_i < v_p'} p_i = 0$. From $\sum_{x_i > v_p} p_i = t$, it follows $\sum_{x_i > v_p'} p_i < \sum_{x_i > v_p} p_i = t$. Thus, if we choose $\alpha$ small enough, $\sum_{x_i > v_p'} (1 - \alpha) p_i + \alpha r_i < t$, which implies $v \leq v_p'$ and thus $\sum_{x_i > v_p \land x_i < v} p_i = 0$.

        Put differently, these two observations state that if $\sum_{x_i > v_p} p_i = t$, we can choose $\alpha$ small enough such that either $v = v_p$ or $v = v_p'$.        
        Thus, since $\sum_{x_i > v_p} p_i = t$, it holds
        \begin{align*}
            &\sum_{x_i > v} p_i x_i + ( t- \sum_{x_i > v} p_i) v \\
            &\quad\quad+ \alpha \sum_{x_i > v} (r_i x_i - p_i x_i + p_i v - r_i v) \\ 
            &= \sum_{x_i > v} p_i x_i + (\sum_{x_i > v_p} p_i - \sum_{x_i > v} p_i) v \\
            &\quad\quad+ \alpha \sum_{x_i > v} (r_i x_i - p_i x_i + p_i v - r_i v) \\
            &= \sum_{x_i > v} p_i x_i + \sum_{x_i > v_p \land x_i \leq v} p_i v \\
            &\quad\quad+ \alpha \sum_{x_i > v} (r_i x_i - p_i x_i + p_i v - r_i v).
        \end{align*}
        At this point, it holds either $v = v_p$, in which case $$\sum_{x_i > v} p_i x_i +\sum_{x_i > v_p \land x_i \leq v} p_i v = \sum_{x_i > v} p_i x_i = \sum_{x_i > v_p} p_i x_i,$$ or it holds $v = v_p'$, in which case 
        \begin{align*}
        &\sum_{x_i > v} p_i x_i + \sum_{x_i > v_p \land x_i \leq v} p_i v \\
        &= \sum_{x_i > v} p_i x_i + \sum_{x_i = v} p_i v = \sum_{x_i \geq v} p_i x_i \\
        &\leq \sum_{x_i > v_p} p_i x_i.    
        \end{align*}
        Either way, this yields
        \begin{align*}
            &\sum_{x_i > v} p_i x_i + \sum_{x_i > v_p \land x_i \leq v} p_i v \\
            &\quad\quad+ \alpha \sum_{x_i > v} (r_i x_i - p_i x_i + p_i v - r_i v)\\
            &\leq \sum_{x_i > v_p} p_i x_i + \alpha \sum_{x_i > v} (r_i x_i - p_i x_i + p_i v - r_i v)
        \end{align*}
        Finally, from $\rmCVaR_t(\vecx, \vecp) < \rmCVaR_t(\vecx, \vecq)$ and $\sum_{x_i > v_p} p_i = t$, we know 
        \begin{align*}
        &\sum_{x_i > v_p} x_i p_i + (t - \sum_{x_i > v_p} p_i) v = \sum_{x_i > v_p} x_i p_i \\
        &< \sum_{x_i > v_q} x_i q_i + (t - \sum_{x_i > v_q} q_i) v.    
        \end{align*}
        Thus, since we can choose $\alpha$ arbitrarily small, it holds
        \begin{align*}
        &\sum_{x_i > v_p} p_i x_i + \alpha \sum_{x_i > v} (r_i x_i - p_i x_i + p_i v - r_i v) \\
        &< \sum_{x_i > v_q} x_i q_i + (t - \sum_{x_i > v_q} q_i).    
        \end{align*}
        The proof that there is a $\beta$ such that $\rmCVaR_t(\vecx, \bm{\vecq}) < \rmCVaR_t(\vecx, (1 - \beta) \bm{\vecr} + \beta \bm{\vecp})$ works analogously.        
\end{mypart}
\begin{mypart}{Law invariance}
Law invariance (Axiom~\ref{axiom:lawInv}) follows from weak FSD (see Proposition~\ref{app:prop:all-axiom-relations}) and is also immediately obvious since CVaR only depends on the induced probability distribution.
\end{mypart}
\begin{mypart}{FSD and monotonicity}
\subaxiom{FSD} CVaR satisfies weak FSD (Axiom~\ref{axiom:weakFSD}) for $t \in [0, 1]$, i.e. if $X$ weakly stochastically dominates $Y$, it holds $\rmCVaR_t(X) \geq \rmCVaR_t(Y)$.
    
    For $t = 0$, this statement follows from the fact that VaR fulfills weak FSD for $t = 0$ and that $\rmCVaR_0(X) = \rmVaR_0(X)$ holds for all prospects $X$.

    For $t \in (0, 1]$, let $X$, $Y$ be such that $X$ weakly stochastically dominates $Y$. To show $\rmCVaR_t(X) \geq \rmCVaR_t(Y)$, we employ the idea introduced in Part (0) of this proof: We construct two new prospects $X'$, $Y'$ with $\rmCVaR_t(X) = \rmex(X')$ and $\rmCVaR_t(Y) = \rmex(Y')$. See Part (0) for the construction of $X'$ and $Y'$.
    
    We now show that $X'$ also weakly stochastically dominates $Y'$. Since the expected value satisfies weak FSD, this implies $\rmex(X') \geq \rmex(Y')$. Together with $\rmCVaR_t(X) = \rmex(X')$ and $\rmCVaR_t(Y) = \rmex(Y')$, this implies $\rmCVaR_t(X) \geq \rmCVaR_t(Y)$.

    To see that $X'$ weakly stochastically dominates $Y'$ whenever $X$ weakly stochastically dominates $Y$, assume for contradiction that $X'$ does not weakly stochastically dominate $Y'$. Put differently, we assume for contradiction that there is some $z \in \R$ such that $P(X' \leq z) > P(Y' \leq z)$. Let $v_x = \rmVaR_t(X)$ and let $\mathds{1}_{v_x \leq z}$ be $1$ when the condition $v_x \leq z$ is true and 0 otherwise, and define $v_y$ and $\mathds{1}_{v_y \leq z}$ analogously. Note that since VaR satisfies weak FSD, it holds $v_y \leq v_x$. Thus, from the construction of $X'$ and $Y'$, it follows
    \begin{align*}
        &P(X' \leq z) > P(Y' \leq z) \\
        &\Leftrightarrow \sum_{x_i' \leq z} p_i' > \sum_{y_i' \leq z} q_i' \\
        &\Leftrightarrow \sum_{x_i \leq z \ \land \ x_i > v_x} \frac{p_i}{t} + \mathds{1}_{v_x \leq z} (1 - \sum_{x_i > v_x} \frac{p_i}{t} ) \\
        &\quad\quad> \sum_{y_i \leq z \ \land \ y_i > v_y} \frac{q_i}{t} +\mathds{1}_{v_y \leq z} (1 - \sum_{y_i > v_y} \frac{q_i}{t}).
    \end{align*}
    It follows that the left-hand term is equivalent to $0$ whenever $z < v_x$, leading to a contradiction. Otherwise, it holds $v_y \leq v_x \leq z$, in which case
    \begin{align*}
        &\sum_{x_i \leq z \ \land \ x_i > v_x} \frac{p_i}{t} + \mathds{1}_{v_x \leq z} (1 - \sum_{x_i > v_x} \frac{p_i}{t} ) \\
        &\quad\quad> \sum_{y_i \leq z \ \land \ y_i > v_y} \frac{q_i}{t} +\mathds{1}_{v_y \leq z} (1 - \sum_{y_i > v_y} \frac{q_i}{t} ) \\
        &\Leftrightarrow \sum_{x_i \leq z \ \land \ x_i > v_x} \frac{p_i}{t} + (1 - \sum_{x_i > v_x} \frac{p_i}{t} ) \\
        &\quad\quad> \sum_{y_i \leq z \ \land \ y_i > v_y} \frac{q_i}{t} + (1 - \sum_{y_i > v_y} \frac{q_i}{t} ) \\
         &\Leftrightarrow \sum_{x_i \leq z \ \land \ x_i > v_x} p_i - \sum_{x_i > v_x} p_i  > \sum_{y_i \leq z \ \land \ y_i > v_y} q_i - \sum_{y_i > v_y} q_i \\
        &\Leftrightarrow \sum_{x_i \leq z \ \land \ x_i > v_x} p_i - (1 - \sum_{x_i \leq v_x} p_i) \\
        &\quad\quad> \sum_{y_i \leq z \ \land \ y_i > v_y} q_i - (1 - \sum_{y_i \leq v_y} q_i) \\
        &\Leftrightarrow \sum_{x_i \leq z} p_i > \sum_{y_i \leq z} q_i, \\
    \end{align*}
    which contradicts $X$ weakly stochastically dominating $Y$, i.e. $P(X \leq z) \leq P(Y \leq z)$ for all $z \in \R$.
    
    In conclusion, as sketched before, this proves that CVaR fulfills weak FSD: We construct $X'$, $Y'$ such that $\rmCVaR_t(X) = \rmex(X')$ and $\rmCVaR_t(Y) = \rmex(Y')$ and we showed that $X$ weakly stochastically dominating $Y$ implies $X'$ weakly stochastically dominating $Y'$. Since the expected value fulfills weak FSD, this yields
    $$\rmCVaR_t(X) = \rmex(X') \geq \rmex(Y') = \rmCVaR_t(Y).$$
    
    \item \textredbf{Strong FSD } $\rmCVaR_t(X)$ violates strong FSD (Axiom~\ref{axiom:strFSD}) for $t \in [0, 1)$ since it violates strong monotonicity for $t \in [0, 1)$, and strong FSD implies strong monotonicity (see Proposition~\ref{app:prop:all-axiom-relations}).

\subaxiom{Monotonicity} CVaR fulfills weak monotonicity (Axiom~\ref{axiom:weakMon}) since CVaR fulfills weak FSD. The implication is due to Proposition~\ref{app:prop:all-axiom-relations}.

    \item \textgreenbf{Moderate monotonicity } CVaR fulfills moderate monotonicity (Axiom~\ref{axiom:modMon}): This axiom requires (1) $\rmCVaR_t(X) \geq \rmCVaR_t(Y)$ for all $X = (\vecx, \vecp), Y = (\vecy, \vecp)$ with $x_i \geq y_i$ for all $i \in \{1, ..., n\}$ and (2) $\rmCVaR_t(X) > \rmCVaR_t(Y)$ for all $X = (\vecx, \vecp), Y = (\vecy, \vecp)$ with $x_i > y_i$ for all $i \in \{1, ..., n\}$.  

    CVaR fulfills statement (1) since it fulfills weak monotonicity. 

    We now prove statement (2), i.e. $\rmCVaR_t(X) > \rmCVaR_t(Y)$ for all $X = (\vecx, \vecp), Y = (\vecy, \vecp)$ with $x_i > y_i$ for all $i \in \{1, ..., n\}$. For the first inequality in the following equation, we use $ \sum_{x_i > v_x \land y_i \leq v_y} x_i p_i \geq \sum_{x_i > v_x \land y_i \leq v_y} v_x p_i$, which is easy to see.
    
    For the second inequality, we make three observations: First $\sum_{x_i > v_x \land y_i > v_y} x_i p_i \geq \sum_{x_i > v_x \land y_i > v_y} y_i p_i$, which follows from $x_i > y_i$ for all $i$. Further, $\sum_{x_i \leq v_x \land y_i > v_y} p_i v_x \geq \sum_{x_i \leq v_x \land y_i > v_y} p_i y_i$ holds since for any such $i$ with $x_i \leq v_x \land y_i > v_y$, it holds $v_y < y_i < x_i \leq v_x$, in particular $y_i < v_x$. Finally, $(t - \sum_{y_i > v_y} p_i) v_x \geq (t - \sum_{y_i > v_y} p_i) v_y$ since $t - \sum_{y_i > v_y} p_i \geq 0$ and $v_x > v_y$.
    
    Note that at least one of the three terms has to be associated with positive probability, yielding a strict inequality for that summand and thus a strict inequality overall. More formally, either $\sum_{y_i > v_y} p_i > 0$, in which case at least one of $\sum_{x_i > v_x \land y_i > v_y} p_i$ and $\sum_{x_i \leq v_x \land y_i > v_y} p_i$ is strictly positive. Otherwise, $\sum_{y_i > v_y} p_i = 0$, in which case $t - \sum_{y_i > v_y} p_i = t$ is strictly positive.

    Together, this yields 
    \begin{align*}
        &\rmCVaR_t(X) \\
        &= \frac{1}{t} (\sum_{x_i > v_x} x_i p_i + (t - \sum_{x_i > v_x} p_i) v_x) \\
        &= \frac{1}{t} \bigg(\sum_{x_i > v_x \land y_i > v_y} x_i p_i + \sum_{x_i > v_x \land y_i \leq v_y} x_i p_i \\
        &\quad\quad+ (t - \sum_{x_i > v_x \land y_i > v_y} p_i - \sum_{x_i > v_x \land y_i \leq v_y} p_i) v_x\bigg) \\
        &\geq \frac{1}{t} \bigg(\sum_{x_i > v_x \land y_i > v_y} x_i p_i + \sum_{x_i > v_x \land y_i \leq v_y} v_x p_i \\
        &\quad\quad+ (t - \sum_{x_i > v_x \land y_i > v_y} p_i - \sum_{x_i > v_x \land y_i \leq v_y} p_i) v_x\bigg)
        \\
        &= \frac{1}{t} \bigg(\sum_{x_i > v_x \land y_i > v_y} x_i p_i  + (t - \sum_{x_i > v_x \land y_i > v_y} p_i) v_x\bigg)
        \end{align*}
        \begin{align*}
        &= \frac{1}{t} \bigg(\sum_{x_i > v_x \land y_i > v_y} x_i p_i  + \big( t -\\
        &\quad\quad \sum_{x_i > v_x \land y_i > v_y} p_i + \sum_{x_i \leq v_x \land y_i > v_y} p_i - \sum_{x_i \leq v_x \land y_i > v_y} p_i\big) v_x\bigg)
        \\
        &= \frac{1}{t} \bigg(\sum_{x_i > v_x \land y_i > v_y} x_i p_i  + \sum_{x_i \leq v_x \land y_i > v_y} p_i v_x \\
        &\quad\quad + \big(t - \sum_{x_i > v_x \land y_i > v_y} p_i - \sum_{x_i \leq v_x \land y_i > v_y} p_i\big) v_x\bigg)
        \\
        &> \frac{1}{t} \bigg(\sum_{x_i > v_x \land y_i > v_y} y_i p_i  + \sum_{x_i \leq v_x \land y_i > v_y} p_i y_i \\
        &\quad\quad+ \big(t - \sum_{y_i > v_y} p_i\big) v_y\bigg)
        \\
        &= \frac{1}{t} \bigg(\sum_{y_i > v_y} y_i p_i + (t - \sum_{y_i > v_y} p_i) v_y\bigg) \\
        &= \rmCVaR_t(Y).
    \end{align*}

    Thus, we have shown moderate monotonicity.

    \item \textredbf{Strong monotonicity } To see that CVaR violates strong monotonicity (Axiom~\ref{axiom:strMon}), we give two prospects $X = (\vecx, \vecp)$, $Y = (\vecy, \vecp)$ with $x_i \geq y_i$ for all $i \in \{1, ..., n\}$ and $x_i > y_i$ for some $i \in \{1, ..., n\}$ with $p_i > 0$, but for which it holds $\rmCVaR_t(X) \leq \rmCVaR_t(Y)$.

    Consider $X = ((1, 5), (0.8, 0.2))$, $Y = ((3, 5), (0.8, 0.2))$ and $t = 0.1$. It holds $\rmCVaR_{0.1}(X) = \rmCVaR_{0.1}(Y) = 5$, which violates strong monotonicity. It is easy to see that such a violation can be constructed for any $t \in (0, 1)$.
\end{mypart}
\begin{mypart}{Independence}
To see that CVaR does not satisfy independence (Axiom~\ref{axiom:indep}), 
        consider $X = ((1, 2, 3)$, $(1, 0, 0)$, $Y = ((1, 2, 3), (0, 1, 0))$ with $\rmCVaR_t(X) = 1 < \rmCVaR_t(Y) = 2$, i.e. $X$ is preferred to $Y$. This preference disappears when they are both combined with a worse prospect $Z = ((1, 2, 3), (0, 0, 1))$: For $\alpha < 1-t$, it holds $1-\alpha > t$, and 
        \begin{align*}
            &\phantom{ = } \rmCVaR_t((1, 2, 3), (\alpha, 0, 1-\alpha)) \\
            &= 3 \\
            &= \rmCVaR_t((1, 2, 3), (0, \alpha, 1-\alpha))
        \end{align*}
    Intuitively, this example works because by combining both $X$ and $Y$ with a sufficiently worse $Z$, $\rmCVaR_t$ can no longer distinguish the two resulting prospects, because the risk captured by $\rmCVaR_t$ is dominated by $Z$. This counterexample works for any $t \in [0, 1)$.
        
        We want to highlight in particular our finding that CVaR violates independence: Interestingly, \citet{KM18} discuss a property of CVaR that is stronger than independence: They show that in contrast to for example the expectation (and in contrast to their expectation), CVaR does not behave linearly under convex combinations of strategies, i.e. CVaR does not fulfill $$\rho(\vecx, \lambda \vecp + (1-\lambda) \vecq) = \lambda \rho(\vecx, \vecp) + (1-\lambda) \rho(\vecx, \vecq).$$ Observe that this property implies independence (Axiom~\ref{axiom:indep}): 
\begin{align*}
&\rho(\vecx, \bm{\vecp}) < \rho(\vecx, \bm{\vecq}) \quad\quad \Leftrightarrow \\
&\rho(\vecx,  \alpha \bm{\vecp} + (1-\alpha) \bm{\vecr}) < \rho(\vecx, \alpha \bm{\vecq} + (1-\alpha) \bm{\vecr}).    
\end{align*}

\end{mypart}
\begin{mypart}{Infinite gains}
CVaR is weakly robust to infinite gains (Axiom~\ref{axiom:infGainsWeak}) for $t \in [0, 1)$, but not for $t = 1$. Recall that weak robustness to infinite gains is fulfilled if there is some prospect $X$ with $x_i = - \infty$ and $p_i > 0$ for some $i \in \{1, ..., n\}$, such that $\rmCVaR_t(X) \in \R$.
        
        For $t = 0$, this follows from the fact that VaR is weakly robust to infinite gains. For $t \in (0, 1)$, we can use the fact that VaR is weakly robust to infinite gains for $t \in [0, 1)$: This means that there is some prospect $X$ with $x_i = - \infty$ and $p_i > 0$ for some $i \in \{1, ..., n\}$, such that $\rmVaR(X) \in \R$. Since once we know $v$, the calculation of CVaR only depends on the values $x_i \geq v$, $v \in \R$ implies $\rmCVaR_t(X) \in \R$.

        Finally, such a prospect does not exist for $t = 1$ because $\rmCVaR_1$ is equivalent to the expected value, and the expected value is not weakly robust to infinite gains.
        
        CVaR is not strongly robust to infinite gains (Axiom~\ref{axiom:infGainsStr}) for $t \in (0, 1]$. This means that for $t \in (0, 1]$, there is some prospect $X$ with $x_i \in \R$ and $p_i > 0$ for some $i \in \{1, ..., n\}$, such that $\rmCVaR_t(X) \notin \R$. Namely, consider any prospect with $P(X = - \infty) > 1 - t$. In this case $-\infty$ enters the conditional expectation computed by CVaR with positive probability, resulting in $\rmCVaR_t(X) = -\infty$. Formally, this implies $P(X > -\infty) < t$ and $ v = \rmVaR_t(X) = -\infty$. Together, this implies $(t - \sum_{x_i > v} p_i)v = - \infty$ and therefore ultimately $\rmCVaR_t(X) = -\infty.$

        For $t = 0$, CVaR is strongly robust to infinite gains since VaR is strongly robust to infinite gains for $t = 0$.
\end{mypart}
\begin{mypart}{Interpretability}
\subaxiom{Normalization} CVaR is consistent (Axiom~\ref{axiom:consistency}) for any $t \in [0, 1]$, i.e. $\rmCVaR_t(c) = c$ for any constant prospect $c \in \R$: Since VaR is consistent, it holds $v = \rmVaR_t(c) = c$. Thus, $P(X > c) = 0$, and $\rmCVaR_t(c) = v = c$.
        This implies normalization (Axiom~\ref{axiom:norm}).
\subaxiom{Relevance} CVaR fulfills relevance (Axiom~\ref{axiom:relevance}), i.e. $\rmCVaR_t(X) > 0$ whenever $x_i \geq 0$ for all $i \in \{1, ..., n\}$ and $x_i > 0$ for some $i \in \{1, ..., n\}$ with $p_i > 0$.
        
        For $t = 0$, relevance holds for $\rmCVaR_0$ since it holds for the equivalent $\rmVaR_0$.
        
        For $t \in (0, 1]$, 
        let $X$ be such that it fulfills the precondition of relevance. Note that this implies $v = \rmVaR_t(X) \geq 0$ and $(t - P(X > v))v \geq 0$. Also, it holds $t > 0$ and $\frac{1}{t} > 0$. We distinguish two cases:
        
    Either, it holds $P(X > v) > 0$, which implies $P(X > v)E(X \mid X > v) > 0$ since $v \geq 0$. This implies $\rmCVaR_t(X) = \frac{1}{t} (P(X > v)E(X \mid X > v) + (t - P(X > v))v) > 0$.
    
    Otherwise, it holds $P(X > v) = 0$, in which case $\rmCVaR_t(X) = v$. Since $P(X > 0) > 0$ by definition of $X$, it has to hold $v > 0$. 

    Together, it holds $\rmCVaR_t(X) > 0$ for all $t \in [0, 1]$.
\subaxiom{Consistency} CVaR is consistent (Axiom~\ref{axiom:consistency}) for any $t \in [0, 1]$, i.e. $\rmCVaR_t(c) = c$ for any constant prospect $c \in \R$: Since VaR is consistent, it holds $v = \rmVaR_t(c) = c$. Thus, $P(X > c) = 0$, and $\rmCVaR_t(c) = v = c$.
        This implies normalization (Axiom~\ref{axiom:norm}).
\end{mypart}
\begin{mypart}{Gain-loss consistency}
CVaR is gain-loss consistent, i.e. it holds $\rmCVaR_t(X) = \rmCVaR_t(X)$ whenever $\rmCVaR_t(X^+) = \rmCVaR_t(Y^+)$ and $\rmCVaR_t(X^-) = \rmCVaR_t(Y^-)$ (Axiom~\ref{axiom:gainLoss}). 
        We prove this by showing $\rmCVaR_t(X) = \rmCVaR_t(X^-) + \rmCVaR_t(X^+)$. 

        Recall that $v = \rmVaR_t(X)$ and let $v^- := \rmVaR_t(X^-)$ and $v^+ := \rmVaR_t(X^+)$.

        First, let $v < 0$. This implies $v = v^-$, since the values $x_i > 0$ do not impact the VaR and it makes no difference to set them to $0$. Also, since $P(X > v) \leq t$ and $v < 0$ together imply $P(X \geq 0) \leq t$, this implies $v^+ = 0$.
        Thus, together, in this case $v = v^- < 0$ and $v^+ = 0$. Therefore,
        \begin{align*}
            &\rmCVaR_t(X) \\
            &= \frac{1}{t} (\sum_{x_i > v} p_i x_i + (t - \sum_{x_i > v} p_i) v) \\
            &= \frac{1}{t} (\sum_{x_i > v^-} p_i x_i + (t - \sum_{x_i > v^-} p_i) v^-)\\
            &= \frac{1}{t} (\sum_{x_i > v^- \land x_i < 0} p_i x_i + \sum_{x_i > 0} p_i x_i + (t - \sum_{x_i > v^-} p_i) v^-) \\
            &= \frac{1}{t} (\sum_{x_i > v^- \land x_i < 0} p_i x_i + (t - \sum_{x_i > v^-} p_i) v^-) + \frac{1}{t} \sum_{x_i > 0} p_i x_i \\
            &= \rmCVaR_t(X^-) + \rmCVaR_t(X^+).
        \end{align*}

        Second, let $v \geq 0$. In this case, it follows from the definition of VaR that $v = v^+$ and $v^- = 0$. This implies $x_i^- = 0$ for all $x_i^- \geq v^-$ and thus $\rmCVaR_t(X^-) = 0$.
        Therefore,
        \begin{align*}
            \rmCVaR_t(X) &= \frac{1}{t} (\sum_{x_i > v} p_i x_i + (t - \sum_{x_i > v} p_i) v) \\
            &= \frac{1}{t} (\sum_{x_i > v^+} p_i x_i + (t - \sum_{x_i > v^+} p_i) v^+) \\
            &= \rmCVaR_t(X^+) \\
            &= \rmCVaR_t(X^+) + \rmCVaR_t(X^-).
        \end{align*}

        We have thus demonstrated $\rmCVaR_t(X) = \rmCVaR_t(X^-) + \rmCVaR_t(X^+)$ for $t \in [0, 1]$. This implies gain-loss consistency.
\end{mypart}
\begin{mypart}{Coherence and convexity}
\subaxiom{Translation invariance} It is easy to see that CVaR is translation-invariant (Axiom~\ref{axiom:transInv}), i.e. that $\rmCVaR_t(X + \alpha) = \rmCVaR_t(X) + \alpha$ holds for all $\alpha \in \R$. Recall that VaR is translation-invariant: Thus, $\rmVaR_t(X + \alpha) = \rmVaR_t(X) + \alpha = v + \alpha$. For $t \in (0, 1]$ and $P(X > v) > 0$, it holds
        \begin{align*}
        &\rmCVaR_t(X + \alpha) \\
        &= \frac{1}{t} \bigg(P(X + \alpha > v + \alpha) E(X + \alpha \mid X + \alpha > v + \alpha) \\
        &\quad\quad+(t - P(X + \alpha > v + \alpha)) (v + \alpha) \bigg) 
        \\
        &= \frac{1}{t} \bigg(P(X > v) (E(X \mid X > v ) + \alpha) \\
        &\quad\quad+ (t - P(X > v))(v + \alpha) \bigg) \\
        &= \frac{1}{t} \bigg(P(X > v) \alpha + P(X > v)E(X \mid X > v ) \\
        &\quad\quad+ (t - P(X > v))v + (t - P(X > v))\alpha \bigg) 
        \\
         &= \frac{1}{t} \bigg(P(X > v) E(X \mid X + > v) \\
         &\quad\quad+ (t - P(X > v))v\bigg) + \alpha \\
         &= \rmCVaR_t(X) + \alpha.
        \end{align*}
        For $t \in (0, 1]$ and $P(X > v) = 0$, it holds $\rmCVaR_t(X) = \rmVaR_t(X)$, such that CVaR being translation-invariant follows from VaR being translation-invariant.
        
\subaxiom{Positive homogeneity} CVaR satisfies positive homogeneity (Axiom~\ref{axiom:posHom}), i.e.$\rmCVaR_t(\beta X) = \beta \rmCVaR_t(X)$ holds for all $\beta \geq 0$.
        
        For $\beta = 0$, the result follows from CVaR being consistent, i.e. $\rmCVaR_t(0) = 0 = 0 \rmCVaR_t(X)$. For $\beta > 0$, $t \in (0, 1]$ and $P(X > v) > 0$, analogously to the proof for translation invariance, the result follows directly from the definition:
        \begin{align*}
        &\rmCVaR_t(\beta X) \\
        &= \frac{1}{t} \bigg(P(\beta X > \beta v) E(\beta X \mid \beta X > \beta v) \\
        &\quad\quad+(t - P(\beta X > \beta v)) \beta v \bigg) \\
        &= \frac{1}{t} \bigg(P(X > v) \beta E(X \mid X > v ) + (t - P(X > v))\beta v \bigg) \\
         &= \beta \frac{1}{t} \bigg(P(X > v) E(X \mid X + > v) + (t - P(X > v))v\bigg) \\
         &= \beta \rmCVaR_t(X).
        \end{align*}

        For $t \in (0, 1]$ and $P(X > v) = 0$, it holds $\rmCVaR_t(X) = \rmVaR_t(X)$, so the positive homogeneity of CVaR follows from the positive homogeneity of VaR.

\subaxiom{Subadditivity} Since CVaR is well-known for being a coherent alternative to VaR, subadditivity (Axiom~\ref{axiom:subadd}) is one of its key properties, distinguishing it from VaR \citep[Appendix~A]{AT02b}. 
        
        For $t \in (0, 1)$, we refer to \citet{EW15}, who claim that subadditivity of CVaR is not a trivial property and compile seven different ways to prove it. Although these proofs are not formulated specifically for a discrete probability space, they also hold on discrete probability spaces according to the authors.
\subaxiom{Convexity} CVaR is convex (Axiom~\ref{axiom:convex}) since it is positively homogeneous and subadditive (see Proposition~\ref{app:prop:all-axiom-relations}). 
\end{mypart}
\begin{mypart}{Comonotone additivity}
CVaR satisfies comonotone additivity (Axiom~\ref{axiom:comonAdd}). 
        For $t \in (0, 1)$, we refer to \citet[Lemma~4.90 and Remark~4.91]{FS16}. The proof refers to random variables on a general measurable space $(\Omega, \mathcal{F})$ and should thus also hold for our discrete setting. Again, similarly to the proof of comonotone additivity of VaR, we do not include the proof here since it is quite extensive and comonotonicity is not a key property that we are interested in for the application in model checking.
\end{mypart}
\end{partproof}

\subsection{Variance}

\noindent \textbf{Previously Known Results.} Since the variance adheres to a different notion of risk than downside risk and since a lot of these axioms, such as the coherence and interpretability axioms, were inspired by ideas around downside risk in financial risk management, it is unsurprising that variance violates many of these axioms. Most of these results are therefore easy to see and directly derived from well-known properties of the variance. 
As always, the axioms not commonly associated with the variance are the ones from decision theory, in particular independence and gain-loss consistency, as well as our definitions regarding the treatment of infinity.
The most surprising and technically involved result is that variance is convex; we did not find any mention of this in related work, and provided the intricate formal proof.

\begin{prop}[Properties of the variance]\leavevmode
\begin{enumerate}[label={(\arabic*)}]
    \item \textbf{Risk aversion:} The variance satisfies \textgreen{strong risk aversion}.
    \item \textbf{Continuity:} The variance satisfies \textgreen{continuity}.
    \item \textbf{Law invariance:} The variance satisfies \textgreen{law invariance}.
    \item \textbf{FSD and monotonicity:} The variance violates \textred{weak monotonicity} and \textred{weak FSD}.
    \item \textbf{Independence:} The variance violates \textred{independence}.
    \item \textbf{Infinite gains:} The variance violates \textred{weak robustness to infinite gains}.
    \item \textbf{Interpretability:} The variance satisfies \textgreen{normalization}, but violates \textred{consistency} and \textred{relevance}.
    \item \textbf{Gain-loss consistency:} The variance violates \textred{gain-loss consistency}.
    \item \textbf{Coherence and convexity:} The variance violates \textred{translation invariance}, \textred{positive homogeneity}, and \textred{subadditivity}; it is not coherent. It satisfies \textgreen{convexity}.
    \item \textbf{Comonotone additivity:} The variance violates \textred{comonotone additivity}.
\end{enumerate}
\end{prop}

\begin{partproof}
\begin{mypart}{Risk aversion}
We prove that variance fulfills strong risk aversion (Axiom~\ref{axiom:strRiskAversion}), which implies that it also fulfills weak risk aversion (Axiom~\ref{axiom:weakRiskAversion}). Strong risk aversion requires (1) $\rmvariance(E(X)) < \rmvariance(X)$ for all prospects $X$ with $P(X = E(X)) < 1$, and (2) $\rmvariance(E(X)) = \rmvariance(X)$ otherwise, i.e. if $P(X = E(X)) = 1$.

    Regarding (1), since the variance of a constant is always $0$, it holds $\rmvariance(E(X)) = 0$. Further, since ${P(X = E(X)) < 1}$, it follows $\rmvariance(X) > 0$, i.e. if $X$ does not yield $E(X)$ for sure, the variance of $X$ has to be positive. Together, $\rmvariance(E(X)) = 0 < \rmvariance(X).$

    Regarding (2), if $P(X = E(X)) = 1$, it is easy to see that $\rmvariance(E(X)) = 0 = \rmvariance(X)$.
\end{mypart}
\begin{mypart}{Continuity}
Variance fulfills continuity (Axiom~\ref{axiom:cont}), i.e. for all $(\vecx, \bm{\vecp}), (\vecx, \bm{\vecq}), (\vecx, \bm{\vecr}) \in \mathcal{P}$ with $\rmvariance(\vecx, \bm{\vecp}) < \rmvariance(\vecx, \bm{\vecq}) < \rmvariance(\vecx, \bm{\vecr})$, there are $\alpha, \beta \in (0, 1)$ such that $$ \rmvariance(\vecx, (1 - \alpha) \bm{\vecp} + \alpha \bm{\vecr}) < \rmvariance(\vecx, \bm{\vecq}) < \rmvariance(\vecx, (1 - \beta) \bm{\vecr} + \beta \bm{\vecp}).$$

    To see this, let $(\vecx, \bm{\vecp}), (\vecx, \bm{\vecq}), (\vecx, \bm{\vecr}) \in \mathcal{P}$ be three prospects with $\rmvariance(\vecx, \bm{\vecp}) < \rmvariance(\vecx, \bm{\vecq}) < \rmvariance(\vecx, \bm{\vecr})$. We first show that we can choose $\alpha \in (0, 1)$ such that $\rmvariance(\vecx, (1 - \alpha) \vecp + \alpha \vecr) < \rmvariance(\vecx, \vecq)$.
    
    Let $\Delta := \rmvariance(\vecx, \vecq) - \rmvariance(\vecx, \vecp)$, $\Delta > 0$. We now prove that $\rmvariance(\vecx, (1 - \alpha) \vecp + \alpha \vecr) - \rmvariance(\vecx, \vecp) < \Delta$, which implies $\rmvariance(\vecx, (1 - \alpha) \vecp + \alpha \vecr) < \rmvariance(\vecx, \vecq)$. Intuitively, we show that the change in variance incurred by adding $\vecr$ to $\vecp$ may be arbitrarily small if we choose $\alpha$ small enough. We use $\rmvariance(X) = E(X^2) - E(X)^2$:
    \begin{align*}
        &\rmvariance(\vecx, (1 - \alpha) \vecp + \alpha \vecr) - \rmvariance(\vecx, \vecp) \\
        &=\sum_i ((1 - \alpha) p_i + \alpha r_i) x_i^2 \\
        &- (\sum_i ((1 - \alpha) p_i + \alpha r_i) x_i)^2  - \sum_{i} p_i x_i^2 + (\sum_i p_i x_i)^2 \\
        &= \alpha \bigg(\sum_i (r_i - p_i) x_i^2 + (2 - \alpha) (\sum_i p_i x_i)^2 \\ &- \alpha (\sum_i r_i x_i)^2 + 2(1-\alpha)\sum_i p_i x_i \sum r_i x_i\bigg) < \Delta
    \end{align*}
    Factoring and regrouping these terms is straight-forward but tedious, so we omit the steps between the second and third line. Ultimately, it can be seen that the whole term is scaled by $\alpha \in (0, 1)$, so by choosing $\alpha$ sufficiently small, we can ensure that the term is strictly smaller than $\Delta$, with $\Delta > 0$.

    Similarly, it can be shown that there is a $\beta$ such that $\rmvariance(\vecx, \bm{\vecq}) < \rmvariance(\vecx, (1 - \beta) \bm{\vecr} + \beta \bm{\vecp})$.

    Together, this proves that variance satisfies continuity.
\end{mypart}
\begin{mypart}{Law invariance}
Variance fulfills law invariance (Axiom~\ref{axiom:lawInv}) since for any two prospects $X$, $Y$ that are identically distributed, it holds $\rmvariance(X) = \rmvariance(Y)$.
\end{mypart}
\begin{mypart}{FSD and monotonicity}
\subaxiom{FSD} Variance violates weak FSD (Axiom~\ref{axiom:weakFSD}) and strong FSD (Axiom~\ref{axiom:strFSD}), since both of them imply weak monotonicity (see Proposition~\ref{app:prop:all-axiom-relations}) and variance violates weak monotonicity. 

\subaxiom{Monotonicity} Variance does not satisfy weak monotonicity (Axiom~\ref{axiom:weakMon}): For two prospects $X = (\vecx, \vecp)$, $Y = (\vecy, \vecp)$ with $x_i \geq y_i$ for all $i \in \{1, ..., n\}$, it does not follow $\rmvariance(X) \geq \rmvariance(Y)$. 
    
    It is easy to see that the variance of $X$ can be smaller than the one of $Y$, no matter whether $X$ takes values bigger or smaller than $Y$.
    As an example, consider $X = ((10, 10), (0.5, 0.5))$, $Y = ((1, 5), (0.5, 0.5))$ with $\rmvariance(X) = 0 < \rmvariance(Y) = 4$ .
    Variance does not fulfill moderate monotonicity (Axiom~\ref{axiom:modMon}) and strong monotonicity (Axiom~\ref{axiom:strMon}) since it does not even fulfill weak monotonicity (see Proposition~\ref{app:prop:all-axiom-relations}).
\end{mypart}
\begin{mypart}{Independence}
Variance does not fulfill independence (Axiom~\ref{axiom:indep}). Recall that independence states that for all $(\vecx, \bm{\vecp}), (\vecx, \bm{\vecq}), (\vecx, \bm{\vecr}) \in \mathcal{P}$ and all $\alpha \in (0, 1)$, it holds 
\begin{align*}
    &\rmvariance(\vecx, \bm{\vecp}) < \rmvariance(\vecx, \bm{\vecq}) \quad\quad \\
    &\Leftrightarrow \rmvariance(\vecx,  \alpha \bm{\vecp} + (1-\alpha) \bm{\vecr}) < \rmvariance(\vecx, \alpha \bm{\vecq} + (1-\alpha) \bm{\vecr}).
\end{align*} 

We give a counterexample of three prospects $(\vecx, \vecp), (\vecx, \vecq), (\vecx, \vecr)$, such that $\rmvariance(\vecx, \vecp) < \rmvariance(\vecx, \vecq)$, but $\rmvariance(\vecx,  0.5 \vecp + 0.5 \vecr) > \rmvariance(\vecx, 0.5 \vecq + 0.5 \vecr)$.

    Namely, consider $\vecx = (1, 2, 3, 4, 5)$, $\vecp = (1, 0, 0, 0, 0)$, $\vecq = (0, 0.5, 0.5, 0, 0)$ and $\vecr = (0, 0, 0, 0, 1)$. It holds $$\rmvariance(\vecx, \vecp) = 0 < \rmvariance(\vecx, \vecq) = 0.25,$$ but 
    \begin{align*}
    &\rmvariance(\vecx, 0.5\vecp + 0.5\vecr) = \rmvariance(\vecx, (0.5, 0, 0, 0, 0.5) = 4 \\
    &> \rmvariance(\vecx, 0.5 \vecq, 0.5\vecr) = \rmvariance(\vecx, (0, 0.25, 0.25, 0, 0.5) = 1.6875.
    \end{align*}

    Intuitively, this counterexample works because mixing in the probability distribution $\vecr$ affects the variance of the prospect associated with $\vecp$ more strongly than the variance of the prospect associated with $\vecq$.
\end{mypart}
\begin{mypart}{Infinite gains}
Variance is not weakly robust to infinite gains (Axiom~\ref{axiom:infGainsWeak}) and thus also not strongly robust to infinite gains (Axiom~\ref{axiom:infGainsStr}).

Recall that weak robustness to infinite gains demands that there is some prospect $X$ with $x_i = - \infty$ and $p_i > 0$ for some $i \in \{1, ..., n\}$, such that $\rmvariance(X) \in \R$. 
If the probability to obtain $-\infty$ is less than 1, naturally the variance is infinite.
If $p_i=1$ for the infinite outcome $x_i$, the variance is undefined, since it calculates $-\infty +\infty$, which in particular means that it is not finite. 
Thus, variance violates weak robustness to infinite gains.

This implies that variance also violates strong robustness to infinite gains.
\end{mypart}
\begin{mypart}{Interpretability}
\subaxiom{Normalization} Variance fulfills normalization (Axiom~\ref{axiom:norm}), since for the constant prospect yielding $0$ for any outcome, it holds $\rmvariance(0) = 0$. Namely, any prospect with $P(X = c) = 1$ for some $c \in \R$ has variance $0$.
\subaxiom{Relevance} Variance does not satisfy relevance (Axiom~\ref{axiom:relevance}), i.e. $\rmvariance(X) > 0$ does not hold for all prospects $X$ with $x_i \geq 0$ for all $i \in \{1, ..., n\}$ and $x_i > 0$ for some $i$ with $p_i > 0$. As a counterexample, consider any constant prospect $c$ with $c \neq 0$: It holds $\rmvariance(c) = 0$.
\subaxiom{Consistency} Variance does not fulfill consistency (Axiom~\ref{axiom:consistency}), since any constant prospect yields $\rmvariance(c) = 0$ for any $c \in \R$, i.e. $\rmvariance(c) = c$ is violated for any $c \neq 0$.
\end{mypart}
\begin{mypart}{Gain-loss consistency}
We now show that variance violates gain-loss consistency (Axiom~\ref{axiom:gainLoss}), i.e. we give two prospects $X$, $Y$ with $\rmvariance(X^+) = \rmvariance(Y^+)$ and $\rmvariance(X^-) = \rmvariance(Y^-)$ that do not fulfill $\rmvariance(X) = \rmvariance(Y)$.
    
    Namely, consider $X = ((-10, 4), (0.6, 0.4))$ and $Y = ((-10, 2, 5), (0.6, 0.2, 0.2))$. It holds $X^- = ((-10, 0)$, $(0.6, 0.4))$ and $Y^- = ((-10, 0, 0), (0.6, 0.2, 0.2))$, such that law invariance implies $\rmvariance(X^-) = \rmvariance(Y^-)$. Furthermore, 
    \begin{align*}
    &\rmvariance(X^+) = \rmvariance((0, 4), (0.6, 0.4)) = 3.84 = \\
    &\rmvariance(Y^+) = \rmvariance((0, 2, 5), (0.6, 0.2, 0.2)),
    \end{align*}
    but $\rmvariance(X) = 47.04 \neq \rmvariance(Y) = 44.64.$
\end{mypart}
\begin{mypart}{Coherence and convexity}
\subaxiom{Translation invariance} Variance 
is not translation-invariant (Axiom~\ref{axiom:transInv}), i.e. there are prospects $X$ such that $\rmvariance(X + \alpha) \neq \rmvariance(X) + \alpha$ with $\alpha \in \R$. In fact, it follows from the definition that $\rmvariance(X + \alpha) = \rmvariance(X)$ for any $\alpha \in \R$, such that translation invariance is violated for any $\alpha \neq 0$.
\subaxiom{Positive homogeneity} Variance is not positively homogeneous (Axiom~\ref{axiom:posHom}) since $\rmvariance(\beta X) = \beta^2 \rmvariance(X)$ holds for any $\beta \in \R$. Thus, positive homogeneity, i.e. $\rmvariance(\beta X) = \beta \rmvariance(X)$ for any $\beta \geq 0$, is violated for any $\beta$ with $\beta > 0$ and $\beta \neq 1$.
\subaxiom{Subadditivity}  As a counterexample to subadditivity (Axiom~\ref{axiom:subadd}), we give two prospects $X, Y$ with $\rmvariance(X + Y) > \rmvariance(X) + \rmvariance(Y)$: Consider any prospect $X$ with $\rmvariance(X) > 0$ and choose $Y = X$. Then, $$\rmvariance(X + Y) = \rmvariance(2X) = 4\rmvariance(X) > 2 \rmvariance(X) = \rmvariance(X) + \rmvariance(Y).$$ 
\subaxiom{Convexity} We show that variance is convex (Axiom~\ref{axiom:convex}), i.e. that $\rmvariance(\lambda X + (1-\lambda) Y) \leq \lambda \rmvariance(X) + (1-\lambda) \rmvariance(Y)$ holds for all $X$, $Y$ and $\lambda \in [0, 1]$. Let $\sigma_X$ denote the standard deviation of $X$, with $\sigma_X = \sqrt{\rmvariance(X)}$, let $\Cov(X, Y)$ denote the covariance of $X$, $Y$ and let $\Corr(X, Y)$ denote the correlation of $X$, $Y$, with $\Corr(X, Y) = \Cov(X, Y) (\sigma_X \sigma_Y)^{-1} = \Cov(X, Y) \sqrt{\rmvariance(X) \rmvariance(Y)}^{-1}$ if $\sigma_X \sigma_Y > 0$. We now distinguish two cases:
    
    First, assume $\sigma_X \sigma_Y > 0$. Note $\Corr(X, Y) \in [-1, 1]$ and $\Cov(X, Y) = \Corr(X, Y) \sqrt{\rmvariance(X) \rmvariance(Y)}$. Then,
    \begin{align*}
        &\rmvariance(\lambda X + (1-\lambda) Y) \\
        &= \lambda^2 \rmvariance(X) + (1-\lambda)^2 \rmvariance(Y) + 2 \lambda (1- \lambda) \Cov(X, Y) \\
        &=  \lambda^2 \rmvariance(X) + (1-\lambda)^2 \rmvariance(Y) \\
        &\quad\quad+ 2 \lambda (1- \lambda) \Corr(X, Y) \sqrt{\rmvariance(X) \rmvariance(Y)} \\
        &\leq \lambda^2 \rmvariance(X) + (1-\lambda)^2 \rmvariance(Y) \\
        &\quad\quad+ 2 \lambda (1- \lambda) \sqrt{\rmvariance(X) \rmvariance(Y)} \\
        &= \lambda^2 \rmvariance(X) + (1-2\lambda+\lambda^2) \rmvariance(Y) \\
        &\quad\quad+ 2 \lambda (1- \lambda) \sqrt{\rmvariance(X) \rmvariance(Y)} \\
        &\quad\quad+ \rmvariance(Y) - \rmvariance(Y) + \lambda \rmvariance(Y) - \lambda \rmvariance(Y) \\ 
        &= \lambda^2 \rmvariance(X) - \lambda \rmvariance(Y) +\lambda^2 \rmvariance(Y)\\
        &\quad\quad+ 2 \lambda (1- \lambda) \sqrt{\rmvariance(X) \rmvariance(Y)}\\
        &\quad\quad + \rmvariance(Y) - \lambda \rmvariance(Y) + \lambda \rmvariance(X) - \lambda \rmvariance(X) \\
        &= \lambda (\lambda - 1) \rmvariance(X) + \lambda (\lambda - 1) \rmvariance(Y) \\
        &\quad\quad- 2 \lambda (\lambda - 1) \sqrt{\rmvariance(X) \rmvariance(Y)} + (1 - \lambda) \rmvariance(Y) + \lambda \rmvariance(X) \\
        &= \lambda (\lambda - 1) (\rmvariance(X) +  \rmvariance(Y) \\
        &\quad\quad- 2 \sqrt{\rmvariance(X) \rmvariance(Y)}) + (1 - \lambda) \rmvariance(Y) + \lambda \rmvariance(X) \\
        &= \lambda (\lambda - 1) (\sqrt{\rmvariance(X)} -  \sqrt{\rmvariance(Y)})^2 \\
        &\quad\quad+ (1 - \lambda) \rmvariance(Y) + \lambda \rmvariance(X) \\  
        &\leq \lambda \rmvariance(X) + (1- \lambda) \rmvariance(Y),
    \end{align*}
    where the last inequality follows from $(\lambda - 1) \leq 0$ \citep{Ano20}.

    Second, assume $\sigma_X \sigma_Y = 0$. Thus, at least one of $\sigma_X = 0$ or $\sigma_Y = 0$ has to hold. Without loss of generality, let $\sigma_X = 0$. This implies $\sigma_X^2 = \rmvariance(X) = 0$, which implies that there is some $c \in \R$ such that $P(X = c) = 1$. Thus, $x_i = c$ for all $i \in \{1, ..., n\}$ with $p_i$. Then
    \begin{align*}
            \rmvariance(\lambda X + (1 - \lambda) Y) &= \rmvariance(\lambda c + (1 - \lambda) Y) \\
            &= \rmvariance((1-\lambda) Y)  \\ &= (1-\lambda)^2 \rmvariance(Y) \\
            &\leq (1-\lambda) \rmvariance(Y).
    \end{align*}

    In conclusion, we have shown $\rmvariance(\lambda X + (1 - \lambda) Y) \leq \lambda \rmvariance(X) + (1- \lambda) \rmvariance(Y)$ for both cases.
\end{mypart}
\begin{mypart}{Comonotone additivity}
Variance does not fulfill comonotone additivity (Axiom~\ref{axiom:comonAdd}), i.e. $\rmvariance(X + Y) = \rmvariance(X) + \rmvariance(Y)$ does not hold for all comonotone prospects $X$, $Y$.
    
    To see this, consider any $X$ with $\rmvariance(X) > 0$. Since any prospect is comonotone with itself, let $Y = X$. Now, as above, $$\rmvariance(X + Y) = \rmvariance(2X) = 4 \rmvariance(X) \neq 2 \rmvariance(X) = \rmvariance(X) + \rmvariance(Y).$$
\end{mypart}
\end{partproof} 

\subsection{Mean-Variance}

\paragraph{Previously Known Results.} Similarly to variance, mean-variance captures uncertainty instead of downside risk. Since several of these axioms, such as the coherence and interpretability axioms, were inspired by ideas around downside risk in financial risk management, it is unsurprising and often-times easy to see that mean-variance frequently violates these axioms. Again, the axioms not commonly associated with mean-variance are the ones from decision theory, in particular independence and gain-loss consistency, as well as our definitions regarding the treatment of infinity. 
We highlight that \citet{MP20} claim that mean-variance does not satisfy translation invariance, while \citet[Example~6.21]{SDR21} state that this axiom is fulfilled by mean-variance,  where we agree with the latter claim.

\begin{prop}[Properties of mean-variance]\leavevmode
\begin{enumerate}[label={(\arabic*)}]
    \item \textbf{Risk aversion:} Mean-variance satisfies \textgreen{strong risk aversion}.
    \item \textbf{Continuity:} Mean-variance satisfies \textgreen{continuity}.
    \item \textbf{Law invariance:} Mean-variance satisfies \textgreen{law invariance}.
    \item \textbf{FSD and monotonicity:} Mean-variance violates \textred{weak monotonicity} and hence also all stronger monotonicity axioms as well as \textred{weak} and \textred{strong FSD}.
    \item \textbf{Independence:} Mean-variance violates \textred{independence}.
    \item \textbf{Infinite gains:} Mean-variance violates \textred{weak robustness to infinite gains}.
    \item \textbf{Interpretability:} Mean-variance satisfies \textgreen{normalization}, \textred{consistency}, and \textred{relevance}.
    \item \textbf{Gain-loss consistency:} Mean-variance violates \textred{gain-loss consistency}.
    \item \textbf{Coherence and convexity:} Mean-variance satisfies \textgreen{translation invariance} but violates \textred{positive homogeneity} and \textred{subadditivity}; together with the failure of weak monotonicity, it is not coherent. It does, however, satisfy \textgreen{convexity}.
    \item \textbf{Comonotone additivity:} Mean-variance violates \textred{comonotone additivity}.
\end{enumerate}
\end{prop}

\begin{partproof}
\begin{mypart}{Risk aversion}
We prove that mean-variance fulfills strong risk aversion (Axiom~\ref{axiom:strRiskAversion}), which implies that it also fulfills weak risk aversion (Axiom~\ref{axiom:weakRiskAversion}). Strong risk aversion requires (1) $\rmmv(\E(X)) < \rmmv(X)$ for all prospects $X$ with $P(X = \E(X)) < 1$, and (2) $\rmmv(\E(X)) = \rmmv(X)$ otherwise, i.e., if $P(X = \E(X)) = 1$.

    Regarding (1), as already discussed in the proof of the strong risk aversion of the variance, $P(X = \E(X)) < 1$ implies $\V(X) > 0$. Thus, in this case, $$\rmmv(\E(X)) = \rmex(X) < \rmmv(X) = \E(X) + \beta \V(X).$$

    Regarding (2), if $P(X = \E(X)) = 1$, law invariance implies $\rmmv(\rmex(X)) = \rmmv(X)$.
\end{mypart}
\begin{mypart}{Continuity}
Mean-variance satisfies continuity (Axiom~\ref{axiom:cont}), i.e. for all $(\vecx, \bm{\vecp}), (\vecx, \bm{\vecq}), (\vecx, \bm{\vecr}) \in \mathcal{P}$ with $\rmmv(\vecx, \bm{\vecp}) < \rmmv(\vecx, \bm{\vecq}) < \rmmv(\vecx, \bm{\vecr})$, there are $\alpha, \beta \in (0, 1)$ such that $$ \rmmv(\vecx, (1 - \alpha) \bm{\vecp} + \alpha \bm{\vecr}) < \rmmv(\vecx, \bm{\vecq}) < \rmmv(\vecx, (1 - \beta) \bm{\vecr} + \beta \bm{\vecp}).$$

    To see this, let $(\vecx, \bm{\vecp}), (\vecx, \bm{\vecq}), (\vecx, \bm{\vecr}) \in \mathcal{P}$ be three prospects with $\rmmv(\vecx, \bm{\vecp}) < \rmmv(\vecx, \bm{\vecq}) < \rmmv(\vecx, \bm{\vecr})$. We first show that we can choose $\alpha \in (0, 1)$ such that $\rmmv(\vecx, (1 - \alpha) \vecp + \alpha \vecr) < \rmmv(\vecx, \vecq)$.
    
    Again, we show that the change in the risk score incurred by adding $\vecr$ to $\vecp$ to obtain $(\vecx, (1 - \alpha) \vecp + \alpha \vecr)$ may be arbitrarily small if we choose $\alpha$ small enough: Let $\Delta := \rmmv(\vecx, \vecq) - \rmmv(\vecx, \vecp)$, $\Delta > 0$. We now prove that $\rmmv(\vecx, (1 - \alpha) \vecp + \alpha \vecr) - \rmmv(\vecx, \vecp) < \Delta$, which implies $\rmmv(\vecx, (1 - \alpha) \vecp + \alpha \vecr) < \rmmv(\vecx, \vecq)$.
    \begin{align*}
        &\rmmv(\vecx, (1 - \alpha) \vecp + \alpha \vecr) - \rmmv(\vecx, \vecp) \\
        &= \rmex(\vecx, (1 - \alpha) \vecp + \alpha \vecr) + \lambda \rmvariance(\vecx, (1 - \alpha) \vecp + \alpha \vecr) \\
        &\quad\quad- \bigg(\rmex(\vecx, \vecp) + \lambda \rmvariance(\vecx, \vecp) \bigg) \\
        &= \rmex(\vecx, (1 - \alpha) \vecp + \alpha \vecr) - \rmex(\vecx, \vecp) \\ 
        &\quad\quad+ \lambda (\rmvariance(\vecx, (1 - \alpha) \vecp + \alpha \vecr)  - \rmvariance(\vecx, \vecp))
    \end{align*}
    In the proof of the continuity of variance, we already showed that
    \begin{align*}
        &\rmvariance(\vecx, (1 - \alpha) \vecp + \alpha \vecr) - \rmvariance(\vecx, \vecp)\\ &= \alpha \bigg(\sum_i (r_i - p_i) x_i^2 + (2 - \alpha) (\sum_i p_i x_i)^2 \\ &- \alpha (\sum_i r_i x_i)^2 + 2(1-\alpha)\sum_i p_i x_i \sum r_i x_i\bigg),
    \end{align*}
    i.e.\ that the whole term is scaled by $\alpha \in (0, 1)$: Thus, by choosing $\alpha$ sufficiently small, we can ensure that the term is arbitrarily small.
    Similarly, it holds
    \begin{align*}
        &\rmex(\vecx, (1 - \alpha) \vecp + \alpha \vecr) - \rmex(\vecx, \vecp) \\
        &= \sum x_i ((1 - \alpha) p_i + \alpha r_i) - \sum x_i p_i \\
        &= \alpha \sum x_i (r_i - p_i),
    \end{align*}
    i.e.\ again, by choosing $\alpha$ sufficiently small, we can ensure that the term is arbitrarily small.

    Together, this means that $\alpha \in (0,1)$ can be chosen small enough such that         $\rmmv(\vecx, (1 - \alpha) \vecp + \alpha \vecr) - \rmmv(\vecx, \vecp) < \Delta.$

    Similarly, it can be shown that there is a $\beta$ such that $\rmmv(\vecx, \bm{\vecq}) < \rmmv(\vecx, (1 - \beta) \bm{\vecr} + \beta \bm{\vecp})$. 

    Together, this proves that mean-variance satisfies continuity.
\end{mypart}
\begin{mypart}{Law invariance}
Mean-variance fulfills law invariance (Axiom~\ref{axiom:lawInv}) since for any two prospects $X$, $Y$ that are identically distributed, it holds $\E(X) = \E(Y)$ and $\V(X) = \V(Y)$ and thus $\rmmv(X) = \rmmv(Y)$.
\end{mypart}
\begin{mypart}{FSD and monotonicity}
\subaxiom{FSD} Mean-variance violates weak FSD (Axiom~\ref{axiom:weakFSD}) and strong FSD (Axiom~\ref{axiom:strFSD}), since both of them imply weak monotonicity (Proposition~\ref{app:prop:all-axiom-relations}), which is violated. 
\subaxiom{Monotonicity} Mean-variance does not satisfy weak monotonicity (Axiom~\ref{axiom:weakMon}) for any choice of $\lambda > 0$, i.e. for two prospects $X = (\vecx, \vecp)$, $Y = (\vecy, \vecp)$ with $x_i \geq y_i$ for all $i \in \{1, ..., n\}$, it does not follow $\rmmv(X) \geq \rmmv(Y)$. 
    
    As an example, consider $X = ((1, 1), (0.5,  0.5))$ and $Y = ((1, 0), (0.5, 0.5))$ with $\rmmv(X) = 1 + \lambda \cdot 0 = 1$ and $\rmmv(Y) = 0.5 + \lambda \cdot 0.25$. Thus, $X$ and $Y$ violate weak monotonicity for all $\lambda > 2$. This example can be adapted to construct a violation of weak monotonicity for any $\lambda > 0$ by replacing $1$ with a sufficiently large value in both $X$ and $Y$: Consider $X = ((x, x), (0.5,  0.5))$ and $Y = ((x, 0), (0.5, 0.5))$ with $x > 0$, such that $\rmmv(X) = x$, $\rmmv(Y) = 0.5x + \lambda 0.25 x^2$. It can be seen that weak monotonicity is violated, i.e., $\rmmv(X) < \rmmv(Y)$ holds, for any $\lambda > 2/x$. Put differently, to construct a violation for any $\lambda$, it needs to hold $x > 2/\lambda$. 
    
    Mean-variance does not fulfill moderate monotonicity (Axiom~\ref{axiom:modMon}) and strong monotonicity (Axiom~\ref{axiom:strMon}) since it does not fulfill weak monotonicity, which is implied by the other two (Proposition~\ref{app:prop:all-axiom-relations}).
\end{mypart}
\begin{mypart}{Independence}
Mean-variance does not fulfill independence (Axiom~\ref{axiom:indep}): Recall that independence states that for all $(\vecx, \bm{\vecp}), (\vecx, \bm{\vecq}), (\vecx, \bm{\vecr}) \in \mathcal{P}$ and all $\alpha \in (0, 1)$, it holds
    \begin{align*}
    &\phantom{\Leftrightarrow} \rmmv(\vecx, \bm{\vecp}) < \rmmv(\vecx, \bm{\vecq}) \\ &\Leftrightarrow \rmmv(\vecx,  \alpha \bm{\vecp} + (1-\alpha) \bm{\vecr}) < \rmmv(\vecx, \alpha \bm{\vecq} + (1-\alpha) \bm{\vecr}).
    \end{align*}
    
    We give a counterexample of three prospects $(\vecx, \vecp), (\vecx, \vecq), (\vecx, \vecr)$, such that $\rmmv(\vecx, \vecp) > \rmmv(\vecx, \vecq)$, but $\rmmv(\vecx,  0.5 \vecp + 0.5 \vecr) < \rmmv(\vecx, 0.5 \vecq + 0.5 \vecr)$.

    Namely, consider $\vecx = (1, 2, 3, 4, 5)$, $\vecp = (0, 0, 1, 0, 0)$, $\vecq = (1, 0, 0, 0, 0)$ and $\vecr = (0, 0, 0, 0, 1)$. It holds $\rmmv(\vecx, \vecp) = 3 > \rmmv(\vecx, \vecq) = 1,$ but $\rmmv(\vecx, 0.5\vecp + 0.5\vecr) = \rmmv(\vecx, (0, 0, 0.5, 0, 0.5)) = 4 + \lambda$ and $\rmmv(\vecx, 0.5 \vecq, 0.5\vecr) = \rmmv(\vecx, (0.5, 0, 0, 0, 0.5) = 3 + \lambda 4.$ Thus, this counterexample holds for $\lambda > 1/3$. Again, this counterexample can be adapted for any $\lambda > 0$. 
    Intuitively, this counterexample works because mixing in the probability distribution $\vecr$ affects the variance of the prospect associated with $\vecq$ more strongly than the variance of the prospect associated with $\vecp$.
\end{mypart}
\begin{mypart}{Infinite gains}
Mean-variance is not weakly robust to infinite gains (Axiom~\ref{axiom:infGainsWeak}) and thus also not strongly robust to infinite gains (Axiom~\ref{axiom:infGainsStr}).

Recall that weak robustness to infinite gains demands that there is some prospect $X$ with $x_i = - \infty$ and $p_i > 0$ for some $i \in \{1, ..., n\}$, such that $\rmmv(X) \in \R$. However, any such prospect fulfilling this precondition has expectation $E(X) = -\infty$, and thus, as mean-variance is a weighted sum including the infinite expectation, mean-variance is infinite, too.
This implies that mean-variance also violates strong robustness to infinite gains.

\end{mypart}
\begin{mypart}{Interpretability}
\subaxiom{Normalization} Mean-variance fulfills normalization (Axiom~\ref{axiom:norm}), since for the constant prospect yielding $0$ for any outcome, it holds $\rmmv(0) = \E(0) + \lambda \V(0) = 0$. 

\subaxiom{Relevance} Mean-variance also satsifies relevance (Axiom~\ref{axiom:relevance}), i.e. $\rmmv(X) > 0$ holds for all prospects $X$ with $x_i \geq 0$ for all $i \in \{1, ..., n\}$ and $x_i > 0$ for some $i$ with $p_i > 0$. 

    To see this, note that for any such $X$, it holds $\E(X) > 0$ and $\V(X) \geq 0$, such that together, $\rmmv(X) = \E(X) + \lambda \V(X) > 0$.
\subaxiom{Consistency} Similarly, mean-variance fulfills consistency (Axiom~\ref{axiom:consistency}), since any constant prospect yields $\rmmv(c) = \E(c) + \lambda \V(c) = c + \lambda 0 = c$ for any $c \in \R$.
\end{mypart}
\begin{mypart}{Gain-loss consistency}
We now show that mean-variance violates gain-loss consistency (Axiom~\ref{axiom:gainLoss}), i.e. we give two prospects $X$, $Y$ with $\rmmv(X^+) = \rmmv(Y^+)$ and $\rmmv(X^-) = \rmmv(Y^-)$ that do not satisfy $\rmmv(X) = \rmmv(Y)$: Consider $X = ((-5, 13), (0.5, 0.5))$ and $Y = ((-5, 1, 17), (0.5, 0.25, 0.25))$ with $\lambda = 0.2$. It holds $X^- = ((-5, 0)$, $(0.5, 0.5))$ and $Y^- = ((-5, 0, 0), (0.5, 0.25, 0.25))$, such that law invariance implies $\rmmv(X^-) = \rmmv(Y^-)$. Furthermore, 
\begin{align*}
&\rmmv(X^+) = \rmmv((0, 13), (0.5, 0.5)) = 14.95 \\
        &\quad\quad= \rmmv(Y^+) = \rmmv((0, 1, 17), (0.5, 0.25, 0.25)),
\end{align*}
    but $\rmmv(X) = 20.2 \neq \rmmv(Y) = 18.2.$
\end{mypart}
\begin{mypart}{Coherence and convexity}
\subaxiom{Translation invariance} Mean-variance is translation-invariant (Axiom~\ref{axiom:transInv}) for all $\lambda > 0$, i.e., $\rmmv(X + \alpha) = \rmmv(X) + \alpha$ holds for all $\alpha \in \R$ and prospects $X$:
    \begin{align*}
        \rmmv(X + \alpha) &= \E(X + \alpha) + \lambda \V(X + \alpha) \\
        &= \E(X) + \alpha + \lambda \V(X) \\
        &= \rmmv(X) + \alpha.
    \end{align*}
    
\subaxiom{Positive homogeneity} Mean-variance is not positively homogeneous (Axiom~\ref{axiom:posHom}), since $\rmmv(\beta X) = \beta \rmmv(X)$ is violated for any $\beta > 0, \beta \neq 1$. Let $\V(X) > 0$. It holds:
    \begin{align*}
        \rmmv(\beta X) &= \E(\beta X) + \lambda \V(\beta X) \\
        &= \beta \E(X) + \lambda \beta^2 \V(X) \\
        &\neq \beta \E(X) + \lambda \beta \V(X) \\
        &= \beta \rmmv(X).
    \end{align*}
    
    Thus, positive homogeneity, i.e. $\rmmv(\beta X) = \beta \rmmv(X)$ for any $\beta \geq 0$, is violated for any $\beta$ with $\beta > 0$ and $\beta \neq 1$.

\subaxiom{Subadditivity} Mean-variance violates subadditivity (Axiom~\ref{axiom:subadd}) since for any $\lambda > 0$, there are prospects $X, Y$ with $\rmmv(X + Y) > \rmmv(X) + \rmmv(Y)$. More precisely, $\rmmv(X + Y) \leq \rmmv(X) + \rmmv(Y)$ is violated whenever $\Cov(X, Y) > 0$, i.e. whenever $X$ and $Y$ are positively correlated.

    To see this, note that
    \begin{align*}
        \rmmv(X + Y) &= \E(X + Y) + \lambda \V(X + Y) \\
        &= \E(X) + \E(Y) + \lambda \V(X) + \lambda \V(Y) + \\
        &\phantom{=} \lambda 2 \Cov(X, Y)
    \end{align*}
     and $$\rmmv(X) + \rmmv(Y) = \E(X) + \E(Y) + \lambda \V(X) + \lambda \V(Y).$$ Thus, it holds that $\rmmv(X + Y) = \rmmv(X) + \rmmv(Y)$ if and only if $\Cov(X, Y) = 0$, and $\rmmv(X + Y) < \rmmv(X) + \rmmv(Y)$ if and only if $\Cov(X, Y) < 0$ and $\rmmv(X + Y) > \rmmv(X) + \rmmv(Y)$ if and only if $\Cov(X, Y) > 0$, which violates subadditivity. Intuitively, if $X$ and $Y$ are positively correlated, the variance of $X$ and $Y$ together exceeds the sum of their individual variances. This contradicts the notion of diversification captured by subadditivity, which demands that the risk associated with investing in two financial position together should not surpass the joint risk of investing in the two positions separately.
\subaxiom{Convexity} The convexity of mean-variance (Axiom~\ref{axiom:convex}) follows from the fact that mean-variance is a linear combination of the expected value and the variance, and that both the expected value and the variance fulfill the axiom of convexity, as shown above.
Thus, mean-variance is a convex, but not a coherent risk measure.
\end{mypart}
\begin{mypart}{Comonotone additivity} Mean-variance does not fulfill comonotone additivity (Axiom~\ref{axiom:comonAdd}), i.e. $\rmmv(X + Y) = \rmmv(X) + \rmmv(Y)$ does not hold for all comonotone prospects $X$, $Y$.

    Since any prospect is comonotone with itself, we can choose some $X$ with $\V(X) > 0$ and $X = Y$. We just saw that mean-variance is not subadditive if $X$ and $Y$ are positively correlated, which is the case if $X = Y$. Thus, this already implies the violation of comonotone additivity:
    \begin{align*}
        &\rmmv(X + Y) = \rmmv(2 X) = 2 \E(X) + 4 \lambda \V(X) \\
        \neq &2 \rmmv(X) = 2\E(X) + 2 \lambda \V(X).        
    \end{align*}
\end{mypart}
\end{partproof}

\subsection{CPT}

\paragraph{Previously Known Results.} 
Again, note that our definition of risk measures refers to costs, which is why we take the respective negative values of the standard CPT definition (see \cref{app:cpt}). This does not make a difference for the axioms satisfied and violated by CPT. 
Furthermore, while the counterexamples of our axiomatic analysis frequently use the parameter values by \citet{TK92}, our results do not depend on these specific values, but only on the general shape of the involved functions: Specifically, as posited by CPT, we assume that the utility function satisfies $u(0) = 0$, is strictly monotonically increasing, strictly concave for positive values and strictly convex for negative values, and steeper for losses than for gains. Further, we assume that both weighting functions $w^+$ and $w^-$ fulfill $w(0) = 0$, $w(1) = 1$, and overvalue small probabilities and undervalue large probabilities. 

\begin{prop}[Properties of CPT]\leavevmode
\begin{enumerate}[label={(\arabic*)}]
    \item \textbf{Risk aversion:} CPT violates \textred{weak risk aversion}.
    \item \textbf{Continuity:} CPT satisfies \textgreen{continuity}.
    \item \textbf{Law invariance:} CPT satisfies \textgreen{law invariance}.
    \item \textbf{FSD and monotonicity:} CPT satisfies \textgreen{strong FSD} and \textgreen{strong monotonicity}.
    \item \textbf{Independence:} CPT violates \textred{independence}.
    \item \textbf{Infinite gains:} CPT violates \textred{weak robustness to infinite gains}.
    \item \textbf{Interpretability:} CPT satisfies \textgreen{normalization} and \textgreen{relevance}, but violates \textred{consistency}.
    \item \textbf{Gain-loss consistency:} CPT satisfies \textgreen{gain-loss consistency}.
    \item \textbf{Coherence and convexity:} CPT violates \textred{translation invariance}, \textred{positive homogeneity}, and \textred{subadditivity}. Although it satisfies \textgreen{weak monotonicity} (by strong monotonicity), it fails to satisfy coherence through these three axioms. CPT also violates \textred{convexity}.
    \item \textbf{Comonotone additivity:} CPT violates \textred{comonotone additivity}.
\end{enumerate}
\end{prop}

\begin{partproof}
\begin{mypart}{Risk aversion} We show that CPT is not weakly risk-averse (Axiom~\ref{axiom:weakRiskAversion}), which implies that it is not strongly risk-averse (Axiom~\ref{axiom:strRiskAversion}).

To see that CPT violates weak risk aversion, we give a prospect $X$ such that $\rmcpt(E(X)) > \rmcpt(X)$: Consider $X = ((1, 9), (0.5, 0.5))$ with $\rmcpt(X) \approx 8.29$ and $\rmcpt(E(X)) = \rmcpt(5) \approx 9.27$. Intuitively, this is a result of the concavity of $u$ for positive values, i.e. losses.
\end{mypart}
\begin{mypart}{Continuity}
CPT fulfills continuity (Axiom~\ref{axiom:cont}), i.e. for all $(\vecx, \bm{\vecp}), (\vecx, \bm{\vecq}), (\vecx, \bm{\vecr}) \in \mathcal{P}$ with $ \rmcpt(\vecx, \bm{\vecp}) <  \rmcpt(\vecx, \bm{\vecq}) <  \rmcpt(\vecx, \bm{\vecr})$, there are $\alpha, \beta \in (0, 1)$ such that $$  \rmcpt(\vecx, (1 - \alpha) \bm{\vecp} + \alpha \bm{\vecr}) <  \rmcpt(\vecx, \bm{\vecq}) <  \rmcpt(\vecx, (1 - \beta) \bm{\vecr} + \beta \bm{\vecp}).$$

    To see that this holds, let $(\vecx, \bm{\vecp}), (\vecx, \bm{\vecq}), (\vecx, \bm{\vecr})$ be three prospects with $ \rmcpt(\vecx, \bm{\vecp}) <  \rmcpt(\vecx, \bm{\vecq}) <  \rmcpt(\vecx, \bm{\vecr})$. First, we prove that there is an $\alpha \in (0, 1)$ such that $\rmcpt(\vecx, (1 - \alpha) \bm{\vecp} + \alpha \bm{\vecr}) <  \rmcpt(\vecx, \bm{\vecq})$.
    
    Let $\Delta := \rmcpt(\vecx, \vecq) - \rmcpt(\vecx, \vecp)$, with $\Delta > 0$. We show that for a small enough $\alpha$, it holds $$\rmcpt(\vecx, (1 - \alpha) \bm{\vecp} + \alpha \bm{\vecr}) - \rmcpt(\vecx, \bm{\vecp}) < \Delta.$$ This implies $\rmcpt(\vecx, (1 - \alpha) \bm{\vecp} + \alpha \bm{\vecr}) <  \rmcpt(\vecx, \bm{\vecq})$.

    At this point, note that \citet[Lemma~IV.6]{BCMW25} prove that CPT is Lipschitz-continuous with respect to the probability vector $\vecp$, i.e. that for every $\varepsilon \in \R$, if two vectors $\vecp, \vecq \in [0, 1]^n$ satisfy $|\vecp - \vecq| \leq \varepsilon$, with $|\vecp - \vecq|$ being the L2-norm of the entry-wise differences, it holds $$|\rmcpt(\vecx, \vecp) - \rmcpt(\vecx, \vecq)| \leq \varepsilon \cdot L_{cpt},$$ where $L_{cpt}$ is the Lipschitz-constant of CPT, with $L_{cpt} > 0$.

    This lemma directly implies our statement: It is easy to see that $\alpha \in (0,1)$ can be chosen small enough such that \begin{align*}
    |((1-\alpha) \vecp + \alpha \vecr) - \vecp| &= (\sum_{i=1}^n ((1-\alpha) p_i + \alpha r_i - p_i)^2)^{0.5} \\ &= (\sum_{i=1}^n (\alpha r_i - \alpha p_i)^2)^{0.5} \leq \varepsilon
    \end{align*}
    for any $\varepsilon > 0$ and thus also for $\varepsilon < \Delta L_{cpt}^{-1}$. 

    This implies 
    \begin{align*}
        |\rmcpt(\vecx, (1-\alpha) \vecp + \alpha \vecr) - \rmcpt(\vecx, \vecp)| &\leq \varepsilon \cdot L_{cpt} \\
        &< \Delta L_{cpt}^{-1} L_{cpt} \\ &= \Delta.
    \end{align*}
    Thus, we have shown $\rmcpt(\vecx, (1 - \alpha) \bm{\vecp} + \alpha \bm{\vecr}) - \rmcpt(\vecx, \bm{\vecp}) <~\Delta$.

    The right inequality involving $\beta$ works analogously: Namely, we can show that there is a $\beta \in (0,1)$ such that $\rmcpt(\vecx, \vecq) < \rmcpt(\vecx, (1 - \beta) \bm{\vecr} + \beta \bm{\vecp})$ by setting $\Delta = \rmcpt(\vecx, \vecr) - \rmcpt(\vecx, \vecq)$, $\Delta > 0$ and proving $$\rmcpt(\vecx, \vecr) - \rmcpt(\vecx, (1-\beta)\vecr + \beta \vecp) < \Delta$$ using the Lipschitz continuity analogously.
\end{mypart}
\begin{mypart}{Law invariance}
    It is easy to see that CPT is law-invariant (Axiom~\ref{axiom:lawInv}) since it only depends on the probability distribution induced by $X$. 
\end{mypart}
\begin{mypart}{FSD and monotonicity}

\subaxiom{FSD} We show that CPT fulfills strong FSD (Axiom~\ref{axiom:strFSD}), which implies weak FSD (Axiom~\ref{axiom:weakFSD}). This is an important difference between CPT and the preceding prospect theory, which was criticized for not fulfilling this notion of stochastic dominance. Unfortunately, while the result is well known (see e.g. \citealp{TK92}; \citealp[Observation~9.4.1]{Wak10}), we were not able to find a formal, mathematically precise proof in the literature, so we give one of our own.
    
    For strong FSD, we prove that if $X$ strongly stochastically dominates $Y$, it holds $\rmcpt(X) > \rmcpt(Y)$. 
    
    Let $X = (\vecx, \vecp)$ and $Y = (\vecx, \vecq)$ be two prospects such that $X$ strongly stochastically dominates $Y$. Recall that $X$ strongly stochastically dominates $Y$ if $P(X \leq z) \leq P(Y \leq z)$ for all $z \in \R$ and there is some $z \in \R$ such that $P(X \leq z) < P(Y \leq z)$. Without loss of generality, we assume that that all elements in $\vecx$ are distinct and that $\vecx$ is ordered increasingly, i.e. $x_i < x_{i+1}$ for all $i \in \{1, ..., n-1\}$. 
    Thus, $P(X \leq z) \leq P(Y \leq z)$ for all $z \in \R$ implies $\sum_{j = 1}^i p_i \leq \sum_{j = 1}^i q_i$ for all $i \in \{1, ..., n\}$.

    It can be shown that $CPT(X) = CPT(X^+) + CPT(X^-)$ (see our proof for gain-loss consistency). Using this observation, this proof has the following structure: We show that if $X$ strongly stochastically dominates $Y$, it holds (1) $\rmcpt(X^+) \geq \rmcpt(Y^+)$, (2) $\rmcpt(X^-) \geq \rmcpt(Y^-)$, (3) at least one of $\rmcpt(X^+) > \rmcpt(Y^+)$ and $\rmcpt(X^-) > \rmcpt(Y^-)$ and thus finally (4) $\rmcpt(X) > \rmcpt(Y)$.

    First, to prove statement (1), i.e. $\rmcpt(X^+) \geq \rmcpt(Y^+)$, recall that $X^+= (\vecx^+, \vecp)$ is derived from $X$ by setting all entries $x_i < 0$ to $0$, i.e. $x_i^+ = \max(x_i, 0)$ for all $i$. Note that $X$ and $Y$ share $\vecx$ and thus also $\vecx^+$, i.e. $Y^+ = (\vecx^+, \vecq)$. 
    Next, since $u(0) = 0$, the decision weight $\pi_i$ is irrelevant whenever $x_i = 0$. Thus, we associate the decision weight $\pi_i = w^-(\sum_{x_j \geq x_i} p_j) - w^-(\sum_{x_j > x_i} p_j)$ with any such $x_i = 0$ for the proof of this statement for consistency. Obviously, this does not change the value of $\rmcpt(X^+)$ or $\rmcpt(Y^+)$, but simplifies the following proof, as we can now use $\pi_i = w^-(\sum_{x_j \geq x_i} p_j) - w^-(\sum_{x_j > x_i} p_j)$ for all entries $x_i^+$ of $\vecx^+$.

    We now adapt an observation by \citet[Lemma~C.2]{BCMW25}:
    \begin{align*}
        &\rmcpt(X^+) \\
        &= \sum_{i = 1}^n u(x_i^+) \pi_i \\
        &= \sum_{i = 1}^n u(x_i^+) w^-(\sum_{j = i}^n p_j) - u(x_i^+) w^-(\sum_{j = i+1}^n p_j) \\
        &= u(x_1^+) w^-(\sum_{j = 1}^n p_j) - u(x_n^+) w^-(\sum_{j = n+1}^n p_j) \\
        &\quad\quad+  \sum_{i = 2}^n u(x_i^+) w^-(\sum_{j = i}^n p_j) - u(x_{i-1}^+) w^-(\sum_{j = i}^n p_j) \\
        &= u(x_1^+) w^-(1) + u(x_n^+) w^-(0) \\
        &\quad\quad+ \sum_{i = 2}^n (u(x_i^+) - u(x_{i-1}^+)) w^-(\sum_{j = i}^n p_j) \\
        &= u(x_1^+) + \sum_{i = 2}^n (u(x_i^+) - u(x_{i-1}^+)) w^-(\sum_{j = i}^n p_j). \\
    \end{align*}
    and therefore also $$\rmcpt(Y^+) = u(x_1^+) + \sum_{i = 2}^n (u(x_i^+) - u(x_{i-1}^+)) w^-(\sum_{j = i}^n q_j).$$
    When comparing these two terms, it can be seen that we can show $\rmcpt(X^+) \geq \rmcpt(Y^+)$ by showing $w^-(\sum_{j = i}^n p_j) \geq w^-(\sum_{j = i}^n q_j)$ for all $i \in \{2, ..., n\}$, since $X^+$ and $Y^+$ share the value vector $\vecx^+$ and since $u$ is strictly increasing.

    Since we already know $\sum_{j = 1}^i p_i \leq \sum_{j = 1}^i q_i$ for all $i \in \{1, ..., n\}$, this implies $\sum_{j = i}^n p_i \geq \sum_{j = i}^n q_i$ for all $i \in \{1, ..., n\}$. Now, since $w^-$ is strictly increasing, this implies $w^-(\sum_{j = i}^n p_j) \geq w^-(\sum_{j = i}^n q_j)$ for all $i \in \{1, ..., n\}$ and thus $\rmcpt(X^+) \geq \rmcpt(Y^+)$, i.e. statement (1).

    At this point, note that $\rmcpt(X^+) > \rmcpt(Y^+)$ follows if there is some index $i$ with $x_i > 0$ such that $\sum_{j = i}^n p_j > \sum_{j = i}^n q_j$. We need $x_i > 0$ to ensure that $u(x_i^+) - u(x_{i-1}^+) > 0$, since there might be multiple entries in the increasingly ordered vector $\vecx^+$ with $x_i^+ = 0$.

    Statement (2), i.e.  $\rmcpt(X^-) \geq \rmcpt(Y^-)$ can be shown analogously, now setting $\pi_i = w^+(\sum_{x_j \leq x_i} p_j) - w^+(\sum_{x_j < x_i} p_j)$ for $x_i^- = 0$: It holds
    \begin{align*}
    \rmcpt(X^-) &= \sum_{i = 1}^n u(x_i^-) w^+(\sum_{j = 1}^i p_j) - u(x_i^-) w^-(\sum_{j = 1}^{i-1} p_j) \\
    &= u(x_n^-) + \sum_{i = 1}^{n-1} (u(x_i^-) - u(x_{i+1}^-)) w^+(\sum_{j = 1}^i p_j) \\
    &= u(x_n^-) - \sum_{i = 1}^{n-1} (u(x_{i+1}^-) - u(x_i^-)) w^+(\sum_{j = 1}^i p_j) 
    \end{align*}
    and analogously $$\rmcpt(Y^-) = u(x_n^-) - \sum_{i = 1}^{n-1} (u(x_{i+1}^-) - u(x_i^-)) w^-(\sum_{j = 1}^i q_j).$$ Again, by comparing these terms, it can be seen that $\rmcpt(X^-) \geq \rmcpt(Y^-)$ follows if we show $ w^-(\sum_{j = 1}^i p_j) \leq  w^-(\sum_{j = 1}^i q_j)$ for all $j \in \{1, ..., n-1\}$. As noted before, this is directly implied by $X$ strongly stochastically dominating $Y$ and $w^-$ being strictly increasing. Thus, we have proven statement (2), i.e.  $\rmcpt(X^-) \geq \rmcpt(Y^-)$.

    Observe at this point that $\rmcpt(X^-) > \rmcpt(Y^-)$ follows if there is some index $i$ with $x_i < 0$ such that $\sum_{j = 1}^{i} p_j < \sum_{j = 1}^{i} q_j.$  
    
    Next, for statement (3), we show that at least one of $\rmcpt(X^+) > \rmcpt(Y^+)$ and $\rmcpt(X^-) > \rmcpt(Y^-)$ holds: Since $X$ strongly stochastically dominates $Y$, there is an $z \in \R$ such that $P(X \leq z) < P(Y \leq z)$. This implies that there is some index $i \in \{1, ..., n-1\}$ such that $\sum_{j = 1}^i p_j < \sum_{j = 1}^i q_j$. In particular, this holds if we define $x_i$ as the largest $x_i$ such that $x_i \leq z$.
    
    If $x_i > 0$, this implies $\sum_{j = i+1}^n p_j > \sum_{j = i+1}^n q_j$ and thus $\rmcpt(X^+) > \rmcpt(Y^+)$. If $x_i < 0$, from $\sum_{j = 1}^i p_j < \sum_{j = 1}^i q_j$, it follows $\rmcpt(X^-) > \rmcpt(Y^-)$.
    
    If $x_i = 0$, this means $P(X \leq 0) < P(Y \leq 0)$ and conversely, $P(X > 0) > P(Y > 0)$. Let $x_k$ be the smallest entry with $x_k > 0$, such that $P(X > 0) = \sum_{j = k}^n p_j > \sum_{j = k}^n q_j = P(Y > 0)$. This also implies $\rmcpt(X^+) > \rmcpt(Y^+).$

    Finally, statement (4) follows from $\rmcpt(X) = \rmcpt(X^+) + \rmcpt(X^-)$ and statements (1), (2) and (3): 
    \begin{align*}
    &\rmcpt(X) = \rmcpt(X^+) + \rmcpt(X^-)  
    \\ 
    &>\rmcpt(Y^+) + \rmcpt(Y^-) = \rmcpt(Y).
    \end{align*}

    We have thus proven that CPT fulfills strong FSD.

\subaxiom{Monotonicity} CPT fulfills weak monotonicity (Axiom~\ref{axiom:weakMon}), moderate monotonicity (Axiom~\ref{axiom:modMon}) and strong monotonicity (Axiom~\ref{axiom:strMon}) since it fulfills strong FSD, which implies all monotonicity axioms (see Proposition~\ref{app:prop:all-axiom-relations}).
\end{mypart}
\begin{mypart}{Independence}
CPT violates independence (Axiom~\ref{axiom:indep}), which demands that for all $(\vecx, \bm{\vecp}), (\vecx, \bm{\vecq}), (\vecx, \bm{\vecr}) \in \mathcal{P}$ and all $\alpha \in (0, 1)$, it holds
    \begin{align*}
        \rmcpt(\vecx, \bm{\vecp}) &<  \rmcpt(\vecx, \bm{\vecq}) \\\Leftrightarrow  \rmcpt(\vecx,  \alpha \bm{\vecp} + (1-\alpha) \bm{\vecr}) &<  \rmcpt(\vecx, \alpha \bm{\vecq} + (1-\alpha) \bm{\vecr}).
    \end{align*}

    As CPT is supposed to model human decision making, we should expect CPT to be able to accommodate violations of independence.

    Indeed, it is possible to construct such cases where CPT violates independence: For example, consider $\vecx = (1, 50, 100, 200)$, $\vecp = (0.5, 0, 0.2, 0.3)$, $\vecq = (0, 0.5, 0.5, 0)$ and $\vecr = (1, 0, 0, 0)$. It holds $\rmcpt(\vecx, \vecp) \approx 95.65$ and $\rmcpt(\vecx, \vecq) \approx 97.19$. However, if we combine both prospects with $\vecr$, using $\alpha = 0.5$, we get $\rmcpt(\vecx, 0.5 \vecp + 0.5 \vecr) = \rmcpt(\vecx, (0.75, 0, 0.1, 0.15)) \approx 63.17$, but $\rmcpt(\vecx, 0.5 \vecq + 0.5 \vecr) = \rmcpt(\vecx, (0.5, 0.25, 0.25, 0)) \approx 50.52$.

\end{mypart}
\begin{mypart}{Infinite gains}
It is easy to see that CPT is not weakly robust to infinite gains (Axiom~\ref{axiom:infGainsWeak}), which implies that it is not strongly robust to infinite gains (Axiom~\ref{axiom:infGainsStr}). Weak robustness to infinite gains requires there to be some prospect $X$ with $x_i = - \infty$ and $p_i > 0$ for some $i$, but $\rmcpt(X) \in \R$.
    
    Let $X$ be any prospect fulfilling this precondition and let $j$ be an index such that $x_j = - \infty$ and $p_j > 0$. It holds $u(x_j) = -\infty$ and $\pi_j > 0$ and thus $\rmcpt(X) = \sum_{i=1}^n u(x_i) \pi_i = - \infty$.
\end{mypart}
\begin{mypart}{Interpretability}
\subaxiom{Normalization} CPT satisfies normalization (Axiom~\ref{axiom:norm}), i.e. $\rmcpt(0) = 0$ holds for the constant prospect yielding $0$ for any outcome: $\rmcpt(0) = \sum_{i=1}^n u(0) \pi_i = \sum_{i=1}^n 0 \pi_i = 0.$

\subaxiom{Relevance} To prove that CPT fulfills relevance (Axiom~\ref{axiom:relevance}), we show that for all $X$ with $x_i \geq 0$ for all $i \in \{1, ..., n\}$ and $x_i > 0$ for some $i$ with $p_i > 0$, it holds $\rmcpt(X) > 0$.

    Let $X$ be a prospect that fulfills the precondition. 
    We combine the following facts:
    (1) The utility of any $x_i>0$ is positive, by definition of the utility function for CPT; (2) and the utility of any $x_i=0$ is 0, again by definition of $u$; and (3) the decision weight of some $x_i>0$ is positive, since by definition of decision weights the largest outcome certainly has a positive decision weight.
    Thus, $\rmcpt(X)$ is a sum of nonnegative summands, some of which are strictly positive.
    Thus, $\rmcpt(X)$ is positive, showing that CPT satisfies relevance.

\subaxiom{Consistency} CPT does not fulfill consistency (Axiom~\ref{axiom:consistency}), i.e. $\rmcpt(c) = c$ does not hold for all constant prospects $c$. This is the case because the utility function transforms costs $c$ to subjective utilities $u(c)$, and, in contrast to for example entropic risk, $u^{-1}$ is not used to reverse this transformation and yield an interpretable result.
    
    Concretely, for any prospect $c$ with $c > 0$, it holds $\rmcpt(c) = u(c) (w^-(1) - w^-(0)) = u(c) (1 - 0) = u(c) = \lambda c^\beta = 2.25 c^{0.88}$ with $\lambda = 2.25$ and $\beta = 0.88$. It can be seen that $2.25 c^{0.88} = c$ does not hold for all $c$.
    
    This holds analogously for $c < 0$, such that consistency is also violated for $c < 0$.

    At this point, it is easy to see that similarly to entropic risk, consistency could be achieved by applying $u^{-1}$ to the computed risk score.
\end{mypart}
\begin{mypart}{Gain-loss consistency}
CPT fulfills gain-loss consistency (Axiom~\ref{axiom:gainLoss}), i.e. it holds $\rmcpt(X) = \rmcpt(Y)$ for any $X$, $Y$ with $\rmcpt(X^+) = \rmcpt(Y^+)$ and $\rmcpt(X^-) = \rmcpt(Y^-)$.
By the definition of CPT, we immediately have that $\rmcpt(X) = \rmcpt(X^+) + \rmcpt(X^-)$, as we show now:
    \begin{align*}
        \rmcpt(X) &= \sum_{i=1}^n u(x_i) \pi_i \\
        &= \sum_{x_i < 0} u(x_i) \pi_i + \sum_{x_i = 0} u(x_i) \pi_i + \sum_{x_i > 0} u(x_i) \pi_i \\
        &= \sum_{x_i < 0} u(x_i) \pi_i + \sum_{x_i \geq 0} u(0) \pi_i + \sum_{x_i = 0} u(x_i) \pi_i \\ &\phantom{{}={}} + \sum_{x_i > 0} u(x_i) \pi_i + \sum_{x_i \leq 0} u(0) \pi_i \\
        &= \rmcpt(X^-) + \rmcpt(X^+).
    \end{align*}
    This implies gain-loss consistency.
    
    Note that the idea that people evaluate gains and losses separately is an important characteristic of CPT. In fact, the axiom of gain-loss consistency was established in order to axiomatize CPT (e.g. \citealp[Theorem~12.3.5]{Wak10}). 
\end{mypart}
\begin{mypart}{Coherence and convexity}
\subaxiom{Translation invariance} CPT does not fulfill translation invariance (Axiom~\ref{axiom:transInv}), i.e. $\rmcpt(X + \alpha) = \rmcpt(X) + \alpha$ does not holds for all prospects $X$ and all $\alpha \in \R$.

    This is a consequence of the utility function being non-linear: The utility function has an asymmetric S-shape, i.e. it is steep around zero and then flattens for increasing gains and for increasing losses. Concretely, consider three constant prospects $X= 0$, $Y = 10$ and $Z = -10$. 
    For any constant prospect $c$, it holds $\rmcpt(c) = u(c) (w(1) - w(0)) = u(c)$ for both $w^+$ and $w^-$ since $w^+(1) = w^-(1) = 1$ and $w^+(0) = w^-(0) = 0$. 
    
    Using $\alpha = \beta = 0.88$ and $\lambda = 2.25$, this results in $\rmcpt(X) = 0$, $\rmcpt(Y) = u(10) = 2.25 \cdot 10^{0.88} \approx 17.07$, and $\rmcpt(-10) = u(-10) = -10^{0.88} \approx -7.59$. Thus, CPT is neither translation-invariant for gains nor for losses, since both $u(x) = -(-x)^\alpha$ for gains as well as $u(x) = \lambda x^\beta$ for losses are non-linear.

     This characteristic shape of the utility function is supposed to model the observation that human decision making is not translation-invariant, i.e. humans tend to perceive the additional utility of receiving $10$ instead of $0$ as bigger than the additional utility of receiving $20$ instead of $10$. Put differently, the axiom of translation invariance is at odds with the idea of diminishing marginal utility that is part of CPT.

     Note that the non-linearity of both parts of the utility function is not the only source of non-linearity in CPT, since the utility function could still be non-linear at $0$ even if both of its parts were linear, and since the weighting functions are also non-linear.
\subaxiom{Positive homogeneity} Similarly to translation invariance, we can show that CPT does not satisfy positive homogeneity (Axiom~\ref{axiom:posHom}) by exploiting the non-linearity of the utility function $u$: We give an example of a prospect $X$ and a $\beta \geq 0$ such that $\rmcpt(\beta X) \neq \beta \rmcpt(X)$.

    Consider again the constant prospects $X = 1$ and $Y = 10 X = 10$ 
    with $\rmcpt(X) = u(1) = 2.25$ and $\rmcpt(Y) = u(10) = 17.07$, again using $\beta = 0.88$ and $\lambda = 2.25$. This shows that CPT is not positively homogeneous for losses. Similarly, it can be shown that CPT also violates this axiom for gains, and also for prospects containing both gains and losses.
    
    Again, similarly to translation invariance, the non-linearity of $u(x) = \lambda x^\beta$ is not the only source of non-linearity in this model. Furthermore, note that this non-linearity is a deliberate choice and important characteristic of the model to capture the non-linearity inherent to the human perception of utility.
\subaxiom{Subadditivity} CPT violates subadditivity (Axiom~\ref{axiom:subadd}), i.e. $\rmcpt(X + Y) \leq \rmcpt(X) + \rmcpt(Y)$ does not hold for all prospects $X$, $Y$. 

    It is easy to see that subadditivity is violated for gains, i.e. negative values of $\vecx$, due to the shape of the utility function: Recall that the utility function flattens for increasing gains. Concretely, consider two constant prospects $X = Y = -1$, such that for $\alpha = 0.88$, we get $\rmcpt(X + Y) = \rmcpt(-2) = -2^{0.88} \approx -1.84$, but $\rmcpt(X) + \rmcpt(Y) = \rmcpt(-1) + \rmcpt(-1) = -1 - 1 = -2$.

    Interestingly, based on the shape of the utility function for losses, i.e. for positive values of $\vecx$, one might expect that subadditivity holds for prospects involving only positive values. However, one can show that subadditivity is also violated for prospects involving only positive values of $\vecx$ due to the non-linearity of the weighting function and the rank dependence of the decision weights: 
    Consider $X = ((1, 9), (0.5, 0.5))$ and $Y = ((9, 1), (0.5, 0.5))$, i.e. both prospects yield $1$ and $9$ with probability $0.5$ each, but $X$ takes the value $1$ whenever $Y$ takes the value $9$ and vice-versa. Thus, $X + Y = ((10, 10), (0.5, 0.5))$. Again using $\beta = 0.88$, $\lambda = 2.25$, $\gamma = 0.61$, and $\delta = 0.69$, it holds $\rmcpt(X + Y) = \rmcpt(10) = u(10) = 2.25 \cdot 10^{0.88} \approx 17.07$, but $\rmcpt(X) + \rmcpt(Y) \approx 16.58$.
\subaxiom{Convexity} CPT is not convex (Axiom~\ref{axiom:convex}), i.e. $\rmcpt(\lambda X + (1-\lambda) Y) \leq \lambda \rmcpt(X) + (1-\lambda) \rmcpt(Y)$ does not hold for all prospects $X$, $Y$ and all $\lambda \in [0, 1]$.

    For example, consider the two constant prospects $X = 1$ and $Y = 9$. Using the standard values for $u$ and $w^-$, this yields $\rmcpt(0.5 X + 0.5 Y) = \rmcpt(5) \approx 9.27$ and $0.5 \rmcpt(X) + 0.5 \rmcpt(Y) = 0.5 \rmcpt(1) + 0.5 \rmcpt(9) \approx 8.9$. Intuitively, this is a consequence of the concavity of $u$ for positive values.

\end{mypart}
\begin{mypart}{Comonotone additivity}
To demonstrate that CPT violates comonotone additivity (Axiom~\ref{axiom:comonAdd}), we give two comonotone $X$, $Y$ with $\rmcpt(X) + \rmcpt(Y) \neq \rmcpt(X + Y)$: Consider again the constant prospect $X = 1$, and, since any prospect is comonotone to itself, let $Y = X$. Using the standard values for $\beta$ and $\lambda$, $$\rmcpt(X) + \rmcpt(Y) = 4.5 \neq \rmcpt(X + Y) = 2.25 \cdot 2^{0.88},$$ since $2.25 \cdot 2^{0.88} \approx 4.14$. Again, this counterexample exploits the non-linearity of the utility function, and the analogous counterexample shows that comonotone additivity is also violated for negative values of $X$.
\end{mypart}
\end{partproof}

}{
}

\end{document}